\documentclass[a4paper,11pt]{article}
\usepackage{jheppub}
\usepackage[T1]{fontenc}
\usepackage{tensor}
\usepackage{bbm}
\usepackage{parskip}
\usepackage{relsize}
\usepackage{graphicx}
\usepackage{bigints}
\usepackage{amssymb,euscript,amsmath,amsfonts}
\usepackage{mathtools}
\usepackage{tikz,tikz-cd,url}
\usetikzlibrary{decorations.pathreplacing,calligraphy}
\usepackage[dvipsnames]{xcolor}
\usepackage{color}
\usepackage{slashed}
\usepackage{mathrsfs}

\newcommand{\dM}{{\dot{M}}}
\newcommand{\dN}{{\dot{N}}}
\newcommand{\dP}{\dot{P}}
\newcommand{\dQ}{\dot{Q}}
\newcommand{\dA}{\dot{A}}
\newcommand{\dB}{\dot{B}}
\newcommand{\dpp}{\dot{+}}
\newcommand{\dm}{\dot{-}}

\newcommand{\da}{\dot{a}}
\newcommand{\db}{\dot{b}}

\newcommand{\tT}{\Tilde{T}}

\renewcommand{\frak}[1]{\mathfrak{#1}}
\renewcommand{\cal}[1]{\mathcal{#1}}

\newcommand{\cE}{\cal{E}}
\newcommand{\cM}{\cal{M}}
\newcommand{\bbm}[1]{\mathbbm{#1}}
\DeclareMathOperator{\diag}{diag}

\newcommand{\inv}[1]{\frac{1}{#1}}
\newcommand{\brac}[1]{\left(#1\right)}
\newcommand{\mn}{\mu\nu}
\renewcommand{\dag}{\dagger}

\newcommand{\inner}[1]{\langle #1 \rangle}
\newcommand{\ii}{\indices}

\newcommand{\mc}{\mathcal}

\newcommand{\mf}{\mathfrak}
\newcommand{\tf}{\tfrac}
\newcommand{\on}{\operatorname}
\newcommand{\ol}{\overline}
\newcommand{\inve}[1]{^{-#1}}
\newcommand{\ld}{\mc L}
\newcommand{\gld}{L}
\newcommand{\G}{\mc G}
\newcommand{\Hh}{\mc H}
\newcommand{\T}{\mc T}

\newcommand{\tr}{\on{Tr}}

\allowdisplaybreaks

\usepackage{caption}
\usepackage{subcaption}

\usepackage{hypernat}
\usepackage{accents}
\usepackage{bm}
\title{The Non-Relativistic String Limit of Supergravity From Generalised Geometry}

\author[a]{Julian Kupka}
\author[b]{and Joseph Smith}
\affiliation[a]{Department of Physics, Astronomy and Mathematics, University of Hertfordshire, College Lane, Hatfield, AL10 9AB, United Kingdom}
\affiliation[b]{School of Mathematics, University of Birmingham, Watson Building, Edgbaston, Birmingham, B15 2TT, United Kingdom}
\emailAdd{j.kupka@herts.ac.uk}
\emailAdd{j.smith.24@bham.ac.uk}

\abstract{The structure of relativistic $\mathcal{N}=1$ supergravity is naturally described by generalised geometry, in which the familiar tangent bundle is replaced by a generalisation that unifies the theory's fields and symmetries. One major benefit of this approach is that it provides a simple way to organise fermionic terms and show the theory is supersymmetric. We consider the non-relativistic string theory (NRST) limit of supergravity, where the spacetime metric is broken into two string Newton-Cartan (SNC) fields, within this framework. We show that the NRST limit is manifestly finite in the variables of generalised geometry and find that the well-studied non-Lorentzian symmetries of the SNC geometry in fact lift to Lorentzian symmetries of the generalised tangent bundle. We construct both the theory's bosonic and fermionic terms and match them to those previously obtained by a direct non-Lorentzian expansion. This allows us to recover the supersymmetry transformations of the non-Lorentzian theory in a novel way, and the rewriting of the fields in generalised geometry variables provides a direct way to prove supersymmetry of the theory to all orders in fermions. The formalism allows us to easily extend our analysis to the case of heterotic supergravity; using a non-Lorentzian decomposition proposed by Bergshoeff and Romano, we again find a finite, well-defined generalised geometry, and we characterise the limit using a straightforward generalisation of the techniques used in the non-heterotic case.}

\begin{document} 
\maketitle
\flushbottom

\section{Introduction}
\label{sect: intro}

Since its inception five decades ago, supergravity has been a recurring theme in fundamental physics research. This is primarily due to its relation to string theory, in which supergravity emerges as the effective theory describing its long-wavelength limit, and the resulting dialogue between the two has proved fruitful for both sides. A recent example of this is the construction of supersymmetry-preserving non-Lorentzian limits of supergravity in ten and eleven dimensions \cite{Blair:2021waq, Bergshoeff:2024nin, Bergshoeff:2025grj, Maskalaniec:2026vlk}, whose forms are motivated by considering near-BPS decoupling limits of string theory \cite{Blair:2023noj, Blair:2024aqz, Lambert:2024uue, Fontanella:2024rvn, Lambert:2024yjk, Fontanella:2024kyl, Lambert:2024ncn, Guijosa:2025mwh, Fontanella:2026gaq}. Such theories naturally couple to a specific BPS $p$-brane that defines the limit, with a $p$-brane variant of the familiar Poisson equation of non-relativistic gravity governing gravitational interactions. The plethora of BPS objects in each consistent string theory leads to a zoo of well-defined non-Lorentzian supergravity limits, and a general organising principle is still lacking. However, common to each ten-dimensional supergravity theory is the NS-NS sector (consisting of metric, 2-form, and scalar fields) and BPS string solution. Thus, by considering the limit associated with the BPS string (known as the non-relativistic string theory, or NRST, limit \cite{Andringa:2012uz, Harmark:2017rpg, Harmark:2018cdl, Bergshoeff:2018yvt, Gomis:2019zyu, Yan:2019xsf, Bergshoeff:2019pij, Yan:2021lbe, Bergshoeff:2021bmc, Bergshoeff:2021tfn, Bergshoeff:2023ogz, Harmark:2025ikv}\footnote{This nomenclature is due to the corresponding limit of the string worldsheet theory recovering the Gomis-Ooguri non-relativistic string \cite{Gomis:2000bd, Danielsson:2000gi}.}) of this sector we can probe non-Lorentzian limits of string theory generally. The limit of the NS-NS sector, defined by the decomposition
\begin{subequations} \label{eq: NRST decomp}
\begin{align}
    g_{\mu\nu} &= c^2 \eta_{AB} \tau_{\mu}^A \tau_{\nu}^B  + h_{\mn} \ , \\
    B_{\mu \nu} &= - c^2 \epsilon_{AB} \tau^A_{\mu} \tau^B_\nu + b_{\mu \nu} \ , \\
    e^{\phi} &= c e^{\varphi} \ ,
\end{align}
\end{subequations}
of the supergravity fields (with the limit taken by sending $c\to\infty$), was presented in \cite{Bergshoeff:2021bmc}\footnote{Additionally, in \cite{Bidussi:2021ujm} this geometry was obtained from both the limit presented above and through a null-reduction of the NS-NS sector, and was also understood as the gauging of the string Poincar\'e algebra.}, with its supersymmetric completion (ten-dimensional minimal supergravity) given in \cite{Bergshoeff:2021tfn}. It was found that, as hoped, the limit preserves supersymmetry and contains a Poisson equation coupling to non-relativistic strings.

The standard method to find the non-relativistic string limit is to rewrite the fields of the theory with components scaled by a dimensionless parameter $c$ and insert these into either the relativistic action or the equations of motion before taking the $c\to\infty$ limit, as was done for the bosonic sector in \cite{Bergshoeff:2021bmc} and the fermionic sector in \cite{Bergshoeff:2021tfn}. While sufficient to find the non-Lorentzian theory, this approach leaves some things to be desired. The first issue one may have is that when writing things in terms of the standard supergravity fields, one cannot find a form in which the theory is manifestly symmetric under all its symmetries. On a more aesthetic level, the expressions one finds are far more unwieldy than their relativistic counterparts, with many more terms appearing due to the non-Lorentzian decomposition of the geometry, making computations slightly arduous to perform. More pressingly, the theory's action formulation is in actuality a pseudo-action formulation: after taking the non-Lorentzian limit one finds an emergent local dilatation symmetry, meaning a direct expansion of the relativistic equations of motion yields an additional equation compared with those obtained by varying the non-Lorentzian action. This is the NRST Poisson equation, which must therefore be imposed by hand. While not imperative for the construction of the classical theory, it would obviously be desirable to have a formulation where these concerns are resolved, namely that the theory's symmetries are manifest and the Poisson equation can be found from an action.

An improvement is offered by the double field theory (DFT) formulation of supergravity \cite{Hull:2009mi, Hohm:2010pp, Hohm:2011ex, Jeon:2011cn} (for a review, see \cite{Aldazabal:2013sca}). This is a proposal for rewriting the theory in a way that makes T-duality manifest by working on a $2d$-dimensional \emph{doubled} spacetime of signature $(d,d)$ to recover $d$-dimensional Lorentzian physics. The metric and $B$-field are combined into an $O(d,d)$-symmetric object known as the \emph{generalised metric}. One may then consider how the NRST limit fits into this picture \cite{Ko:2015rha, Morand:2017fnv, Cho:2019ofr, Blair:2020gng, Gallegos:2020egk, Lescano:2022ecv, Lescano:2024url, Lescano:2025ixp}\footnote{For a discussion of non-Lorentzian geometry emerging from the Exceptional Field Theory formulation of eleven-dimensional supergravity see \cite{Berman:2019izh, Blair:2021waq}.}. The outcome of this is that the generalised metric is finite in $c$ under the decomposition \eqref{eq: NRST decomp}, meaning that at the bosonic level the NRST limit is simply given by a choice of generalised metric satisfying different conditions than in the relativistic case. One may then use this in the DFT formulation to compute the theory's equations of motion, where (provided one allows for variations of the fields away from the NRST ansatz \cite{Cho:2019ofr}) the Poisson equation is found alongside the equations reproducible from the standard limit of the action \cite{Gallegos:2020egk}. There are, however, some open questions regarding the DFT approach. Chief amongst them is the physical interpretation of the doubled spacetime, particularly with regard to the theory's global structure. A related point is how one recovers $d$-dimensional physics, with the section condition that restricts the theory to the physical spacetime something that must be imposed by hand. While these are not insurmountable problems, it would be beneficial to work with a similar structure directly in $d$-dimensions.

In the context of relativistic supergravity, an alternative to the DFT formulation is to construct the theory using generalised geometry \cite{Hitchin:2003cxu, Gualtieri:2003dx}. Analogously to how standard Einstein gravity arises from the study of structures on the tangent space $T\cal{M}$, it was shown in \cite{Coimbra:2011nw} that by considering structures on the generalised tangent space (which locally takes the form $E = T\cal{M} \oplus T^*\cal{M}$) one naturally constructs the NS-NS sector of ten-dimensional supergravity. The fundamental geometric field, the generalised metric $\cal{G}$, is formally the same as in DFT, and so we retain the properties that made it an appealing framework; however, as the generalised tangent bundle is defined on an ordinary $d$-dimensional manifold $\cal{M}$, we do not have to deal with a doubled spacetime and the associated section condition to recover $d$-dimensional physics. The formalism naturally extends to the inclusion of vector multiplets \cite{Garcia-Fernandez:2013gja, Coimbra:2014qaa}, allowing for the geometrisation of heterotic supergravity. While there is also a considerable mathematically minded literature on generalised geometry \cite{Garcia-Fernandez:2020ope,Severa:2018pag,Streets:2024rfo,Gualtieri:2003dx,Roytenberg:2002nu,Severa:2017oew}, from a physicist's perspective the benefit of the formulation is its ability to provide remarkably compact expressions that are well-adapted to supersymmetry. For instance, in \cite{Kupka:2024vrd} it was shown that the action
\begin{align} \nonumber
    S_{GG} &= \int_{\cal{M}} \Big(\sigma^2 \cal{R}+\bar\Psi_{\dM}\slashed D\Psi^{\dM}+\bar\rho\slashed D\rho-2\bar \Psi^{\dM}D_{\dM}\rho\\ \label{eq: GG full action}
    &\qquad\quad-\tfrac1{768}\sigma^{-2}(\bar\Psi_{\dM}\gamma_{MNP}\Psi^{\dM})(\bar\rho\gamma^{MNP}\rho + 2 \bar\Psi_{\dN}\gamma^{MNP}\Psi^{\dN}) \Big) \ ,
\end{align}
with $\cal{R}$, $\sigma$, $\rho$, and $\Psi^{\dM}$ the generalised geometry variants of the Ricci scalar, dilaton, dilatino, and gravitino respectively\footnote{We shall be more precise about the definition of these in later sections.}, reproduces the full ten-dimensional $\cal{N}=1$ supergravity action\footnote{Which was used to construct the theory's BV formulation in \cite{Kupka:2025ulg}.}. It is far more straightforward to show that \eqref{eq: GG full action} is supersymmetric than in the standard approach, and the full proof of this (including cancellation between the five-fermion terms in the variation of $S_{GG}$) fits on just three pages. 

Given the utility of the generalised geometry approach in the relativistic theory and the flexibility regarding the geometric structures encoded,\footnote{Such as the interesting toy model was constructed in \cite{Kupka:2024tic} where the generalised metric equals the identity.} it is natural to ask whether it can be used to shed light on the non-relativistic string limit by packaging its terms in suitably nice geometric objects. We shall show that by considering the non-Lorentzian geometry as arising from a particular type of generalised metric we can fully reconstruct the NRST limit of ten-dimensional minimal supergravity, including higher fermion terms and supersymmetry transformations, directly from \eqref{eq: GG full action} and its supersymmetry. As the calculation that proves the supersymmetry of \eqref{eq: GG full action} makes no reference to a Lorentzian metric, this allows us to directly show invariance of the full NRST minimal supergravity action, without invoking supersymmetry of the relativistic theory and its finite limit to NRST supergravity. The benefit of such an approach is that it provides a formalism in which Lorentzian and non-Lorentzian supergravity appear, to an extent, to be on equal footing. This can be seen as a realisation of non-relativistic T-duality, where a non-relativistic theory is dual to a Lorentzian one with a null Killing vector \cite{Bergshoeff:2018yvt,Lahnsteiner:2022mag}, in the language of generalised geometry. Furthermore, the ease with which the generalised geometry formalism can accommodate the inclusion of vector multiplets gives a straightforward way to extend the above to the heterotic string's non-relativistic limit \cite{Bergshoeff:2023fcf, Bergshoeff:2025uut, Bergshoeff:2026gwi}.

The rest of this work is structured as follows. We shall start by briefly reviewing the key concepts of generalised geometry in section \ref{sect: GG review}. Following this, in section \ref{sect: NRST Decomp} we detail how the non-relativistic string theory limit fits into generalised geometry and use it to construct the limit of the bosonic sector of ten-dimensional $\cal{N}=1$ minimal supergravity. In section \ref{sect: fermions & susy} we discuss the inclusion of fermions in the theory, and show how results derived in generalised geometry for relativistic supergravity can be used to show the non-Lorentzian theory is supersymmetric. In section \ref{sect: HNRST} we extend this to the NRST limit of heterotic supergravity, which we shall refer to as the HNRST limit, and in section \ref{sect: conclusion} we give our conclusions. To keep the main text as focused as possible, we also include appendices containing supplementary material. In appendix \ref{sect: conventions} we outline the conventions we use in the work, and in appendix \ref{sect: courant bracket} we compute the structure coefficients of the bracket for the orthonormal bases of NRST and HNRST generalised geometry. In appendix \ref{sect: normal NRST expansion} we review the direct expansion of the relativistic action using the NRST field decomposition and show it matches the corresponding action obtained via generalised geometry. Finally, in appendix \ref{sect: variation} we calculate the variation of the NRST generalised metric in terms of the standard non-Lorentzian supergravity variables and show that the supersymmetry transformations obtained by an expansion of the relativistic theory match those given by generalised geometry.

\section{A Brief Review of Generalised Geometry} \label{sect: GG review}

We shall start by briefly reviewing the basics of generalised geometry, using the well-studied relativistic case as an example. A reader familiar with this subject (or one who would prefer to jump straight into its application to non-Lorentzian geometry) may therefore want to skip to section \ref{sect: NRST Decomp}.

The main notion of generalised geometry is captured in the notion of a \emph{Courant algebroid}, a vector bundle $E\to \cal{M}$ equipped with an $\bbm{R}$-linear \emph{bracket} $[\cdot, \cdot]$ on its space of sections, a non-degenerate symmetric bilinear fibrewise \emph{pairing} $\inner{\cdot, \cdot}$ on $E$, as well as the \emph{anchor map}, a vector bundle map $a\colon E \to T\cM$. This data satisfies the following axioms for any sections $V, U, W \in \Gamma(E)$ and any function $f\in C^\infty(\cM)$:
\begin{itemize}
    \item Jacobi: $[V, [U, W]] = [[V, U], W] + [U, [V, W]]$
    \item Derivation: $[V, fU] = a(V) f U + f[V, U]$
    \item Compatibility of bracket and pairing: $a(V) \inner{U, W} = \inner{[V,U], W} + \inner{U, [V,W]}$
    \item Symmetry of the bracket: $[V, U] + [U, V] = \mc D \inner{V, U}$
\end{itemize}
for $\mc D\colon C^\infty(\cM) \to \Gamma(E)$ defined by $\inner{V, \mc D f} = a(V) f$\footnote{In a coordinate basis this gives the one-form part $(\cal{D}f)_{\mu} = \partial_{\mu} f$, and so $\cal{D}$ essentially acts as the extension of the exterior derivative to $E$.}. Due to the inner product on this space, the structure group governing generalised geometry is $O(d, d+n)$, where $\on{dim}\cM=d$ and $n$ is related to possible extra gauge directions (see next paragraph).

Denoting the adjoint of the anchor map by $a^*$, the axioms imply the chain complex
\begin{equation}
    0 \longrightarrow T^*\cM \overset{a^*}{\longrightarrow} E \overset{a}{\longrightarrow} T\cM \longrightarrow 0.
\end{equation}
We call $E$ \emph{exact} if the sequence is exact and \emph{transitive} for $a$ surjective. In both cases, $E$ is locally equivalent to a standard Courant algebroid, which allows us to be explicit. The \emph{exact standard Courant algebroid} is given by 
\begin{equation} \label{eq: std exct ca}
    \begin{split}
        E^\text{exact}_\text{std} &\coloneqq  T\cM \oplus T^*\cM \ , \\
        a(v+ \lambda) &\coloneqq v \ ,  \\
        \inner{v_1+ \lambda_1, v_2 + \lambda_2} &\coloneqq i_{v_1}\lambda_2 + i_{v_2}\lambda_1 \ ,  \\
        [v_1 + \lambda_1, v_2 + \lambda_2] &= \ld_{v_1} v_2 + (\ld_{v_1} \lambda_2 - i_{v_2}d\lambda_1) \ ,
    \end{split}
\end{equation}
which we note is self-dual, and the \emph{transitive standard Courant algebroid} is given by 
\begin{equation}\label{eq:std-trans-ca}
\begin{split}
  E_\text{std}^{\text{transitive}} &\coloneqq TM\oplus T^*M\oplus (\mf g\times M) \ ,\\
    a(v+\alpha+s) &\coloneqq v \ ,\\
    \langle v_1+\lambda_1+s_1,v_2+\lambda_2+ s_2\rangle&\coloneqq i_{v_1}\lambda_2 +i_{v_2}\lambda_1+\tr s_1s_2 \ ,\\
    [v_1+\lambda_1+s_1, v_2+\lambda_2+s_2] &\coloneqq \ld_{v_1}v_2+(\ld_{v_1} \lambda_2-i_{v_2}d\lambda_1+\tr s_2\,ds_1)\\
    &\quad +(\ld_{v_1}s_2-\ld_{v_2}s_1+[s_1,s_2]_\mf g) \ .
\end{split}
\end{equation}
As the sections of $E$ include a part recovering the notion of a standard vector field, it is conventional to refer to them as \emph{generalised vectors}. Since we only consider local data, we remain in this standard setup and simply refer to the standard algebroids as the \emph{generalised tangent bundles}. In this work, we make heavy use of index-free notation that is less common in the supergravity literature than its indexed alternative. This is a conscious choice of the authors, since in generalised geometry vectors and forms are treated on equal footing, and thus the position of indices is often an ambiguous concept. This becomes even more true after the introduction of generalised frames, where now also indices on generalised vectors can be raised and lowered, leading to further ambiguities.

The bracket on $E$ allows the definition of a \emph{generalised Lie derivative} $\gld_V$ for any generalised vector $V\in \Gamma(E)$. Its action on another generalised vector $W \in \Gamma(E)$ is given by 
\begin{equation}
    \gld_V W \coloneqq [V, W] \ ,
\end{equation}
and on functions $f \in C^\infty(\cM)$ it acts via the normal Lie derivative along the anchor of $V$, i.e.
\begin{equation}
    \gld_V f \coloneq \ld_{a(V)} f \equiv a(V) f.
\end{equation}
This definition then extends to arbitrary tensor powers of the (self-dual) generalised tangent bundle via the Leibniz rule. Analogously to the ordinary Lie derivative, the generalised Lie derivative realises the bosonic symmetry algebra via the bracket itself,
\begin{equation}
    [\gld_V, \gld_W] = \gld_{[V, W]} \ .
\end{equation}
The right-hand side is anti-symmetric due to the fact that the generalised Lie derivative has the non-trivial kernel
\begin{equation}
    \gld_{\mc D f} = 0,\quad \forall f \in C^\infty(\cM) \ ,
\end{equation}
which follows from the vanishing action on functions and vectors since $a(\cal{D}f) = 0$ and $d (a^*(\cal{D}f)) = d^2 f = 0$ (as we shall see below, one may also equivalently think of this as a consequence of $\cal{D}f$ generating a trivial gauge transformation of a $B$-field).

To recover familiar notions of geometry, we must introduce fields on the Courant algebroid. It is useful to describe the geometric data abstractly, to gain a better understanding of how the non-relativistic data is encoded in this structure. A \emph{generalised metric} is given by a symmetric vector bundle map $\G\colon E\to E$ squaring to the identity $\G^2 = \on{Id}$. Consequently, the generalised tangent bundle admits an orthogonal decomposition into $\pm1$-eigenbundles of $\G$,
\begin{equation}
    E = C_+ \oplus C_- \ .
\end{equation}
We introduce adapted orthonormal frames $\{\cE_I\} = \{\cE^+_M, \cE^-_{\dM} \}$\footnote{For our index conventions in this and future sections see appendix \ref{sect: conventions}.} for the generalised metric satisfying
\begin{subequations}\label{eq:adapted-frames}
\begin{align}
    \G \big(\cE^+_M\big) &= \cE^+_M \ , \\
    \G \big(\cE^-_{\dM}\big) &= - \cE^-_{\dM} \ .
\end{align}
\end{subequations}
As shown in \cite{Kupka:2024vrd}, to define a consistent \textit{relativistic} $\mc N = 1$ supergravity theory in $d=10$, it is enough to require that 
\begin{enumerate}
    \item $\inner{\cdot,\ \cdot}|_{C_+}$ is of signature $(1,9)$ i.e.\ gives a reduction to a $SO(1, 9) \times SO(9+n, 1) $ subgroup of the structure group $O(10, 10+n)$,
    \item $C_+$ admits a spin structure for the introduction of spinorial fields.
\end{enumerate}
These two conditions ensure the existence of the appropriate Majorana-Weyl spinors over a ten-dimensional Clifford algebra. The construction and invariance of the supergravity theory then rely on the corresponding Fierz identities and other spinor properties, as in the standard set-up.

While the first condition seems to firmly put us into the context of Lorentzian geometry, it is not enough to recover a Lorentzian metric, $B$-field, and gauge connection $A$ on $T\cM$. In order to do so, we need to assume further structure, namely that the anchor map restricts to an isomorphism on $C_+$, i.e.\ that $a|_{C_+}\colon C_+ \overset{\cong}\longrightarrow T\cM$. \emph{Only} then do we recover the geometric fields of Lorentzian $\mc N = 1$ supergravity in the structure of the $+1$ eigenbundle, namely
\begin{equation} \label{eq:rel-c+}
    C_+  = \{ v + (i_v g + i_v B -\tf12 \on{Tr}[A i_v A] ) + i_vA |  v\in T\cM\} \ ,
\end{equation}
for $C_+$\footnote{The structure of $C_-$ for the heterotic generalised tangent bundle is more complicated, and we refer the interested reader to \cite{Kupka:2024vrd}.}. It is the relaxation of this last assumption which will give rise to non-relativistic supergravity, as we will see in section \ref{sect: NRST Decomp}. As the anchor map is an isomorphism onto $T\cal{M}$ we may define a Lorentzian metric on $\cal{M}$ by
\begin{equation}
    g(v , v) = \inv{2} \langle V_+, V_+ \rangle  \ ,
\end{equation}
with $V_{+}$ the element of $C_+$ for which $a(V_+) = v$. In fact, in the Lorentzian case on the standard exact Courant algebroid, which may be understood as the setup where $\mf g = 0$ and $A=0$, we may express the generalised metric of the standard exact Courant algebroid \eqref{eq: std exct ca} via the metric $g$ and the $B$-field in (co-)coordinate frames as
\begin{equation} \label{eq:rel-gen-metric}
  \G = \begin{pmatrix}
    -g\inve1 B & g\inve1 \\
    g - B g\inve1 B & B g\inve1
  \end{pmatrix}.
\end{equation}
Here we understand $g$ as a map $T\cM \to T^*\cM$ via $v\mapsto i_vg$ and similarly for both $B$ and $g\inve1$; in a coordinate basis, this is
\begin{equation}
    B(v)_{\mu} \equiv (i_v B)_{\mu} = v^{\nu} B_{\nu\mu} \ .
\end{equation}
Note that this means we do not view $B(v)$ as a matrix product in the usual sense. Rewriting the generalised metric in index notation gives
\begin{equation} \label{eq: rel gen metric}
    \cal{G} = \begin{pmatrix}
    g^{\mu\rho} B_{\rho\nu} & g^{\mu\nu} \\
    g_{\mu\nu} - B_{\mu\rho} g^{\rho\sigma} B_{\sigma\nu} & - B_{\mu\rho}g^{\rho\nu}
  \end{pmatrix} \ ,
\end{equation}
which is easily obtained by noting that with our conventions the composite map $g^{-1} B$ acts as
\begin{equation}
    (g^{-1}B)(v)^{\mu} = g^{\rho\mu} B(v)_{\rho} = -g^{\rho\mu} B_{\rho \nu} v^{\nu} \ .
\end{equation}
A key point is that the generalised metric can be seen as the orthogonal transformation 
\begin{equation} \label{eq: b twist of g0}
  \G = e^{B} \G_0 e^{-B} \ ,
\end{equation}
of the simpler form
\begin{equation}
  \G_{0} \coloneqq \begin{pmatrix}
    0 & g\inve1 \\
    g & 0
  \end{pmatrix} \ ,
\end{equation}
in terms of the $O(d, d)$-transformation
\begin{equation} \label{eq: exp b map}
    e^B = \begin{pmatrix}
        \on{Id} & 0 \\
        B & \on{Id}
    \end{pmatrix} \ .
\end{equation}
induced by the anti-symmetric field $B$. This transformation shifts the one-form part of a generalised vector,
\begin{equation} \label{eq: B on vector}
    e^B V = v + \lambda + i_v B \ ,
\end{equation}
in such a way that the bilinear pairing is left invariant,
\begin{equation}
    \langle e^B V , e^B W \rangle = \langle V , W \rangle \ .
\end{equation}
The transformations are also Abelian, with
\begin{equation}
    e^{B_1} e^{B_2} = e^{B_1 + B_2} \ ,
\end{equation}
as can be seen from \eqref{eq: B on vector}.

The second piece of bosonic data required to formulate supergravity is the notion of a \emph{generalised dilaton} $\sigma$, which is an everywhere non-vanishing half-density on $\cal{M}$. Later we shall use the notation $H$ for the line bundle of half-densities on our manifold, \textit{i.e.} $\sigma\in\Gamma(H)$. To recover the standard supergravity fields, we impose
\begin{equation} \label{eq: generalised dilaton}
    \sigma^2 = \Omega \, e^{-2\phi} \ ,
\end{equation}
where $\Omega$ denotes the component of the volume form on $\cal{M}$ (in particular, when a Lorentzian metric exists, this is $\Omega = \sqrt{-g}$). We may define integration of $\sigma^2$ as
\begin{equation}
    \int_{\cal{M}} \sigma^2 = \int_{\cal{M}} d^{10}x \, \Omega e^{-2\phi} \ ,
\end{equation}
and so will omit the explicit factor of the volume element in our expressions throughout.

As with conventional Riemannian geometry, we must define a notion of a connection and its associated curvature. A generalised connection on the generalised tangent bundle $E$ is an operator
\begin{equation}
  D \colon \Gamma(E) \to \Gamma(E^* \otimes E) \ ,
\end{equation}
satisfying 
\begin{subequations}
\begin{align}
    D_{fV}W &= fD_VW \ , \\
    D_V(fW) &= a(V)f W + fD_VW \ , \\
    D\inner{V, W} &= \inner{DV, W} + \inner{V, DW} \ .
\end{align}
\end{subequations}
Again, by the Leibniz rule, this extends to arbitrary tensors upon requiring that $ D_Vf = a(V)f$. We define the generalised torsion of the connection by
\begin{equation}
  T(V, W) \coloneqq \gld^D_V W - \gld_V W \ ,
\end{equation}
where $\gld^D$ is the generalised Lie derivative defined above with derivatives replaced by $D$. A quick calculation shows that this can be rephrased as
\begin{equation}
  T(V, W) = D_V W - D_W V + \inner{DV, W} - [V, W] \ .
\end{equation}
In contrast to standard geometry, $T$ is totally antisymmetric. Taking a choice of a frame $\{\cE_I\}$ for $E$, we find that the torsion can be related to the structure coefficients\footnote{Note that these are totally antisymmetric for all frames with constant inner product.}
\begin{equation}
  C_{IJK} \coloneqq \inner{[\cE_I, \cE_J], \cE_K}
\end{equation}
of the Courant algebroid. Introducing the connection coefficients of this basis as
\begin{equation}
  D_I \cE_J = \Gamma\ii{_I^K_J} \cE_K \ ,
\end{equation}
we may express torsion coefficients as
\begin{equation}
  T_{IJK} = -3 \Gamma_{[IJK]} - C_{IJK} \ .
\end{equation}
Asking that $D$ is a torsion-free generalised connection therefore fixes the totally anti-symmetric part of the connection coefficients.

We say that $D$ is compatible with a generalised metric $\G$ and dilaton $\sigma$ if 
\begin{equation}
  D\G = D \sigma = 0 \ .
\end{equation}
The first condition amounts to $D$ preserving the split $E = C_+ \oplus C_-$, which in an adapted frame as in \eqref{eq:adapted-frames} means that
\begin{equation}
    \Gamma_{IM\dM} = \Gamma_{I\dM M} = 0 \ .
\end{equation}
The second condition gives
\begin{equation}
  \Gamma\ii{^I_I_J} = \on{div}_\sigma \cE_J \ ,
\end{equation}
with the divergence operator defined as
\begin{equation} \label{eq: div with sigma}
  \on{div}_\sigma V \coloneqq \sigma\inve2 \gld_V \sigma^2 \ ,
\end{equation}
or
\begin{equation} \label{eq: divergence of gen vector}
    \on{div}_\sigma V = e^{2\phi} \Omega^{-1}  \partial_{\mu} \brac{ e^{-2\phi} v^{\mu} \Omega} \ ,
\end{equation}
in a coordinate basis, with $v = a(V)$. This implies that 
\begin{equation} \label{eq:divergence-op}
  \on{div}_\sigma V = D_I V^I.
\end{equation}
If we additionally require the torsion to vanish, we say that $D$ is a \emph{generalised Levi-Civita connection}. As we saw above, torsion freeness fixes the totally anti-symmetric part of the connection to be
\begin{equation}
    \Gamma_{[IJK]} = -\tf13 C_{IJK}.
\end{equation}
It was shown in \cite{Garcia-Fernandez:2013gja} that a torsion-free generalised connection is available even if the ordinary tangent bundle does not admit a torsion-free connection, such as in the case of string-Newton-Cartan geometry. 

By a simple counting argument, one can see that the above conditions do not determine $D$ uniquely, and so there are infinitely many Levi-Civita connections for each metric and dilaton \cite{Garcia-Fernandez:2016ofz}. In fact, one may show that the generalised Riemann tensor of $D$ depends on this ambiguity. In terms of application to supergravity, it seems well-motivated to ask that this ambiguity is absent: this is achieved by building the theory solely in terms of unique operators in which the undetermined connection components do not appear. For the curvature, this means working with the generalised Ricci tensor and scalar, which are defined in the usual way; we shall give component expressions for these in the next section. The unique operators for the theory's fermions are discussed at length in \cite{Kupka:2024vrd}, and we shall simply state them in section \ref{sect: fermions & susy}.

\section{The Non-Relativistic String Limit of the NS-NS Sector} \label{sect: NRST Decomp}

\subsection{The Geometry}

We will start by finding the effect of the NRST decomposition of supergravity considered in \cite{Bergshoeff:2021bmc} on generalised geometry. At the level of the generalised metric and its eigenspaces, results on this point have previously appeared in the DFT literature \cite{Lescano:2024url}; we will find agreement with these, though of course our interpretation of the results will be slightly different and our discussion will go beyond this earlier work. To take the non-relativistic string limit of the geometry, we split the relativistic vielbein $E^M_{\mu}$ and corresponding orthonormal basis $E^{\mu}_M$ into the longitudinal and transverse pieces
\begin{subequations}
\begin{align}
    E^M_{\mu} &= \{ c \tau^A_{\mu} , e^a_{\mu} \} \ , \\
    E_M^{\mu} &= \{ c \tau_A^{\mu} , e_a^{\mu} \} \ ,
\end{align}
\end{subequations}
which are taken to satisfy the relations
\begin{subequations} \label{eq: vielbein relations}
\begin{align}
    \tau^A_{\mu} e^{\mu}_a &= \tau^{\mu}_A e^a_{\mu} = 0 \ , \\
    e^a_{\mu} e^{\mu}_b &= \delta^a_b \ , \\
    \tau^A_{\mu} \tau^{\mu}_B &= \delta^A_B \ , \\
    \tau^{\mu}_A \tau^B_{\mu} + e^{\mu}_a e^a_{\nu} &= \delta^{\mu}_{\nu} \ .
\end{align}
\end{subequations}
It will prove useful at points to employ a more index-free notation, in which we denote frames by hatted objects, e.g.\ $\tau_A^\mu \mapsto \hat \tau_A$, and coframes without, e.g. $\tau^A_\mu \mapsto \tau^A$.\footnote{We give our conventions for the index-free notation in appendix \ref{sect: conventions}.}

As we saw earlier in \eqref{eq: NRST decomp}, the non-relativistic string limit of the metric and $B$-field is then given in the standard supergravity fields by
\begin{subequations} \label{eq: g and B expansion}
\begin{align} \label{eq: g nl decomp 1}
    g_{\mn} &= c^2 \tau_{\mu}^A \tau^B_{\nu} \eta_{AB} + h_{\mn} \ , \\ \label{eq: g nl decomp 2}
    g^{\mn} &= h^{\mn} + c^{-2} \tau^{\mu}_A \tau^{\nu}_B \eta^{AB} \ , \\ \label{eq: b field nl decomp}
    B_{\mn} &= - c^2 \tau^{A}_{\mu} \tau^B_{\nu} \epsilon_{AB} + b_{\mn} \ ,
\end{align}
\end{subequations}
with $h_{\mn} = e^a_{\mu} e^a_{\nu}$ and $h^{\mn} = e^{\mu}_a e^{\nu}_a$. Inserting this into the relativistic generalised metric \eqref{eq: rel gen metric} gives
\begin{subequations}
\begin{align} \label{eq: NRST GMet}
    \cal{G} &= \cal{T} + \cal{H} + O(c^{-2}) \ , \\ \label{eq: NRST GMet 1}
    \cal{T} &= \begin{pmatrix}
    \tau^{\mu}_+ \tau^+_{\nu} - \tau^{\mu}_- \tau^-_{\nu}  & 0 \\
    2 \big(b_{+(\mu} \tau^+_{\nu)} - b_{-(\mu} \tau^-_{\nu)}\big) & \tau^+_{\mu} \tau^{\nu}_+ - \tau^-_{\mu} \tau^{\nu}_-
    \end{pmatrix} \ , \\ \label{eq: NRST GMet 2}
    \cal{H} &=
    \begin{pmatrix}
        h^{\mu\rho} b_{\rho\nu}  & h^{\mn} \\
        h_{\mn} - b_{\mu\rho} h^{\rho\sigma} b_{\sigma \nu} & - b_{\mu\rho} h^{\rho\nu}
    \end{pmatrix} \ ,
\end{align}
\end{subequations}
or in a more index-free notation
\begin{subequations}
\begin{align}
    \T &= \begin{pmatrix}
      -\epsilon\ii{^A_B} \hat \tau_A \otimes \tau^B & 0\\
      -2 \tensor{\epsilon}{^A_{B}} i_{\hat \tau_A}b \odot \tau^B & -\epsilon\ii{^A_B} \tau^B \otimes \hat \tau_A
    \end{pmatrix} \ , \\
    \Hh &= \begin{pmatrix}
      -h\inve1 b & h\inve1 \\
      h - b h\inve1 b &  bh\inve1
    \end{pmatrix} \ .
\end{align}
\end{subequations}
This is manifestly finite in $c$. We are therefore free to take the $c\to\infty$ limit to define a \emph{non-Lorentzian} generalised metric. As with the relativistic generalised metric, we may understand $\T$ and $\Hh$ as $b$-twisted versions of
\begin{subequations}
\begin{align}
    \T_0 &\coloneqq \begin{pmatrix}
      -\epsilon\ii{^A_B} \hat \tau_A \otimes \tau^B & 0\\
      0 & -\epsilon\ii{^A_B} \tau^B \otimes \hat \tau_A
    \end{pmatrix} \ , \\
    \Hh_0 &\coloneqq \begin{pmatrix}
      0 & h\inve1\\ 
      h & 0 \end{pmatrix} \ ,
\end{align}
\end{subequations}
which are simpler to work with.

It is straightforward to check that this is still a symmetric map that satisfies
\begin{equation}
    \cal{G}^2 = \bbm{1} \ ,
\end{equation}
despite this not being true individually for either $\cal{T}$ or $\cal{H}$\footnote{Or even satisfying a weaker form in which $\bbm{1}$ is replaced by a projection operator.}, and so is still a generalised metric (though not an admissible metric in the language of \cite{Garcia-Fernandez:2013gja}). However, it is easy to see that
\begin{subequations}
\begin{align}
    \cal{T}_0^2 &= \begin{pmatrix} P_t & 0 \\
    0 & P_t^* \end{pmatrix} \ , \\
    \cal{H}_0^2 &= \begin{pmatrix} P_s & 0 \\
    0 & P_s^* \end{pmatrix} \ ,
\end{align}
\end{subequations}
with
\begin{equation}
  \begin{split}
    P_t \coloneqq \hat \tau_A \otimes \tau^A \ , \quad
    P_s \coloneqq h\inve1 \circ h \ ,
  \end{split}
\end{equation}
the projectors onto the longitudinal and transverse directions, respectively. In an adapted frame these are
\begin{equation} \label{eq: t0 and h0 squared}
  \begin{split}
    P_t = \begin{pmatrix}
    \on{Id}_{2\times2} & 0 \\
    0 & 0
  \end{pmatrix} \ ,\quad
  P_s = \begin{pmatrix}
    0 & 0 \\
    0 & \on{Id}_{(d-2) \times (d-2)}
  \end{pmatrix} \ ;
  \end{split}
\end{equation}
since $\cal{G}$, $\cal{T}$, and $\cal{H}$ all mutually commute, the $\pm1$-eigenspaces of $\cal{T}_0$ and $\cal{H}_0$ may be $b$-twisted to recover the eigenspaces of $\cal{G}$, which will therefore naturally split according to the non-Lorentzian decomposition. We shall return to this point shortly.

As shown in \cite{Bergshoeff:2021bmc}, the theory resulting from the NRST limit of supergravity is invariant under the string Galilei symmetries (composed of $SO(1,1) \times SO(8)$ transformations within the longitudinal and transverse sectors, as well as string Galilean boosts mixing them) and a local dilatation symmetry. We must therefore check how these transformations act on the NRST generalised metric \eqref{eq: NRST GMet}. It is clear that $\cal{G}$ is invariant under the $SO(1,1)$ transformations
\begin{subequations} \label{eq: so(1,1)}
\begin{align}
    \delta \tau^{\pm}_{\mu} &= \pm \omega \,\tau^{\pm}_{\mu} \ , \\
    \delta \tau_{\pm}^{\mu} &= \mp \omega \,\tau_{\pm}^{\mu} \ ,
\end{align}
\end{subequations}
where we omit any fields neutral under the transformations, and the $SO(8)$ transformations
\begin{subequations} \label{eq: so(8)}
\begin{align}
    \delta e^a_{\mu} &= \tensor{r}{^a_b} e^b_{\mu} \ , \\
    \delta e^{\mu}_a &= \tensor{r}{_a^b} e_b^{\mu} \ ,
\end{align}
\end{subequations}
with $r_{(ab)}=0$. It is slightly less obvious that it is also invariant under the string Galilean boost transformations \cite{Andringa:2012uz, Bergshoeff:2021bmc}
\begin{subequations}
\begin{align}
    \delta_B e^a_{\mu} &= L\ii{^a_+} \tau^{+}_{\mu} + L\ii{^a_-} \tau^-_{\mu} \ , \\
    \delta_B \tau^{\mu}_{\pm} &= - L\ii{^a_{\pm}} e^{\mu}_a \ , \\
    \delta_B b_{\mn} &= 2 L\ii{^a_{-}} e^a_{[\mu} \tau^-_{\nu]} - 2 L\ii{^a_{+}} e^a_{[\mu} \tau^+_{\nu]} \ ,
\end{align}
\end{subequations}
but one finds that this is indeed the case (note that while neither $\Hh$ nor $\T$ are boost invariant, their sum is). Finally, the generalised metric is invariant under the local dilatation
\begin{subequations} \label{eq: local dilatation}
\begin{align}
    \tau_{\mu}^{\pm\,\prime} &= e^{\alpha(x)} \tau^{\pm}_{\mu} \ , \\
    \tau^{\mu\,\prime}_{\pm} &= e^{-\alpha(x)} \tau_{\pm}^{\mu} \ , 
\end{align}
\end{subequations}
for any function $\alpha(x)$. We must also consider the limit of the generalised dilaton \eqref{eq: generalised dilaton} and its transformation under the theory's symmetries. By taking the usual non-Lorentzian rewriting
\begin{equation} \label{eq: dilaton scaling}
    \phi = \varphi + \ln c \ ,
\end{equation}
which exactly cancels the overall factor of $c$ coming from the scaling of $\Omega$ (which is now the component of the volume form given by $\{\tau^A_{\mu} , e^a_{\mu} \}$), leaving us with
\begin{equation}
    \sigma^2 = \Omega \, e^{-2\varphi} \ .
\end{equation}
It is straightforward to see that the field $\sigma$ is invariant under the symmetries, provided one takes
\begin{equation}
    \varphi' =  \varphi + \omega \ ,
\end{equation}
for the local dilatation. As such, we may always choose to work in a gauge such that the standard non-Lorentzian supergravity dilaton vanishes, though we shall not elect to do this here.

Let us now find the eigenspaces of the generalised metric. This is most straightforwardly done using the method outlined below \eqref{eq: t0 and h0 squared}, \textit{i.e.} finding the eigenspaces of $\cal{T}_0$ and $\cal{H}_0$ and twisting with $b_2$. This yields
\begin{subequations}
\begin{align}
    \cal{T}^+_A &= e^{b} \brac{\delta^+_A \hat \tau_+ - \delta^-_A \tau^+} \ , \\
    \cal{E}^+_a &= \inv{\sqrt{2}} e^{b}\brac{ \hat e_a + e_a } \ ,
\end{align}
\end{subequations}
for $C_+$, with $e^{b}$ defined as in \eqref{eq: exp b map}, and 
\begin{subequations}
\begin{align}
    \cal{T}^-_{\dA} &= e^{b} \brac{\delta^{\dm}_{\dA} \hat \tau_{\dm} + \delta^{\dpp}_{\dA} \tau^{\dm} } \ , \\
    \cal{E}^-_a &= \inv{\sqrt{2}} e^{b}\brac{ \hat e_{\da} - e_{\da} } \ ,
\end{align}
\end{subequations}
for $C_-$, where we allow for the possibility of taking different vector/one-form bases for $C_+$ and $C_-$\footnote{The action of the map $e^b$ and the spatial one-form basis $e_a$/$e_{\da}$ should not be confused in these expressions.}. Note, that we may assemble these into an adapted basis of the form \eqref{eq:adapted-frames}. If we take the two to have the same bases, these have the component expressions
\begin{subequations} \label{eq: C+ basis}
\begin{align}
    \cal{T}^+_{+} &= \tau^{\mu}_+\partial_\mu +(- b_L \tau^-_{\mu} + b_{+a} e^a_{\mu})dx^\mu  \ , \\
    \cal{T}^+_{-} &= - \tau^+_{\mu}dx^\mu \ , \\
    \cal{E}^+_a &= \inv{\sqrt{2}} \brac{e^{\mu}_a\partial_\mu + (e^a_{\mu} + b_{ab} e^b_{\mu} + b_{aA} \tau^A_{\mu})dx^\mu} \ ,
\end{align}
\end{subequations}
for $C_+$ and
\begin{subequations} \label{eq: C- basis}
\begin{align}
    \cal{T}^-_{\dot{+}} &=  \tau^-_{\mu}dx^\mu  \ , \\
    \cal{T}^-_{\dot{-}} &=  \tau_-^{\mu}\partial_\mu + (b_L \tau^+_{\mu} + b_{-a} e^b_{\mu})dx^\mu  \ , \\
    \cal{E}^-_{\dot{a}} &= \inv{\sqrt{2}} \brac{ e^{\mu}_a \partial_\mu +(- e^a_{\mu} + b_{ab} e_{\mu}^b + b_{aA} \tau^A_{\mu})dx^\mu } \ ,
\end{align}
\end{subequations}
for $C_-$. Throughout we shall use the shorthand $b_{01} = b_L$ for convenience. By definition, this basis is orthonormal with respect to the bilinear pairing and satisfies
\begin{align} \label{eq: ortho 1}
    \langle \cal{T}^+_{A} , \cal{T}^+_B \rangle = \eta_{AB} \ , \
    \langle \cal{T}^+_A , \cE^+_b \rangle = 0 \ , \
    \langle \cE^+_a , \cE^+_b \rangle = \delta_{ab} \ ,
\end{align}
and
\begin{align} \label{eq: ortho 2}
    \langle \cal{T}^-_{\dA} , \cal{T}^-_{\dB} \rangle = \eta_{\dA\dB} \ , \
    \langle \cal{T}^-_{\dA} , \cE^-_{\db} \rangle = 0 \ , \ 
    \langle \cE^-_{\da} , \cE^-_{\db} \rangle = \delta_{\da\db} \ ,
\end{align}
with $\langle \cE^+_M , \cE^-_{\dM} \rangle = 0$ for all cross-terms. Here we define $\eta_{AB} = - \eta_{\dA \dB} = \diag(-1,1)$ and $\delta_{ab} = - \delta_{\da\db} = \diag(1, ... \,,1)$. Note that this means we pick up opposing signs when raising and lowering $C_+$ and $C_-$ indices. Importantly, this basis does not individually project each eigenspace to a basis of $T\cal{M}$ under the anchor map $a$, as both $a(\cal{T}^+_-) = a(\cal{T}^-_{\dpp}) = 0$. This seems to be at the heart of the definition of a non-relativistic generalised metric structure, as we will see below.

Now that we understand the structure of the $\pm1$-eigenspaces, we may compute their transformations under the symmetries of the NRST limit. It will be convenient to work in a lightcone basis. It then immediately follows that under the $SO(1,1)$ transformation \eqref{eq: so(1,1)} we have
\begin{subequations} \label{eq: basis so(1,1)}
\begin{align}
    \delta \cal{T}^+_+ &= - \omega \cal{T}^+_+ \ , \\
    \delta\cal{T}^+_- &= \omega \cal{T}^+_- \ , \\
    \delta\cal{T}^-_{\dot{+}} &= - \omega \cal{T}^-_{\dot{+}} \ , \\
    \delta\cal{T}^-_{\dot{-}} &= \omega \cal{T}^-_{\dot{-}} \ ,
\end{align}
\end{subequations}
with the basis vectors not listed invariant, and under the $SO(8)$ transformations \eqref{eq: so(8)} we have
\begin{subequations}
\begin{align}
    \delta\cal{E}^+_a &= r_{ab} \cE^+_b \ , \\
    \delta\cal{E}^-_{\da} &= r_{ab} \cE^-_{\db} \ .
\end{align}
\end{subequations}
More interesting are the string Galilean boosts. After a short computation, we find the transformations of the eigenvectors are
\begin{subequations}
\begin{align}
    \delta \cal{T}^+_+ &= - \sqrt{2} \tensor{L}{^a_+} \cE^+_a \ , \\
    \delta \cal{T}^+_- &= 0 \ , \\
    \delta \cE^+_a &= \sqrt{2} \tensor{L}{^a_+} \cal{T}^+_- \ ,
\end{align}
\end{subequations}
for $C_+$, and
\begin{subequations}
\begin{align}
    \delta \cal{T}^-_{\dot{-}} &= 0 \ , \\
    \delta \cal{T}^-_{\dot{+}} &= - \sqrt{2} \tensor{L}{^a_-} \cE^-_{\da} \ , \\
    \delta \cE^-_{\da} &= - \sqrt{2} \tensor{L}{^a_-} \cal{T}^-_{\dot{+}} \ ,
\end{align}
\end{subequations}
for $C_-$. 

The first point to observe here is that each sector sees a different lightcone boost: $\tensor{L}{^a_+}$ only acts on $C_+$, and $\tensor{L}{^a_-}$ only acts on $C_-$. The second is that, unlike the transformations on the basis of (ordinary) vectors and one-forms, the boosts act on each subspace in a \textit{Lorentzian} manner, with longitudinal and transverse basis vectors exchanged. The local string Galilean transformations for the orthonormal basis of $C_+$ are precisely the local Lorentz transformations one would find for the vielbein of a Lorentzian metric if we impose the constraint $\tensor{L}{^a_-}= 0$ (with the same holding for $C_-$ if instead $\tensor{L}{^a_+}=0$ is used as the constraint). The conjunction of the boost transformation and the induced inner product on $C_+$ leads to a novel structure on $E$. Take the decomposition of any generalised vector $V\in C_+$,
\begin{equation}
 V = V^A \cal{T}^+_A + V^a \cE^+_a \ ,
\end{equation}
with $V^M \coloneqq \eta^{MN}\inner{V, \cE^+_N}$. The inner product on $C_+$ descends to a \emph{Lorentzian inner product} that is invariant under the action of the boosts
\begin{equation} \label{eq: inner product}
  \inner{V_1, V_2} = -(V_1^+V_2^-+ V_1^- V_2^+) + V_1^a V_2^b \delta_{ab} .
\end{equation}
We thus see that the non-Lorentzian generalised metric \eqref{eq: NRST GMet} gives rise to a \emph{Lorentzian structure} on $C_+$. However, in contrast to the relativistic generalised metric, the anchor map on $C_+$ is no longer an isomorphism to $T\cal{M}$; applying it to $V$ leaves us with
\begin{equation}
    a(V) = V^+ \hat{\tau}_+ + \inv{\sqrt{2}} V^a \hat{e}_a \ ,
\end{equation}
and so we can not represent \eqref{eq: inner product} in terms of a Lorentzian metric. As the missing Lorentz transformation maps from $\cal{T}^+_-$ to $\cal{E}^+_a$, it would not preserve the kernel of the anchor map and hence is incompatible with the structure under consideration.

Finally, we turn to the local dilatation transformation \eqref{eq: local dilatation}. The non-trivial transformations are
\begin{subequations}
\begin{align}
    \delta \cal{T}^+_+ &= -\alpha \cal{T}^+_+ \ , \\
    \delta \cal{T}^+_- &= \alpha \cal{T}^+_+ \ , \\
    \delta \cal{T}^-_{\dot{+}} &= \alpha \cal{T}^-_{\dot{+}} \ , \\
    \delta \cal{T}^-_{\dot{-}} &= - \alpha \cal{T}^-_{\dot{-}} \ .
\end{align}
\end{subequations}
Within each subspace these are equivalent to \eqref{eq: basis so(1,1)}, so by combining these transformations we obtain two independent $SO(1,1)$ factors acting on $C_+$ and $C_-$ respectively. Put differently, from the point of view of generalised geometry, the emergent dilatation symmetry is merely a Lorentz transformation of the null spaces induced by the generalised metric. At the level of the eigenspaces we may already consider these transformations independently, meaning this is only relevant once we take the $T\cal{M}$ and $T^*\cal{M}$ bases used in the definition of the eigenspaces to be equal. The transformations of $C_+$ that leave the inner product \eqref{eq: inner product} and the anchor map's kernel invariant form the group $G_+ \subset O(1,d-1)$ defined by the algebra 
\begin{equation}
    \frak{g}_+ = \big\{ \tensor{L}{^M_N} \in \frak{so}(1,d-1) \,|\, \tensor{L}{^a_-} = 0 \big\} \ .
\end{equation}
Something analogous holds for $C_-$, with the group now $G_-\subset O(d-1,1)$ defined by
\begin{equation}
    \frak{g}_- = \big\{ \tensor{L}{^M_N} \in \frak{so}(d-1, 1) \,|\, \tensor{L}{^{\da}_+} = 0 \big\} \ ,
\end{equation}
meaning the non-Lorentzian generalised metric induces a breaking $O(d,d)\to G_+ \times G_-$ of the structure group.

While this hidden (broken) Lorentzian structure seems surprising at first in a non-relativistic theory, it can be neatly placed into the context of T-dualities. Recall that the structure group of the exact Courant algebroid is $O(d,d)$, i.e.\ the structure group associated to T-duality, and hence generalised geometry is expected to naturally encode T-duality, relating different relativistic generalised metrics to each other. This can be seen in the relativistic case where the metric \eqref{eq:rel-gen-metric} naturally transforms under the Buscher rules \cite{Buscher:1987sk}. In the non-relativistic setup, T-duality behaves slightly differently: a non-relativistic background is T-dual to a relativistic one with a null isometry \cite{Bergshoeff:2018yvt,Lahnsteiner:2022mag}, and we see this relation precisely in the above emergence of a Lorentzian structure structure with a distinguished null vector in the non-relativistic generalised metric.

\subsection{Defining Non-Lorentzian Generalised Metrics}\label{subsec:definition}
A conjectural definition of a non-Lorentzian generalised metric for $E$ an exact Courant algebroid is then given by a $\G$ a generalised metric, such that $C_+$ (or equivalently $C_-$) carries an $SO(1,d-1)$-structure and that $\on{ker}a|_{C_+}$ is one-dimensional and boost invariant. 
We then recover the non-relativistic data as follows. Let $\cal{T}^+_-$ be a vector in $\on{ker}a|_{C_+}$. Since $E$ is exact, there exists a $\tau^+$ in $T^*\cM$ such that 
\begin{equation} \label{eq: recover T+-}
  \cal{T}^+_- = - a^* (\tau^+).
\end{equation}
This vector is automatically null as $a \circ a^* = 0$, and we may thus extend $\cal{T}^+_-$ to a null-spacelike basis of the form $\{\cal{T}^+_+, \cal{T}^+_-, \cE^+_a\}$ satisfying
\begin{equation}
  \inner{\cal{T}^+_\pm , \cal{T}^+_\pm} = 0 \ , \quad \inner{\cal{T}^+_+ , \cal{T}^+_-} = -1 \ , \quad \inner{\cal{T}^+_\pm, \cE^+_a} = 0 \ , \quad \inner{\cE^+_a, \cE^+_b} = \delta_{ab} \ .
\end{equation}
Using \eqref{eq: recover T+-} we have
\begin{align} \nonumber
  \inner{\cal{T}^+_+, \cal{T}^+_-} =\,& - \inner{\cal{T}^+_+, a^*(\tau^+)} = - i_{a(\cal{T}^+_+)}\tau^+ \\
  \Longrightarrow &\, i_{a(\cal{T}^+_+)}\tau^+ = 1 \ .
\end{align}
We thus learn that $\hat \tau_+ \coloneqq a(\cal{T}^+_+)$ is the canonical dual to $\tau^+$. Furthermore, setting 
\begin{equation}
  \hat e_a \coloneqq \sqrt{2} \,a(\cE^+_a), \quad h\inve1 \coloneqq \delta^{ab}\hat e_a \hat e_b \equiv \inner{\cE^{+a}, \cE^{+b}} \hat e_a \hat e_b,
\end{equation}
where by the orthogonality conditions on $C_+$ we have
\begin{equation}
  i_{\hat e_a} \tau^+ = - \inner{\cE_a, \cal{T}^-_-} = 0 \ .
\end{equation}
To recover $\tau^-$, we observe that we may solve the set of equations
\begin{equation}
  i_{\lambda} h\inve1 = 0, \quad i_{\hat \tau_+} \lambda = 0,
\end{equation}
and set $\tau^-$ to be a solution of this system. Note that this fixes $\tau_-$ only up to a scale factor, and we thus recognise the emergent dilatation symmetry. Setting 
\begin{equation}
  t \coloneqq - \tau^+ \odot \tau^- \equiv \eta_{AB} \tau^A \tau^B
\end{equation}
recovers the non-relativistic metric $t$ and co-metric $h$. The $b$-field is recovered by noticing that we may invert the anchor map $a$ restricted to the source $\on{Span}\{\cal{T}^+_+, \cE^+_a\}$ and target $\on{Span}\{\hat \tau_+, \hat e_a\}$. This inverse, together with the inner product on $E$, will then recover $b$ as well as $h$ similarly to the relativistic formulation in \ref{eq:rel-c+}. 

\subsection{The Bosonic Action}

We will now move on to show that the bosonic sector of generalised geometry matches that obtained from both the direct non-relativistic expansion \cite{Bergshoeff:2021bmc} (as we review in appendix \ref{sect: normal NRST expansion}) and the DFT approach once the section conditions have been imposed \cite{Gallegos:2020egk, Lescano:2024url}. The bosonic action we shall work with is the straightforward generalisation of the Einstein-Hilbert action to generalised geometry,
\begin{equation} \label{eq: gen EH action}
    S_B = \int_{\mc M}\!\!  \sigma^2 \cal{R} \ ,
\end{equation}
which can be shown to reduce to the ten-dimensional $\cal{N}=1$ supergravity action in the string frame for a relativistic generalised metric \cite{Coimbra:2014qaa,Kupka:2024vrd}. It will be helpful to have an explicit expression for the generalised Ricci scalar; for a given choice of orthonormal frame for the generalised tangent bundle, we have \cite{Severa:2018pag, Streets:2024rfo}
\begin{align} \nonumber
    \cal{R} &= - 2 \eta^{MN} \brac{ \text{div}_{\sigma} \, \cE^+_M} \brac{ \text{div}_{\sigma} \,\cE^+_N} - 4 \eta^{MN} a(\cE^+_M)\brac{ \text{div}_{\sigma}\, \cE^+_N} \\ \label{eq: gen ricci scalar}
    &\qquad + \inv{3} C_{MNP} C^{MNP} + C_{MN\dot{P}} C^{MN\dot{P}} \ .
\end{align}
Let us compute this in terms of the original supergravity fields. The divergence terms exhibit a particularly interesting structure. From the discussion above, we know that in the basis \eqref{eq: C+ basis} both longitudinal elements map to the same vector under the anchor map (or, equivalently, one of the lightcone directions is in its kernel). The divergence of a generalised vector, given in \eqref{eq: divergence of gen vector}, only depends on its vector components, meaning we find the immediate simplification
\begin{subequations}
\begin{align}
    \eta^{AB} \brac{ \text{div}_{\sigma}\, \cal{T}_A^+} \brac{ \text{div}_{\sigma}\, \cal{T}_B^+} &= 0 \ , \\
    \eta^{AB} \, a(\cal{T}^+_A)\brac{ \text{div}_{\sigma}\, \cal{T}^+_B} &= 0 \ .
\end{align}
\end{subequations}
The transverse terms are simple to compute, giving
\begin{align} \nonumber
    -2 \brac{\text{div}_{\sigma}\, \cal{E}^+_a} \brac{\text{div}_{\sigma}\, \cal{E}^+_a} - 4 a(\cE_a^+) \brac{\text{div}_{\sigma}\, \cal{E}^+_a}
    =\,&  - 4 h^{\mn} \partial_{\mu} \varphi \partial_{\nu} \varphi + 4 \nabla_h^2 \varphi \\ \nonumber
    &-   \brac{  \partial_{\mu} e^{\mu}_a + e^{\mu}_a \partial_{\mu} \ln\Omega }^2 \\
    & - 2 e^{\mu}_a \partial_{\mu} \brac{ \partial_{\nu} e^{\nu}_a + e^{\nu}_a \partial_{\nu} \ln\Omega  } \ ,
\end{align}
where we define
\begin{equation}
    \nabla_h^2 \varphi = \Omega^{-1} \partial_{\mu} \brac{\Omega h^{\mn} \partial_{\nu} \varphi } \ .
\end{equation}
It is noteworthy that the purely spatial dilaton kinetic terms, which in the standard approach to the NRST limit arose due to the longitudinal terms being subleading in $c$, appear here due to the novel structure of the anchor map. As we saw above, it is this property that gives the theory its non-Lorentzian character and is key to recovering non-Lorentzian physics.

We now turn to the terms only involving the structure coefficients. The coefficients themselves are computed in appendix \ref{sect: courant bracket nrst}, and from these we quickly find
\begin{align} \nonumber
    \inv{3} C_{MNP} C^{MNP} =\,& \inv{8} \Big(E^c_{ab} E^c_{ab} - 2 E^a_{bc} E^b_{ac} - 8 T^+_{ab} E^a_{+b} - 8 T^+_{+a} T^+_{+a} \\
    & - 2 h_{abc} E^c_{ab} - 4 T^+_{ab} h_{+ab} + \inv{3} h_{abc} h_{abc} \Big) \ ,
\end{align}
and
\begin{align} \nonumber
    C_{MN\dot{P}} C^{MN\dot{P}} = \,& -\inv{8}\Big( 3 E^c_{ab} E^c_{ab} + 2 E^a_{bc} E^b_{ac} - 8 T^+_{a+} T^+_{a+} + 16 T^+_{-a} T^-_{+a} \\
    &+ 8 T^-_{ab} E_{-b}^a - 8 T^+_{ab} h_{+ab} + 4 T^-_{ab} h_{-ab} - 2 h_{abc} E^c_{ab} + h_{abc} h_{abc} \Big) \ ,
\end{align}
where we refer the reader to appendix \ref{sect: conventions} for the definition of the quantities appearing here. Combining these, and neglecting boundary terms to use the equality
\begin{equation}
    \int \sigma^2 \nabla_h^2 \varphi = 2 \int \sigma^2 \, h^{\mn} \partial_{\mu} \varphi \partial_{\nu} \varphi \ ,
\end{equation}
we obtain the action
\begin{align} \nonumber
    \bigintssss \sigma^2 \cal{R} = \bigintssss d^{10}x \,\Omega e^{-2\varphi} &\bigg( 
    - \brac{ \partial_{\mu} e^{\mu}_a + e^{\mu}_a \partial_{\mu} \ln\Omega}^2 - 2 e^{\mu}_a \partial_{\mu} \brac{ \partial_{\nu} e^{\nu}_a + e^{\nu}_a \partial_{\nu} \ln\Omega} \\ \nonumber
    &- \inv{4} E^c_{ab} E^c_{ab} - \inv{2} E^a_{bc} E^b_{ac} - T^A_{ab} E^a_{Ab} - 2 T^+_{-a} T^-_{+a} \\ \label{eq: gg bosonic action components}
    &+ 4 h^{\mn} \partial_{\mu} \varphi \partial_{\nu} \varphi + \inv{2} T^+_{ab} h_{+ab} - \inv{2} T^-_{ab} h_{-ab} - \inv{12} h_{abc} h_{abc} \bigg) \ .
\end{align}
This exactly matches the action obtained by taking a direct non-Lorentzian limit of ten-dimensional $\cal{N}=1$ supergravity, as we review in appendix \ref{sect: normal NRST expansion boson}. On a practical level, one of the benefits of the generalised geometry approach is the relative simplicity in constructing the action compared to the standard method. However, more broadly, it allows us to better understand the theory's structure geometrically, writing the action in terms of an object that is manifestly invariant under the symmetry transformations.

\subsection{The Equations of Motion}

We have successfully recovered the action of the NRST limit: what about its equations of motion? The purely bosonic equations of motion\footnote{In other words, the equations of motion with all fermions set to zero.} obtained from \eqref{eq: gen EH action} for a variation of the generalised metric\footnote{Which we take to be unconstrained other than that $\cal{G} + \delta \cal{G}$ remains a generalised metric.} and dilaton respectively are
\begin{subequations} \label{eq: eom}
\begin{align}
    \cal{R}_{M\dN} &= 0 \ , \\
    \cal{R} &= 0 \ .
\end{align}
\end{subequations}
The expression for $\cal{R}$ in an orthonormal basis was given in \eqref{eq: gen ricci scalar}, and the corresponding formula for the generalised Ricci tensor is \cite{Severa:2018pag}
\begin{align} \nonumber
    \cal{R}_{M\dN} &= a(\cE^+_P)\big(\tensor{C}{_{ M}^P_{\dN}}\big) + \tensor{C}{_M^{P\dQ}} C_{\dN P \dQ} \\
    &\quad+ \tensor{C}{_{M}^P_{\dN}} \, \text{div}_{\sigma}\, \cE^+_P  - a(\cE^-_{\dN}) ( \text{div}_{\sigma}\, \cE^+_{M}) \ .
\end{align}
The first point that we would like to make here is the simplicity of these expressions compared with the standard approach to finding equations of motion in non-Lorentzian theories of gravity. As the structure coefficients are easily computed and take simple forms, it is straightforward to compute the equations of motion in terms of the non-Lorentzian variables. The second is that, as shown in appendix \ref{sect: variation}, requiring that the variation of the non-Lorentzian generalised metric gives another non-Lorentzian generalised metric sets $\delta \cal{G}_{-\dot{+}} = \delta \cal{G}^{+\dot{-}} = 0$, and hence the equation
\begin{equation} \label{eq: extra eom}
    \cal{R}_{+\dot{-}} = 0 \ ,
\end{equation}
follows from the variation of the generic generalised Einstein-Hilbert term but \textit{not} from the right-hand side of \eqref{eq: gg bosonic action components} varied with respect to the vielbein. Explicitly, \eqref{eq: extra eom} is
\begin{align} \nonumber
    0 = \, & e^{2\varphi} \Omega^{-1} \partial_{\mu} \brac{ e^{-2\varphi} \Omega \brac{ \inv{2}e^{\mu a} ( E^a_{+-} - h_{+-a}) + \tau^{\mu}_+ T^+_{+-} }} \\  \nonumber
    &- \tau^{\mu}_- \partial_{\mu} \brac{ e^{2\varphi}\Omega^{-1} \partial_{\nu} \brac{e^{-2\varphi} \Omega \,\tau^{\mu}_+ T^+_{+-} }} \\ \nonumber
    &+ \frac{1}{2} \Big( T^+_{+a} ( E^a_{+-} + h_{+-a}) + T^-_{-a} T^-_{+a} \\
    &- \inv{4} (E^a_{+b} + E^b_{+a} + h_{+ab}) (E^a_{-b} + E^b_{-a} + h_{-ab} ) \Big) \ .
\end{align}
This includes a term of the form
\begin{equation}
    0 = - \inv{2} h^{\mn} \partial_{\mu} \partial_{\nu} b_L + ... \ ,
\end{equation}
and so reproduces the NRST Poisson equation, as noted in \cite{Gallegos:2020egk, Blair:2021waq} in the DFT approach. Similarly to their perspective, we adopt the viewpoint that one should view the NRST limit of ten-dimensional $\cal{N}=1$ supergravity as a particular solution of the equations of motion \eqref{eq: eom} for a generalised metric and generalised dilaton, in a sense putting the non-Lorentzian theory on equal footing with the Lorentzian theory. An argument in favour of this approach is that (as discussed above) the NRST limit is T-dual to the DLCQ of string theory, which at the supergravity level requires Lorentzian backgrounds with a null isometry. However, one would not expect to recover the full set of equations of motion such a solution must satisfy by substituting the most general ansatz with this isometry into the action before taking its variation (as is well-known, for example, from the literature on consistent truncations of supergravity). Instead, one varies the action without the constraint and then imposes it at the level of the equations of motion. This is exactly the case here, as one would expect from the T-duality invariance of the generalised geometry formalism\footnote{In the sense that T-duality transformations act as $O(d,d)$ gauge symmetries of the generalised metric.} \cite{Grana:2008yw}, with the Poisson equation only recovered by imposing the non-Lorentzian form of the solution after varying the general action.

\section{Fermions and Supersymmetry} \label{sect: fermions & susy}

\subsection{The Fermionic Action}

We shall start by defining the fermions of the theory. In the conventional approach to non-Lorentzian supergravity, the construction of spinor fields is somewhat ambiguous; while we may start with the relativistic theory and directly take a limit to reach a sensible action, it is not clear what principles one should use to intrinsically motivate the form of the spinor fields without a spacetime metric. Generalised geometry resolves this using the eigenspaces $C_+$ and $C_-$ of $\cal{G}$, on which we have a well-defined signature $(1,9)$ and $(9,1)$ inner product respectively. Using this we may construct the usual ten-dimensional Majorana-Weyl spinor bundles $S_{\pm}$ for $C_+$ using the gamma-matrices $\{\gamma^A, \gamma^a\}$ with the usual anticommutation relations with respect to the inner product\footnote{We review our spinor conventions in appendix \ref{sect: conventions}.}.

The fermionic action features two fields: the generalised dilatino and the generalised gravitino. The generalised dilatino $\rho$ is defined as a half-density-valued positive-chirality spinor,
\begin{equation}
    \rho\in \Gamma( \Pi S_+ \otimes H) \ .
\end{equation}
Here $\Pi$ denotes parity shift upon interchange of the fields (in other words, they are anticommuting). The gravitino is more subtle. In previous work on relativistic fermions in generalised geometry, it has been defined as
\begin{equation}
    \Psi^{\dM} \in \Gamma( \Pi S_- \otimes C_- \otimes H) \ ,
\end{equation}
so that it has a local $C_-$-valued index, which we have notated explicitly. To make contact with the standard gravitino, we would like to interpret this as a vector index. Let us define $\cal{V}_- = a(C_-)$ to be the part of the tangent bundle mapped to by the anchor map. As $\cal{V}_- = T\cal{M}$ (and so the anchor map is an isomorphism between the two\footnote{In this discussion we are assuming that the theory has no gauge field.}) for the relativistic theory, this leads to no ambiguity. However, in the non-Lorentzian case $\cal{V}_-$ contains only a single lightcone direction, meaning there is a difference between defining $\Psi^{\dM}$ as above and defining it as
\begin{equation} \label{eq: our def of gen gravitino}
    \Psi^{\dM} \in \Gamma( \Pi S_- \otimes \cal{V}_- \otimes H) \ ,
\end{equation}
with $\dM$ now a local $\cal{V}_-$-valued index. In the latter case, the degeneracy of the anchor map implies the constraint
\begin{equation} \label{eq: gravitino constraint}
    \Psi^{\dot{-}} = 0 \ ,
\end{equation}
which is not present in the former. We shall find that this is precisely what we need to match with the direct limit of the relativistic action, which was first considered in \cite{Bergshoeff:2021tfn} and wich we review in appendix \ref{sect: normal NRST expansion fermion}, and so we shall adopt \eqref{eq: our def of gen gravitino} as our definition of the generalised gravitino for the rest of this work. It would be interesting to study this point further and see whether this is required, or if one may work with an unconstrained vector-spinor field and still define a sensible non-Lorentzian supergravity theory.

The quadratic part of the fermionic action is
\begin{equation} \label{eq: gen 2 fermion action}
    S_{F,2} = \int \brac{ \Bar{\rho} \slashed{D} \rho - 2 \bar{\Psi}^{\dot{M}} D_{\dot{M}} \rho + \bar{\Psi}_{\dot{M}} \slashed{D} \Psi^{\dot{M}} }\ ,
\end{equation}
where the derivative operators are defined to be
\begin{subequations} \label{eq: derivative operators}
\begin{align} \label{eq: dilatino operator}
    \slashed{D} \rho &= \gamma^M \cal{L}_{a(\cE_M^+)} \rho - \inv{12} C_{MNP} \gamma^{MNP} \rho \ , \\
    D_{\dot{M}} \rho &= \cal{L}_{a(\cE^-_{\dot{M}})} \rho - \inv{4} C_{\dot{M}NP} \gamma^{NP} \rho - \inv{2} \rho \, \text{div}\, \cE^-_{\dot{M}} \ , \\
    \slashed{D} \Psi^{\dot{M}} &= \gamma^N \cal{L}_{a(\cE^+_N)} \Psi^{\dot{M}} - \inv{12} C_{NPQ} \gamma^{NPQ} \Psi^{\dot{M}} - \tensor{C}{^{\dot{M}}_{\dot{N} P} } \gamma^P \Psi^{\dot{N}} \ .
\end{align}
\end{subequations}
The Lie derivative acts on the half-density part of $\rho$ as
\begin{equation}
    \cal{L}_v \rho = v^{\mu} \partial_{\mu} \rho + \inv{2} \rho \,\partial_{\mu} v^{\mu} \ ,
\end{equation}
and analogously for $\psi^{\dot{M}}$. While helpful from the perspective of generalised geometry, defining our spinor fields as half-densities may appear somewhat strange, but is inspired by \cite{Bergshoeff:1988nn}; to relate these fields to the standard definition of supergravity fermions, we take
\begin{subequations}
\begin{align}
    \rho &= 2^{1/4} \sigma \,\lambda \ , \\
    \Psi^{\dot{M}} &= 2^{1/4} \sigma\,\psi^{\dot{M}} \ ,
\end{align}
\end{subequations}
with the action for $(\lambda, \psi)$ matching the expected form in the relativistic case (throughout this section we shall tend to favour standard local indices on the gravitino instead of dotted ones to clarify the relation to the standard supergravity formulation, though both shall appear).

It is straightforward to use the structure coefficients given in appendix \ref{sect: courant bracket nrst} to write these out explicitly in terms of the standard NRST supergravity fields. To do this, we introduce the chiral components
\begin{subequations}
\begin{align} \label{eq: lambda chiral}
    \lambda_{(\pm)} &= \inv{2}\brac{ \bbm{1} \pm \gamma_{01}} \lambda \ , \\ \label{eq: psi chiral}
    \psi^{M}_{(\pm)} &= \inv{2}\brac{ \bbm{1} \pm \gamma_{01}} \psi^{M} \ .
\end{align}
\end{subequations}
Starting with the dilatino term, we find
\begin{align} \nonumber
    \bigintssss  \bar{\rho} \slashed{D} \rho = \bigintssss d^{10}x &\, \Omega \, e^{-2\varphi} \bigg(
    -2 \Bar{\lambda}_{(+)} \gamma_0 \tau^{\mu}_+ \partial_{\mu} \lambda_{(+)}  +  \Bar{\lambda}_{(-)} \gamma_a e^{\mu}_a \partial_{\mu} \lambda_{(+)} \\ \nonumber
    &+ \Bar{\lambda}_{(+)} \gamma_a e^{\mu}_a \partial_{\mu} \lambda_{(-)} + T^+_{+a} \Bar{\lambda}_{(-)} \gamma_a \lambda_{(+)} + \inv{4} T^+_{ab} \Bar{\lambda}_{(-)} \gamma_0 \gamma_{ab} \lambda_{(-)} \\ \nonumber
    &+ \inv{4} \brac{ 2 E^a_{+b} + h_{+ab}} \Bar{\lambda}_{(+)} \gamma_0\gamma_{ab} \lambda_{(+)}  \\ \label{eq: gg NRST rho action}
    &- \inv{12} \brac{h_{abc} - 3 E^c_{ab}} \Bar{\lambda}_{(-)} \gamma_{abc} \lambda_{(+)}
    \bigg) \ ,
\end{align}
which matches the explicit NRST limit of the quadratic terms in the standard approach discussed in appendix \ref{sect: normal NRST expansion fermion}. As with the dilaton, we obtain the correct structure for the non-Lorentzian kinetic terms from the condition that the anchor map restricted to $C_+$ is not an isomorphism onto the tangent bundle. To compute the mixed gravitino-dilatino terms, it is convenient to note the simplification
\begin{equation}
    \bar{\Psi}^{\dM} D_{\dM} \rho = \sqrt{2} \sigma^2 \brac{ \bar{\psi}^{\dM} a(\cE^-_{\dM})(\lambda) - \inv{4} C_{MN\dP} \bar{\psi}^{\dP} \gamma^{MN} \lambda} \ ,
\end{equation}
of the term using the spinor fields with the density factored out. The constraint \eqref{eq: gravitino constraint} then leads us to
\begin{align} \nonumber
    -2 \bigintssss  \bar{\Psi}^{\dot{M}} D_{\dot{M}} \rho = \bigintssss &d^{10} x \,\Omega e^{-2\varphi} \bigg( 
    - 2 \bar{\psi}^a_{(+)} e^{\mu}_a \partial_{\mu} \lambda_{(-)} - 2 \bar{\psi}^a_{(-)} e^{\mu}_a \partial_{\mu} \lambda_{(+)} \\ \nonumber
    &- \inv{2\sqrt{2}} T^-_{ab} \brac{ \bar{\psi}^+_{(-)} \gamma_{ab} \lambda_{(+)} + \bar{\psi}^+_{(+)} \gamma_{ab} \lambda_{(-)}}\\ \nonumber 
    &+ T^+_{a+} \brac{ \bar{\psi}^a_{(-)} \lambda_{(+)} - \bar{\psi}^a_{(+)} \lambda_{(-)} } + T^+_{ab} \bar{\psi}^a_{(-)} \gamma_{0b} \lambda_{(-)}  \\ \nonumber
    &+ \sqrt{2} T^-_{+a} \bar{\psi}^+_{(+)} \gamma_{0a} \lambda_{(+)}  + \brac{ h_{+ab} - E^a_{+b} - E^b_{+a}} \bar{\psi}^a_{(+)} \gamma_{0b} \lambda_{(+)} \\ \label{eq: gg mixed terms}
    &+ \inv{4} \brac{h_{abc} - 2 E^a_{bc} + E^c_{ab}} \brac{ \bar{\psi}^c_{(+)} \gamma_{ab} \lambda_{(-)} + \bar{\psi}^c_{(-)} \gamma_{ab} \lambda_{(+)} }
    \bigg) \ .
\end{align}
Again, this matches the quadratic terms obtained from the limit of the relativistic action. We note in passing that if one did \textit{not} impose the constraint \eqref{eq: gravitino constraint} on the gravitino, we would find the additional derivative term
\begin{equation}
    S_- \sim \int d^{10}x \, \Omega e^{-2\varphi} \,\bar{\psi}^- \tau_-^{\mu} \partial_{\mu} \lambda \ ,
\end{equation}
which is not present in the expansion of the relativistic action and gives the clearest indication that it is sensible to impose the constraint. Finally, the purely gravitino terms evaluate to 
\begin{align} \nonumber
    \bigintssss  \bar{\Psi}_{\dot{M}} \slashed{D} \Psi^{\dot{M}} = &\int d^{10} x \, \Omega \, e^{-2\varphi} \bigg(
    2 \bar{\psi}^a_{(+)} \tau_+^{\mu} \partial_{\mu} \psi_{(+)}^a -   \bar{\psi}^a_{(+)} e^{\mu}_b \gamma_b \partial_{\mu} \psi^a_{(-)}  \\ \nonumber
    & - \bar{\psi}^a_{(-)} e^{\mu}_b \gamma_b \partial_{\mu} \psi^a_{(+)} - \frac{1}{4} T^+_{ab} \bar{\psi}^c_{(-)} \gamma_{0ab} \psi^c_{(-)} + T^+_{ab} \bar{\psi}^a_{(-)} \gamma_{0} \psi^b_{(-)} \\ \nonumber
    &+ 2 \sqrt{2} T^-_{+a} \bar{\psi}^+_{(+)} \gamma_{0} \psi^a_{(+)} + \sqrt{2} T^-_{ab} \Big( \bar{\psi}^+_{(+)} \gamma_b \psi^a_{(-)} +  \bar{\psi}^+_{(-)} \gamma_b \psi^a_{(+)} \Big) \\ \nonumber
    &- T^+_{+a} \bar{\psi}^b_{(-)} \gamma_a \psi^b_{(+)} -  \frac{1}{4} \brac{2 E^a_{+b} + h_{+ab}} \bar{\psi}^c_{(+)} \gamma_{0ab} \psi^c_{(+)}    \\ \nonumber
    & + \brac{h_{+ab} - 2E^a_{+b}  } \bar{\psi}^a_{(+)} \gamma_0 \psi^b_{(+)}  + \inv{12} \brac{h_{abc} - 3 E^c_{ab}} \bar{\psi}^d_{(+)} \gamma_{abc} \psi^d_{(-)}  \\ \label{eq: gravitino quadratic terms action}
    &- \inv{2}  \brac{2E^a_{bc} - E^c_{ab} + h_{abc}} \bar{\psi}^a_{(+)} \gamma_c \psi^b_{(-)} 
    \bigg) \ .
\end{align}
It is straightforward (if a little tedious) to check that this also matches the direct expansion performed in appendix \ref{sect: normal NRST expansion fermion}, and so we find that the entire set of quadratic fermion terms constructed in the generalised geometry approach to the NRST limit exactly matches what one could obtain from other methods.

To complete the fermionic action, we must consider the quartic fermion terms. These take the compact form
\begin{align} \label{eq: gen 4 fermion action}
    S_{F,4} = - \inv{768} \int  \sigma^{-2}  \Bar{\Psi}_{\dot{M}} \gamma_{PQR} \Psi^{\dot{M}} \brac{ \Bar{\rho} \gamma^{PQR} \rho + 2 \bar{\Psi}_{\dot{N}} \gamma^{PQR} \Psi^{\dot{N}}  }  \ .
\end{align}
It is simple to expand these, and using \eqref{eq: gravitino constraint} we find
\begin{align} \nonumber
    S_{F,4} =  \inv{192} \bigintssss d^{10}x \, \Omega\, e^{-2\varphi} \bigg(& 
    2 \bar{\psi}_{(+)}^b \gamma_a \psi^b_{(-)} \brac{\Bar{\rho}_{(+)} \gamma_a \rho_{(-)} + 2 \bar{\psi}^c_{(+)} \gamma_a \psi_{(-)}^c } \\ \nonumber
    - &2 \bar{\psi}_{(+)}^d \gamma_{abc} \psi^d_{(-)} \brac{\Bar{\rho}_{(+)} \gamma_{abc} \rho_{(-)} + 2 \bar{\psi}^e_{(+)} \gamma_{abc} \psi_{(-)}^e } \\ \nonumber
    +& \bar{\psi}^c_{(+)} \gamma_{0ab} \psi^c_{(+)} \brac{ \Bar{\rho}_{(-)} \gamma_{0ab} \rho_{(-)} + 2 \bar{\psi}^d_{(-)} \gamma_{0ab} \psi^d_{(-)}} \\
    +& \bar{\psi}^c_{(-)} \gamma_{0ab} \psi^c_{(-)} \brac{ \Bar{\rho}_{(+)} \gamma_{0ab} \rho_+ + 2 \bar{\psi}^d_{(+)} \gamma_{0ab} \psi^d_{(+)}}
    \bigg) \ .
\end{align}
When expanded in full, the complete fermion terms are incredibly complicated, and showing that the resulting action is supersymmetric when combined with the equally convoluted bosonic action is a substantial undertaking. In contrast, using generalised geometry we are able to neatly package the terms in such a way that supersymmetry is almost manifest (or, at least, supersymmetry is as manifest as it is in the Lorentzian calculation), as we shall discuss in the next section.

\subsection{Supersymmetry}

Now that we have found both the bosonic and fermionic actions, we can discuss the theory's supersymmetry. In line with the other fermionic fields, we define the supersymmetry parameter as
\begin{equation}
    \epsilon \in \Gamma( \Pi S_- \otimes H ) \ .
\end{equation}
As discussed in section \ref{sect: intro}, it was shown in \cite{Kupka:2024vrd} that the action \eqref{eq: GG full action} is invariant under the transformations
\begin{subequations} \label{eq: susy transformations}
\begin{align}
    \delta \cal{G}_{MN} &= 0 \ , \\
    \delta \cal{G}_{\dM \dN} &= 0 \ , \\
    \delta \cal{G}_{M \dN} &= \inv{2} \sigma^{-2} \bar{\epsilon} \gamma_{M} \Psi_{\dN} \ , \\
    \delta \sigma &= \inv{8} \sigma^{-1} \bar{\epsilon} \rho \ , \\
    \delta \rho &= \slashed{D} \epsilon + \inv{192} \brac{\bar{\psi}_{\dQ} \gamma^{MNP} \psi^{\dQ}} \gamma_{MNP} \epsilon \ , \\ \label{eq: susy transformation of gravitino}
    \delta \Psi_{\dM} &= D_{\dM} \epsilon + \inv{8} \sigma^{-2} \brac{\bar{\Psi}_{\dM} \rho} \epsilon + \inv{8} \sigma^{-2} \brac{\bar{\Psi}_{\dM} \gamma_N \epsilon} \gamma^N \rho \ .
\end{align}
\end{subequations}
While the motivation in that work was finding an efficient method to prove supersymmetry in the relativistic theory, the fact that the non-Lorentzian theory can also be written in precisely this form means that the same supersymmetry transformations must also leave the non-Lorentzian theory invariant. Therefore, provided that \eqref{eq: susy transformations} is compatible with the non-Lorentzian decomposition, we have shown that the non-Lorentzian supergravity theory is supersymmetric at all orders in fermions.

To relate the transformations \eqref{eq: susy transformations} to those of the usual supergravity fields, we must explicitly compute the components of $\delta\cal{G}$ in the $C_{\pm}$ basis, as we do in appendix \ref{sect: variation}. Writing the supersymmetry parameter as
\begin{equation}
    \epsilon = 2^{3/4} \sigma \bm{\epsilon} \ ,
\end{equation}
we see that the transformation of the generalised metric matches the vielbein and $b$-field transformations in \cite{Bergshoeff:2021tfn} obtained via an expansion of the relativistic supersymmetry transformations (after matching conventions between the two). Similarly, the generalised dilaton transformation in terms of $\lambda$ and $\bm{\epsilon}$ is
\begin{equation}
    \delta \sigma = \inv{4} \sigma \brac{\bar{\bm{\epsilon}}_{(+)} \lambda_{(-)} + \bar{\bm{\epsilon}}_{(-)} \lambda_{(+)} } \ ,
\end{equation}
and in the appendix we also show this matches that found from the expansion of the relativistic theory.

The clear barrier to the compatibility of supersymmetry with the non-Lorentzian geometry is the gravitino constraint
\begin{equation}
    \Psi^{\dot{-}} = \Psi_{\dot{+}} = 0 \ ,
\end{equation}
which requires $\delta \Psi_{\dot{+}} = 0$ under \eqref{eq: susy transformation of gravitino}. As the final two terms vanish on the constraint, this is equivalent to imposing
\begin{equation} \label{eq: susy param constraint}
    D_{\dot{+}} \epsilon = 0 \ .
\end{equation}
Using \eqref{eq: derivative operators} (and noting that, as before, the derivative term vanishes due to the generalised basis vector being in the kernel of the anchor map), we find this is equivalent to
\begin{equation}
    0 = 4 T^-_{+a} \gamma_{0a} \epsilon_+ - T^-_{ab} \gamma_{ab} \epsilon \ .
\end{equation}
We may solve this either by taking
\begin{equation} \label{eq: torsion constraints}
    T^-_{ab} = 0 \ , \  T^-_{+a} = 0 \ ,
\end{equation}
or
\begin{equation} \label{eq: torsion constraint 2}
    T^-_{ab} = 0 \ , \ \epsilon_+ = 0 \ .
\end{equation}
These conditions are identical to those found by requiring that the divergent terms in the fermions' supersymmetry transformations vanish, as was done in \cite{Bergshoeff:2021tfn}. The former condition was considered in that work, whilst the latter is reminiscent of the half-maximal supersymmetry condition studied in \cite{Bergshoeff:2024nin} in the context of the M2-brane limit of eleven-dimensional supergravity. It was also shown in \cite{Bergshoeff:2021tfn} that the torsion constraints \eqref{eq: torsion constraints} are invariant under the non-Lorentzian supersymmetry transformations of the vielbein, and so no further constraints must be imposed for these to hold. The only requirement the non-Lorentzian geometry imposes on the bosonic transformations is
\begin{equation}
    \delta \cal{G}_{- \dot{+}} = 0 \ ,
\end{equation}
but this is automatically enforced by $\Psi_{\dot{+}}=0$. We therefore find an identical supersymmetry structure from the generalised geometry transformations and those obtained via a limit, cementing the fact that the two methods land on an identical theory.

\section{Extending to the Heterotic String} \label{sect: HNRST}
One of the benefits of the generalised geometry approach to $\cal{N}=1$ supergravity is that it is trivial to extend it to include vector multiplets by using the standard transitive Courant algebroid \eqref{eq:std-trans-ca}. Recall from section \ref{sect: GG review} that the structure group is enhanced from $O(d,d)$ to $O(d,d+n)$ through the inclusion of $\frak{g}$. In the relativistic case, it can be shown that this starting point completely reproduces heterotic supergravity, as was first derived in \cite{Coimbra:2014qaa} and later shown in detail in \cite{Kupka:2024vrd}.

The relativistic generalised metric with the gauge field included is \cite{Hohm:2011ex}\footnote{We have altered the sign of some terms to fit with our conventions.}
\begin{align}
    \cal{G} = \begin{pmatrix}
         g^{\mu\rho} W_{\rho\nu} & g^{\mn} & -g^{\mu\rho} A_{\rho \beta} \\
        g_{\mn} + g^{\rho\sigma} W_{\rho\mu} W_{\sigma\nu} - A^{\gamma}_{\mu} A_{\nu\gamma} &  g^{\nu\rho} W_{\rho\mu} & -\brac{ W_{\rho\mu} g^{\rho\sigma} A_{\sigma\beta} + A_{\mu\beta} } \\
          -\brac{W_{\rho\nu} g^{\rho\sigma} A_{\sigma}^{\alpha} + A_{\nu}^{\alpha}} & -g^{\nu\rho} A^{\alpha}_{\rho} & -\delta^{\alpha}_{\beta} + g^{\rho\sigma} A^{\alpha}_{\rho} A_{\sigma\beta}
    \end{pmatrix} \ ,
\end{align}
where we use the Killing form $\kappa_{\alpha\beta}$ to raise and lower gauge indices, and take
\begin{equation}
    W_{\mn} = B_{\mn} - \inv{2} A_{\mu}^{\alpha} A_{\nu\alpha} \ .
\end{equation}
In coordinate-free notation, this is
\begin{equation} \label{eq:het-gen-metric}
\G = \begin{pmatrix}
  g^{-1} W^T & g^{-1} & -g^{-1}\tr[A\,\cdot] \\
  g + W g^{-1} W^T - \tr \brac{A \otimes A} & W g^{-1} & -\tr(A\,\cdot) - W g^{-1}\tr(A\,\cdot) \\
  - A - A g^{-1} W^T & - A g^{-1} & -\on{Id_{\mf g}} + A g^{-1}\tr(A\,\cdot)
  \end{pmatrix},
\end{equation}
where as above we have
\begin{subequations}
\begin{align}
  W &= B - \inv{2} \tr \brac{A \otimes A} \ , \\
  W^T &= - B - \inv{2} \tr \brac{A \otimes A} \ .
\end{align}
\end{subequations}
In addition to the $B$-field transformation \eqref{eq: exp b map} (which is trivially extended to the $O(d,d+n)$ heterotic case), we may define a similar transformation in terms of the $\frak{g}$-valued one-form $A$ by
\begin{equation}
    e^A (v + \lambda + s) = v + \brac{\lambda - \inv{2} \tr (A i_v A) + \tr (As) } + (s - i_v A) \ ,
\end{equation}
or
\begin{equation}
    e^A = \begin{pmatrix}
        \on{Id} & 0 & 0 \\
        - \inv{2} \tr A \otimes A & \on{Id} & \tr(A.) \\
        -A & 0 & \on{Id}_{\frak{g}}
    \end{pmatrix} \ ,
\end{equation}
when written as a matrix. As this is an $O(d,d+n)$ transformation, it preserves the inner product. It is straightforward to check that the $A$- and $B$-field transformations commute,
\begin{equation}
    [e^A , e^B] = 0 \ ,
\end{equation}
and that
\begin{equation}
    e^{A+B} \equiv e^A e^B = \begin{pmatrix}
        \on{Id} & 0 & 0 \\
        W & \on{Id} &  \tr(A.) \\
        -A & 0 & \on{Id}_{\frak{g}}
    \end{pmatrix} \ .
\end{equation}
As the two commute, this notation is unambiguous. We can therefore understand the generalised metric \eqref{eq:het-gen-metric} as a $B$- and $A$-twisted version of a standard generalised metric
\begin{equation}
  \G_0 \coloneqq \begin{pmatrix}
    0 & g\inve1 & 0\\
    g & 0 & 0 \\
    0 & 0 & -\on{Id}_{\mf g}
  \end{pmatrix} \ ,
\end{equation}
with
\begin{equation} \label{eq: het gen met twist}
  \cal{G} = e^{B+A}  \cal{G}_0 e^{-(B+A)},
\end{equation}
which reduces to \eqref{eq: b twist of g0} when $A=0$. We discussed in section \ref{sect: GG review} that the $B$-field transformations are Abelian,
\begin{equation}
  e^{B_1 + B_2} = e^{B_1}e^{B_2} . 
\end{equation}
This is not the case for the $A$-field transformations; instead, we have 
\begin{equation} \label{eq: non-abelian of A}
  e^{A_1 + A_2} = e^{A_1}e^{A_2}e^{C_{12}} \ ,
\end{equation}
with $C_{12}$ a $B$-field transformation defined by
\begin{equation} \label{eq: B from A}
  C_{12} = \tf12 \tr A_1 \wedge A_2 \ ,
\end{equation}
which will prove to be crucial momentarily.

We would like to find the heterotic string's NRST limit, which we shall refer to as the HNRST limit to differentiate it from the one considered above. Following \cite{Bergshoeff:2023fcf} we expand the relativistic vielbein $\{E^M \}$ of $g_{\mn}$ in terms of a basis of one-forms $\{\tau^A , e^a \}$ as
\begin{subequations} \label{eq: het viel expansion}
\begin{align}
    E^-_{\mu} &= c \tau_{\mu}^- \ , \\
    E^+_{\mu} &= -\frac{c^3}{4} v_-^2 \tau_{\mu}^- + c \tau_{\mu}^+ \ , \\
    E^a_{\mu} &= e^a_{\mu} \ ,
\end{align}
\end{subequations}
with the corresponding orthonormal basis
\begin{subequations} \label{eq: het tang basis expansion}
\begin{align}
    E^{\mu}_- &= \frac{c}{4} v_-^2 \tau_+^{\mu} + c^{-1} \tau_-^{\mu} \ , \\
    E^{\mu}_+ &= c^{-1} \tau^{\mu}_+ \ , \\
    E^{\mu}_a &= e^{\mu}_a \ .
\end{align}
\end{subequations}
These lead to the expansions
\begin{subequations} \label{eq: het metric expansion}
\begin{align}
    g_{\mn} &= \frac{c^4}{2} v_-^2 \tau^-_{\mu} \tau^-_{\nu} - 2 c^2 \tau^+_{(\mu} \tau^-_{\nu)} + h_{\mn} \ , \\
    g^{\mn} &= - \frac{v_-^2}{2} \tau^{\mu}_+ \tau^{\nu}_+ + h^{\mn} - 2 c^{-2} \tau^{(\mu}_+ \tau^{\nu)}_- \ ,
\end{align}
\end{subequations}
of the metric and its inverse. Additionally, we take the decompositions
\begin{subequations}
\begin{align}
    A_{\mu}^{\alpha} &= c^2 v_-^{\alpha} \tau^-_{\mu} + a_{\mu}^{\alpha} \ , \\
    B_{2} &= - \frac{c^2}{2} \epsilon_{AB} \tau^A \wedge  \tau^B + \frac{c^2}{2} \tr\brac{ v_-\tau^- \wedge a} + b_2 \ ,
\end{align}
\end{subequations}
of the form-fields. With these conventions we have $\tau^{\mu}_- a_{\mu} = 0$, and we use the shorthand $v_-^2 = v_-^{\alpha} v_{-\alpha}$. Let us use the notation $A = c^2 \cal{A} + a$ and $B_2 = c^2 \cal{B}_2 + b_2$ to refer to the form-field expansions. The reason for the additional term in the expansion of $B_2$ may be seen from considering \eqref{eq: het gen met twist}. Using the properties of $e^A$ and $e^B$ outlined above, we see that
\begin{equation}
    e^{B+A}  = e^{b+a} e^{c^2 \cal{A} + c^2 ( \cal{B} + \cal{C} )} \ ,
\end{equation}
where using \eqref{eq: non-abelian of A} and \eqref{eq: B from A} we see that
\begin{equation}
    \cal{C} = - \inv{2} \tr \brac{v_- \tau^- \wedge a } \ .
\end{equation}
Hence, by defining $\Tilde{
\cal{B}} = \cal{B} + \cal{C}$ we find that the divergent part of the $B$-field twist takes the form
\begin{equation}
    \Tilde{\cal{B}}_2 = - \frac{c^2}{2} \epsilon_{AB} \tau^A \wedge \tau^B \ ,
\end{equation}
exactly as it did for the non-heterotic case. The combination $\cal{B} + \cal{C}$ is just the divergent part of the effective $B$-field that the string worldsheet couples to, and so this form is essential to ensure the limit taken is the BPS decoupling limit associated with the fundamental string (as was noted in \cite{Bergshoeff:2026gwi}).

With this in hand, we may rewrite the generalised metric as
\begin{subequations}
\begin{align}
    \cal{G} &= e^{b+a}  \Tilde{\cal{G}}_0 e^{-(b+a)} \ , \\
    \Tilde{\cal{G}}_0 &= e^{c^2 (\Tilde{\cal{B}} + \cal{A}) } \cal{G}_0 e^{-c^2 (\Tilde{\cal{B}} + \cal{A}) } \ .
\end{align}
\end{subequations}
The twist acting on $\Tilde{\cal{G}}_0$ is finite, and so any divergences will come purely from the second line. We recognise this to be of the same form as \eqref{eq: het gen met twist}, meaning this lets us compute the limit by simply replacing all occurrences of $A$ and $B$ in the generalised metric \eqref{eq:het-gen-metric} with $c^2 \cal{A}$ and $c^2 \Tilde{\cal{B}}$ and expanding the metric using \eqref{eq: het metric expansion}. 

Working through, we find that $\Tilde{\cal{G}}_0$ is \emph{finite} in $c$, with the result\footnote{It was claimed in \cite{Lescano:2024url, Lescano:2025ixp} that the generalised metric is divergent under the decomposition \eqref{eq: het viel expansion}; however, we believe that this is due to an error in the form of the expansion of the orthonormal vector basis in these works as it differs from \eqref{eq: het tang basis expansion}.}
\begin{equation} \label{eq: tilde g 0}
    \Tilde{\cal{G}}_0 = \begin{pmatrix}
      -\epsilon\ii{^A_B}\hat \tau_A \otimes \tau^B &  h\inve1 - \frac{v_-^2}{2} \tau_+ \otimes \tau_+ & \hat \tau_+ \otimes \tr[v_-\, \cdot ] \\
      h & -\epsilon\ii{^A_B}\tau^B \otimes \hat \tau_A& 0\\
      0 & v_- \otimes \hat \tau_+ & -\on{Id_{\mf g}}
    \end{pmatrix} \ .
\end{equation}
We may then find the eigenspaces of $\Tilde{\cal{G}}_0$ and twist by the finite form-fields to obtain the eigenspaces of $\cal{G}$. For $C_+$ these are easily found to be
\begin{subequations} \label{eq: het basis 1}
\begin{align}
    \cal{T}^+_+ &= e^{b+a}  \hat{\tau}_+ \ , \\
    \cal{T}^+_- &=  e^{b+a}  \brac{ \frac{v_-^2}{8} \hat{\tau}_+ -\tau^+ - \inv{2} v_- } \ , \\
    \cE^+_a &= \inv{\sqrt{2}} e^{b+a}  \brac{ \hat{e}_a + e^a} \ ,
\end{align}
\end{subequations}
while for $C_-$ we get
\begin{subequations} \label{eq: het basis 2}
\begin{align}
    \cal{T}^-_{\dot{+}} &= e^{b+a} \tau^- \ , \\
    \cal{T}^-_{\dot{-}} &= e^{b+a} \hat{\tau}_- \ , \\
    \cE^-_{\dot{a}} &= \inv{\sqrt{2}} e^{b+a} \brac{\hat{e}_a - e^a} \ , \\
    \cE^-_{\alpha} &= e^{b+a} \brac{ t_{\alpha} - \inv{2} \hat{\tau}_+ v_{-\alpha}} \ ,
\end{align}
\end{subequations}
where the definition of the $\frak{g}$-basis $t_{\alpha}$ is given in appendix \ref{sect: conventions}. 
We note that these can again be assembled into adapted frames of the form \eqref{eq:adapted-frames}, where now the $C_-$-index $\dM$ runs over $\dA, \da$ and $\alpha$, i.e. it now includes the gauge indices. It is straightforward to check that these still satisfy the orthonormality conditions \eqref{eq: ortho 1} and \eqref{eq: ortho 2}, with the additional inner products
\begin{equation}
    \langle \cE^-_{\alpha} , \cE^-_{\beta} \rangle = \kappa_{\alpha\beta} \ , \ \langle \cE^-_{\alpha} , \cE^+_{M} \rangle = \langle \cE^-_{\alpha} , \cE^-_{\dM} \rangle = 0 \ ,
\end{equation}
for $\dM\neq0$. The structure of the anchor map differs here compared to the NRST case, with
\begin{equation} \label{eq: non-vanishing anchor map}
    a(\cal{T}^+_-) = \frac{v_-^2}{8} \hat{\tau}_+ \ ,
\end{equation}
instead of vanishing. As this is proportional to $a(\cal{T}^+_+)$ there is still a vector in the kernel of the anchor map, which now takes the form 
\begin{equation}
    \cal{T}^+_{\text{ker.}} = \cal{T}^+_- - \frac{v_-^2}{8} \cal{T}^+_+ \ .
\end{equation}
The norm of this vector is
\begin{equation}
    \langle \cal{T}^+_{\text{ker.}} , \cal{T}^+_{\text{ker.}} \rangle = \frac{v_-^2}{4} \ ,
\end{equation}
and is therefore deformed from null to timelike\footnote{As in our conventions $v_-^2 = \kappa_{\alpha\beta} v_-^{\alpha} v_-^{\beta}$, with the Killing form $\kappa$ negative-definite.} with respect to the inner product by the leading component of the gauge field's decomposition. Notably, the anchor map is still not surjective on $C_+$, since we do not find $\hat \tau_-$ in its image. The differences extend to $C_-$, where we see that the gauge-component of the basis has a non-trivial map,
\begin{equation}
    a(\cE^-_{\alpha}) = - \inv{2} v_{-\alpha} \hat{\tau}_+ \ .
\end{equation}
Said differently, in the non-Lorentzian case the gauge algebra $\mf g$ is embedded non-trivially, which seems to be an important point that should be studied further: we leave this task to future work. We note in passing that it was the choice of decomposition \eqref{eq: het viel expansion} (in particular, the choice of whether the divergent part of $A$ lay along $\tau^+$ or $\tau^-$) that gave us a result in which the $+1$-eigenspace of $\Tilde{\cal{G}}_0$ is altered compared with its form for $A=0$\footnote{This is to be contrasted with $\cal{T}^-_{\dA}$, which takes the same form as in the regular NRST limit if we set $a=0$.}. It would be interesting to see if this is forced upon us, or if one could find a modified expansion in which the reverse is true.

We also want to briefly comment on the compatibility of this heterotic generalised metric with our conjectural definition of a non-Lorentzian structure in section \ref{subsec:definition}. We see that $C_+$ is modified such that it no longer admits a vector that is both null \emph{and} in the kernel of the anchor map, seemingly spoiling our definition. Notice, however, that $C_-$ still admits such a vector and we thus refine our definition slightly: a non-relativistic generalised metric is a generalised metric with a structure group which is a subgroup of $SO(1, d-1) \times SO(d-1+n, 1)$, such that the anchor map restricted to $C_+$ has a one-dimensional kernel and either $C_+$ or $C_-$ admits a null vector in the kernel of the anchor. We can then repeat our discussion in \ref{subsec:definition} adapted to the appearance of the gauge degrees of freedom to recover the ordinary geometric fields.

In appendix \ref{sect: courant bracket hnrst} we compute the structure coefficients of the Courant bracket with purely $C_+$ indices and two $C_+$ indices. From this, we can use \eqref{eq: gen ricci scalar} to compute the bosonic action in the component fields. The divergence terms are altered due to the non-vanishing anchor map \eqref{eq: non-vanishing anchor map}. Defining a condensed object
\begin{equation}
    D\cdot \tau_+ = \partial_{\mu} \tau^{\mu}_+ - 2 \tau^{\mu}_+ \partial_{\mu} \phi + \tau^{\mu}_+ \partial_{\mu} \ln\Omega \ ,
\end{equation}
for convenience, we find the new $v_-$-dependent terms
\begin{align} \nonumber
    &4\brac{ \text{div}_{\sigma} \,\cal{T}^+_+ \text{div}_{\sigma} \, \cal{T}^+_- + a(\cal{T}^+_+) \brac{\text{div}_{\sigma} \, \cal{T}^+_- } + a(\cal{T}^+_-) \brac{\text{div}_{\sigma} \, \cal{T}^+_+ } } \\ \nonumber
    =\, & \frac{v_-^2}{2} \brac{(D\cdot \tau_+)^2 + 2 \tau^{\mu}_+ \partial_{\mu} (D\cdot \tau_+)} + (D\cdot \tau_+) \tau^{\mu}_+ \partial_{\mu} (v_-^2) \\
    &+\inv{2} \tau^{\mu}_+ \tau^{\nu}_+ \partial_{\mu} \partial_{\nu} (v_-^2) + \inv{2} \brac{\tau^{\mu}_+ \partial_{\mu} \tau^{\nu}_+ } \partial_{\nu} (v_-^2) \ .
\end{align}

Let us now turn to the structure coefficient terms. These evaluate to
\begin{align} \nonumber
    \inv{3} C_{MNP} C^{MNP} =  \inv{8} \bigg( &\inv{3} \Tilde{h}_{abc} \Tilde{h}_{abc} - 2 \Tilde{h}_{abc} E^c_{ab} + E^c_{ab} E^c_{ab} - 2 E^a_{bc} E^b_{ac} \\ \nonumber
    &- 8 \tT^+_{ab}  \brac{E^a_{+b} + \inv{2} \Tilde{h}_{+ab} } - 8 \tT^+_{+a} \tT^+_{+a} \\ 
    &- \frac{v_-^2}{2} \brac{\Tilde{h}_{+ab} + E^a_{+b} - E^b_{+a}}^2 \bigg) \ ,
\end{align}
and
\begin{align} \nonumber
    C_{MN\dP} C^{MN \dP} = \inv{8} \bigg(& 
    - \Tilde{h}_{abc} \Tilde{h}_{abc} + 2 \Tilde{h}_{abc} E^c_{ab} - 3 E^c_{ab} E^c_{ab} - 2 E^a_{bc} E^b_{ac} \\ \nonumber
    &+ 8 \tT^+_{+a} \tT^+_{+a} - 16 T^-_{+a} \tT^+_{-a}  + 8\Tilde{h}_{+ab} \tT^+_{ab}  \\ \nonumber
    & - 8 T^-_{ab} \brac{ E^a_{-b} + \inv{2} \Tilde{h}_{-ab}} + 8 \tr\brac{ v_- f_{+a}} \tT^+_{+a} \\ \nonumber
    &+ 2 \tr\brac{ v_- f_{ab}} \brac{ \Tilde{h}_{+ab} + 2 E^a_{+b}} \\ \nonumber
    &- 4 \tr \brac{ (\nabla_+ v_-)^2 - 2 \nabla_a v_- f_{+a} - \inv{2} f_{ab} f_{ab} } \\ \nonumber
    &+ v_-^2 \bigg[ 
    4 T^-_{+a} \brac{ E^a_{+-} - \Tilde{h}_{+-a}} + \brac{\Tilde{h}_{+ab} + E^a_{+b} + E^b_{+a}}^2 \\
    &+ \inv{2} \brac{\Tilde{h}_{+ab} + E^a_{+b} - E^b_{+a}}^2 - 2 \tr\brac{ f_{+a} f_{+a}} \bigg] \bigg) \ ,
\end{align}
where our notation here is explained in appendix \ref{sect: conventions}. The bosonic action is then 
\begin{align} 
\begin{split}
    S_{GG} = \bigintssss d^{10}x \,\Omega e^{-2\varphi} &\bigg( 
    - \brac{ \partial_{\mu} e^{\mu}_a + e^{\mu}_a \partial_{\mu} \ln\Omega}^2 - 2 e^{\mu}_a \partial_{\mu} \brac{ \partial_{\nu} e^{\nu}_a + e^{\nu}_a \partial_{\nu} \ln\Omega} \\ 
    &+ \frac{v_-^2}{2} \brac{(D\cdot \tau_+)^2 + 2 \tau^{\mu}_+ \partial_{\mu} (D\cdot \tau_+)} + (D\cdot \tau_+) \tau^{\mu}_+ \partial_{\mu} (v_-^2) \\ 
    &+\inv{2} \tau^{\mu}_+ \tau^{\nu}_+ \partial_{\mu} \partial_{\nu} (v_-^2) + \inv{2} \brac{\tau^{\mu}_+ \partial_{\mu} \tau^{\nu}_+ } \partial_{\nu} (v_-^2) \\ 
    &  - \inv{4} E^c_{ab} E^c_{ab} - \inv{2} E^a_{bc} E^b_{ac} - \tT^+_{ab} E^a_{+b} - \tT^-_{ab} E^a_{-b}  \\ 
    &+ \inv{2} \tT^+_{ab} \Tilde{h}_{+ab}  - \inv{12} \Tilde{h}_{abc} \Tilde{h}_{abc} + 4 h^{\mn} \partial_{\mu} \varphi \partial_{\nu} \varphi \\ 
    &+ \tr\brac{ v_- f_{+a}} \tT^+_{+a} + \inv{4} \tr\brac{ v_- f_{ab}} \brac{ \Tilde{h}_{+ab} + 2 E^a_{+b} }\\
    &+ \frac{v_-^2}{8} \bigg[ 4 T^-_{+a} \brac{ E^a_{+-} - \Tilde{h}_{+-a}} + \Tilde{h}_{+ab} \Tilde{h}_{+ab} + 2 \brac{ E^a_{+b} E^a_{+b} + E^a_{+b} E^b_{+a}} \bigg] \\
    &- \inv{2}\tr\bigg( (\nabla_+ v_-)^2 - 2 \nabla_a v_- f_{+a} - \inv{2} f_{ab} f_{ab} + \frac{v_-^2}{2} f_{+a} f_{+a} \bigg) \bigg) \ ,
\end{split}
\end{align}
which reduces to \eqref{eq: gg bosonic action components} when $v_- = a = 0$. While we shall not present the full fermionic action\footnote{We leave this to the particularly eager reader.}, to give a flavour of this we may use \eqref{eq: dilatino operator} to find the purely dilatino part of the action. A quick computation gives
\begin{align} \nonumber
    S_{\rho} = \bigintssss d^{10}x \,\Omega e^{-2\varphi} \bigg(&
    - 2 \bar{\lambda}_{(+)} \gamma_0 \tau^{\mu}_+ \partial_{\mu} \lambda_{(+)} - \frac{v_-^2}{4} \bar{\lambda}_{(-)} \gamma_0 \tau^{\mu}_+ \partial_{\mu} \lambda_{(-)} + \bar{\lambda}_{(+)} \gamma_a e^{\mu}_a \lambda_{(-)} \\ \nonumber
    &+ \bar{\lambda}_{(-)} \gamma_a e^{\mu}_a \lambda_{(+)} + \tT^+_{+a} \bar{\lambda}_{(-)} \gamma_a \lambda_{(+)} + \inv{4} \tT^+_{ab} \bar{\lambda}_{(-)} \gamma_{0ab} \lambda_{(-)} \\ \nonumber
    &+ \inv{4} (2 E^a_{+b} + \Tilde{h}_{+ab} ) \Big( \bar{\lambda}_{(+)} \gamma_{0ab} \lambda_{(+)} + \frac{v_-^2}{8} \bar{\lambda}_{(-)} \gamma_{0ab} \lambda_{(-)} \Big)  \\
    &- \inv{12} \brac{\Tilde{h}_{abc} - 3E^a_{bc} } \bar{\lambda}_{(-)} \gamma_{abc} \lambda_{(+)}
    \bigg) \ .
\end{align}
This is qualitatively different from \eqref{eq: gg NRST rho action}; in particular, the components $\lambda_{(-)}$ are no longer non-dynamical and possess a $v_-$-dependent kinetic term. Finally, in passing, we note that as $\cal{T}^-_{\dot{+}}$ is still in the kernel of the anchor map, we must still impose the constraint $\Psi_{\dot{+}}$ on the generalised gravitino, and so we will also have the constraint \eqref{eq: susy param constraint} on the supersymmetry parameter. In this case it takes the form
\begin{equation}
    0 = 4 T^-_{+a} \gamma_{0a} \brac{\epsilon_+ + \frac{v_-^2}{8} \epsilon_-} - T^-_{ab} \epsilon \ .
\end{equation}
In contrast to the NRST case, if we discount the possibility of imposing a field-dependent projection of the spinor parameter $\epsilon$, we must discard the solution \eqref{eq: torsion constraint 2} and are only left with the possibility \eqref{eq: torsion constraints}, where we set $T^-_{ab} = T^-_{+a} = 0$. It would be interesting to examine this further in light of the observation below \eqref{eq: torsion constraint 2} that the constrained supersymmetry parameter naturally arises from the circle reduction of the M2-brane limit of eleven-dimensional supergravity, which of course is not the case for the heterotic string.

\section{Conclusion} \label{sect: conclusion}
In this work, we have studied the NRST limit of ten-dimensional supergravity using the formalism of generalised geometry. We saw that the decomposition leads to a generalised metric that is finite and remains well-defined in the $c\to\infty$ limit. We have shown that this limit satisfies the definition of a generalised metric given in \cite{Kupka:2024vrd}, enabling us to construct a corresponding supergravity. Using this, we computed the metric's eigenspaces and found that the structure group preserving each subspace is a subgroup of the Lorentz group in which boosts along a lightcone direction are absent. It is straightforward to compute the theory's action and equations of motion in this formulation, and we found agreement with the conventional approach to the NRST limit. We then used generalised geometry to formulate the theory's fermionic terms and supersymmetry transformations. This reproduces the torsion constraints found in the normal framework, and we argued that this approach allows for a drastically simplified proof of the theory's supersymmetry. Finally, we showed that the desirable properties of the NRST limit extend to heterotic supergravity using the limit given in \cite{Bergshoeff:2023fcf}. 

This result extends the program of rewriting supergravity theories in generalised geometry, started in \cite{Coimbra:2011nw} for Type II theories and continued (and concluded) for Type I theories in \cite{Coimbra:2014qaa,Kupka:2024vrd,Kupka:2025ulg},\footnote{See also \cite{Kupka:2024xur,Kupka:2025hln}.} from the relativistic to the non-Lorentzian setup. Although the NRST and HNRST limits found in this work do not conform to the notion of admissibility given in \cite{Garcia-Fernandez:2013gja}, they nonetheless should and must be viewed as part of the moduli space of generalised metrics admitting a Type I supergravity theory according to the definition given in \cite{Kupka:2024vrd}. This moduli space is strictly larger than the space of generalised metrics constructed from a Lorentzian metric, and we have shown that here that the somewhat exotic\footnote{From the point of view of Einstein gravity.} members of it still give rise to physically interesting theories. Drawing inspiration from this physical derivation of these generalised metrics, it would be fruitful to better understand the mathematical structure of the above solutions. We have encountered the interesting interplay between the structure group and the anchor map, begging to be placed in a mathematical formalism linking the two. Additionally, a rigorous refinement of the definition of a non-Lorentzian metric offered here should give us a better grasp of the admissible non-relativistic limits, not just in Type I but also in Type II theories.

While we introduced the HNRST limit within generalised geometry in section \ref{sect: HNRST}, there is still more that must be done to fully understand the physics at play. On a basic level, this would be the full construction of the theory in the standard supergravity fields, as well as working out the relation between the generalised geometry supersymmetry transformations \eqref{eq: susy transformations} and those of the standard fields, but our analysis also raises deeper questions. For instance, as mentioned above, we have picked out a specific vielbein decomposition \eqref{eq: het viel expansion}, but this does not preclude the existence of other well-defined limits of the heterotic string. This choice led us to a generalised metric given by the twist of \eqref{eq: tilde g 0}. As this has the eigenbasis \eqref{eq: het basis 1} and \eqref{eq: het basis 2}, we see that the anchor map for the $T\cal{M}$-indexed directions behaves as in the usual NRST limit on $C_-$ but has the property that
\begin{equation}
    a(\cal{T}^+_+) = \frac{v_-^2}{8} a(\cal{T}^+_-) \ ,
\end{equation}
on $C_+$. Since the generalised gravitino only sees $C_-$, the gravitino constraint \eqref{eq: gravitino constraint} we discussed in section \ref{sect: fermions & susy} for the NRST geometry remains in this case. However, if there were a consistent limit for which the finite deformation induced by $v_-$ instead lay in $C_-$, the gravitino structure of the two would be substantially different and would lead to a markedly different limit. A more systematic exploration of consistent limits of the heterotic string based on the analysis in section \ref{sect: HNRST} is therefore a fairly compelling question to explore further.

It would be interesting to extend the work done here to study the NRST limit of the type II theories using this framework. While the bosonic part of type IIB supergravity's limit has been studied in some detail \cite{Bergshoeff:2023ogz}\footnote{See also \cite{Blair:2021waq} for the type IIA limit of the action and equations of motion, as well as appendix A of \cite{Lambert:2026jtb} for a brief discussion of its symmetries.}, the fermionic action in both NRST limits has not been considered. One may hope that the generalised geometry method outlined here would simplify this process. The type II theories were rewritten in this language in \cite{Coimbra:2011nw}. One may then apply the techniques discussed in the body of this work to the RR and additional fermionic fields, with the matching of the RR sector structure to that found in the standard approach acting as a test of the formalism. However, the structure of the higher-fermion terms was neglected in this earlier work; these are of course required to show full supersymmetry of the theory, and it would be beneficial (both in the study of the NRST limits and more generally) to understand the construction required to include them.

Another avenue to explore is extending the work performed here to other non-Lorentzian generalised metrics. The most general classification of generalised metrics (symmetric maps on $E$ that square to the identity) was given in \cite{Morand:2017fnv}, with further work on their equations of motion within DFT following in \cite{Cho:2019ofr}. Additionally, the quadratic fermionic terms within DFT were considered in \cite{Lescano:2022ecv} for the Newton-Cartan geometry appearing in this classification. From the string theory perspective, one would not expect such geometries to preserve supersymmetry, as there are no corresponding BPS objects in the NS-NS sector whose decoupling limits can give rise to them (though of course this conclusion will change once one includes the RR fields). It would be instructive to test this and show explicitly whether supersymmetry and the constraints imposed on the gravitino are compatible, or if they force the supersymmetry parameter to vanish.

\acknowledgments

The authors would like to thank Jos\'e Figueroa-O’Farrill, Troels Harmark, Neil Lambert, Jan Rosseel, Charles Strickland-Constable, and Fridrich Valach for helpful discussions during the completion of this work. We acknowledge the use of ChatGPT (GPT-6 Astra) to check our conventions against those already in the literature, with all calculations and writing performed solely by the authors.

\appendix
\section{Conventions} \label{sect: conventions}
We start by noting our conventions of translating between abstract and index notation. The insertion operator for a vector $v=(v^\mu)$ and a one-form $\lambda = (\lambda_\mu)$ takes the form
\begin{equation}
    i_v \lambda \coloneqq v^\mu \lambda_\mu \ .
\end{equation}
We may extend this notion to any $p$-form $\omega = (\omega_{\mu_1\dots \mu_p})$, resulting in a $p-1$-form. We use the convention that the insertion acts on the first index
\begin{equation} \label{eq:insertion}
    (i_v \omega)_{\mu_1 \dots \mu_{p-1}} \coloneqq v^\nu \omega_{\nu \mu_1 \dots \mu_{p-1}} \ .
\end{equation}
For the wedge product of a $p$-form $\omega$ with a $q$-form $\lambda$, we have
\begin{equation}
    (\omega \wedge \lambda)_{\mu_1 \dots \mu_{p+q}} \coloneqq \tfrac{(p+q)!}{p!q!} \omega_{[\mu_1 \dots \mu_p} \lambda_{\mu_{p+1}\dots \mu_{p+q]}} \ .
\end{equation}
We furthermore have the exterior derivative mapping a $p$-form to a $p+1$-form, given in index notation by
\begin{equation}
    (d\omega)_{\mu_1 \dots \mu_p} \coloneqq  p \partial_{[\mu_1}\omega_{\mu_2\dots \mu_{p+1}]} \ .
\end{equation}
The Lie derivative of vectors $v, w$ is defined as
\begin{equation}
    (\ld_vw)^\mu \coloneqq v^\nu \partial_\mu w^\mu - w^\nu \partial_\nu v^\mu \ ,
\end{equation}
whereas the Lie derivative of a $p$-form along a vector can be abstractly defined by Cartan's magic formula
\begin{equation}
    \ld_v \omega \coloneqq i_v d \omega + d i_v \omega \ ,
\end{equation}
which in coordinates reads
\begin{equation}
    (\ld_v \omega)_{\mu_1 \dots \mu_p} \coloneqq v^\nu \partial_\nu \omega_{\mu_1 \dots \mu_p} + p \brac{\partial_{[\mu_1} v^\nu} \omega_{|\nu| \mu_2 \dots \mu_p]} \ .
\end{equation}

It is an unfortunate fact of life that non-Lorentzian decompositions necessarily require the use of a plethora of different indices. Let us therefore clarify the notation we use throughout this work to avoid any confusion. We shall use $\{I,J,K,...\}$ for the local indices of an orthonormal frame for the bundle $E$, denoted $\cE_I$. As reviewed in section \ref{sect: GG review}, a choice of generalised metric decomposes this into orthogonal subspaces $C_{\pm}$; these have the indices $\{M, N ,P , ... \}$ and $\{ \dM , \dN , \dP \}$ for these respectively, i.e.
\begin{equation}
    \cE_I = \{ \cE^+_M , \cE^-_{\dM} \} \ .
\end{equation}
To arrive at the SNC geometry we further decompose these into their non-Lorentzian components. Let us assume for now that we are working in pure $\cal{N}=1$ supergravity, as will be the case in each section aside from section \ref{sect: HNRST}, and so no gauge fields are present. Starting with $C_+$, we shall use $\{A,B,C,...\}$ for the longitudinal directions (with the index taking the values $0$ and $1$) and $\{a,b,c,...\}$ for the transverse directions (which takes the values $2$ through $9$). We use the same notation but dotted for $C_-$, meaning
\begin{subequations}
\begin{align}
    \cE^+_M = \{ \cal{T}_A^+ , \cE^+_a \} \ , \\
    \cE^-_{\dM} = \{ \cal{T}^-_{\dA} , \cE^-_{\da} \} \ ,
\end{align}
\end{subequations}
where to aid with comprehension we use different notation for the transverse and longitudinal components of the frame. 

To get well-defined tensors on $\cal{M}$ we need to know how the frame indices are contracted. When using an orthonormal frame (as we shall do throughout) the indices of $C_+$ are raised and lowered using $\eta_{AB} = \diag(-1,1)$ and $\delta_{ab} = \bbm{1}$, whereas for $C_-$ we use $\eta_{\dA\dB} = \diag(1,-1)$ and $\delta_{\da\db} = - \bbm{1}$. When defining frames for $T\cal{M}$ or $T^*\cal{M}$ we take the same choice for both $C_+$ and $C_-$, and use lower-case versions of the variables above, giving
$\{ \cal{\tau}^{\mu}_A , e^{\mu}_a \}$ for $T\cal{M}$ and $\{ \cal{\tau}_{\mu}^A , e_{\mu}^a \}$ for $T^*\cal{M}$. It will be incredibly helpful throughout to define the lightcone components
\begin{subequations}
\begin{align}
    \tau^{\pm}_{\mu} &= \inv{\sqrt{2}} \brac{\tau^0_{\mu} \pm \tau^1_{\mu}} \ , \\
    \tau_{\pm}^{\mu} &= \inv{\sqrt{2}} \brac{\tau_0^{\mu} \pm \tau_1^{\mu}} \ ,
\end{align}
\end{subequations}
of the longitudinal sector. Furthermore, we shall use the notation
\begin{subequations}
\begin{align}
    T^A_{\mn} &= 2 \partial_{[\mu} \tau^A_{\nu]} \ , \\
    E^a_{\mn} &= 2 \partial_{[\mu} e^a_{\nu]} \ ,
\end{align}
\end{subequations}
for the exterior derivatives of the frame, and
\begin{equation}
    h_3 = d b_2 \ ,
\end{equation}
for the exterior derivative of the $B$-field's finite part\footnote{Note that this is the same symbol as for the transverse Riemmanian  cometric. However, these two symbols will never appear in the same context and hence the reader will not get confused.}. 

Once $\cal{N}=1$ gauge multiplets are included this must be slightly modified. We use $\{\alpha,\beta, \,... \}$ as indices for $\frak{g}$, which we raise and lower with the Killing form $\kappa_{\alpha\beta}$. We shall see in section \ref{sect: HNRST} that the subspace $C_-$ is extended by a part carrying a $\frak{g}$ index, and so we have the orthonormal basis
\begin{equation}
    \cE^-_{\dM} = \{ \cal{T}^-_{\dA}, \cE^-_{\da} , \cE^-_{\alpha} \} \ .
\end{equation}
Our basis for $\frak{g}$ is taken to be $\{t_{\alpha} \}$; we shall assume $\frak{g}$ is simple, so that we may take
\begin{equation}
    \tr \brac{t_{\alpha} t_{\beta}} = \kappa_{\alpha\beta} \ ,
\end{equation}
with $\kappa$ the Killing form of $\frak{g}$. We raise and lower indices with $\kappa_{\alpha\beta}$ and its inverse $\kappa^{\alpha\beta}$, which imposes
\begin{align}
    \tr \brac{ t^{\alpha} t_{\beta}} = \delta^{\alpha}_{\beta} \ .
\end{align}
We assume the Lie algebra is compact, so $\kappa$ is negative-definite. We can then define the components of $X\in\frak{g}$ with respect to this basis as
\begin{equation}
     \tr\brac{ X t_{\alpha} } = X_{\alpha} \ ,
\end{equation}
and so with these conventions $X^2 \equiv X^{\alpha} X_{\alpha} = \tr\brac{ X^2 }$. We shall also define the gauge terms
\begin{subequations} \label{eq: gauge terms 1}
\begin{align}
    f &= da - a\wedge a \ , \\
    \nabla s &= d s - [a , s] \ , \\
    \omega_3(a) &= \tr \brac{ a \wedge da - \frac{2}{3} a\wedge a \wedge a} \ ,
\end{align}
\end{subequations}
with which we may define the combination
\begin{equation} \label{eq: gauge terms 2}
    \Tilde{h}_3 = h_3 + \inv{2} \omega_3(a) \ ,
\end{equation}
of the $b$-field's field strength and the Chern-Simons term of $a$. It will also prove convenient to define
\begin{equation} \label{eq: tilde T}
    \Tilde{T}^+_{MN} = T^+_{MN} + \inv{2} \tr\brac{ v_- f_{MN}} \ ,
\end{equation}
as this will appear throughout.

Finally, let us finish this appendix with the conventions we shall use for ten-dimensional spinors. Our metric signature is $(-, +, \dots, +)$, and the epsilon symbol is define as
\begin{equation}
  \epsilon_{0\dots 9} = - \epsilon^{0 \dots 9} = 1 \ .
\end{equation}
We shall exclusively work with Majorana-Weyl spinors throughout, with chirality defined with respect to the operator
\begin{equation}
  \gamma_* = \gamma^0 \cdots \gamma^9 \ ,
\end{equation}
where $\{\gamma_M\}$ obey the standard Clifford relation is
\begin{equation}
  \{\gamma_M, \gamma_N \} = 2 \eta_{MN} \ .
\end{equation}
The charge conjugation matrix $C$, which satisfies
\begin{equation}
  C^T = - C \ , \quad C \gamma_m C^T = - \gamma_m^T \ ,
\end{equation}
defines conjugation for spinors via
\begin{equation}
    \bar{\chi} = \chi^{\dag} C \ .
\end{equation}
Henceforth, we have the flip identity for \emph{fermionic} spinors $\chi_1, \chi_2$ 
\begin{equation}
  \ol \chi_1 \gamma_{M_1 \dots M_k} \chi_2 = (-1)^{\left[\tf{k+1}2\right]} \ol \chi_2 \gamma_{M_1 \dots M_k} \chi_1 \ ,
\end{equation}
which shall be used throughout to rewrite terms.

As in \cite{Bergshoeff:2021tfn}, we may define the "worldsheet" chirality operator $\gamma_{01}$ which satisfies the following commutation relations
\begin{equation}
  [\gamma_*, \gamma_{01}] =0 \ , \quad \{\gamma_A, \gamma_{01}\} = 0 \ ,\quad [\gamma_a, \gamma_{01}] = 0 \ .
\end{equation}
and is thus compatible with the Majorana-Weyl condition. We will denote chirality with respect to this operator in lower brackets; in other words, defining the projector
\begin{equation}
  \Pi_{(\pm)} \coloneqq \tf12(1 \pm \gamma_{01}) \ ,
\end{equation}
we have
\begin{equation}
  \chi_{(\pm)} \coloneqq \Pi_{(\pm)} \chi \ .
\end{equation}
The worldsheet chirality operator satisfies the useful identities
\begin{equation}
  \gamma_{AB} = \epsilon_{AB} \gamma_{01} \ , \quad \gamma_A = - \epsilon_{AB} \gamma^B \gamma_{01} = - \gamma^B \gamma_{AB} \ .
\end{equation}
One may also find a lightcone basis, given by
\begin{equation}
  \gamma_\pm = \tf1{\sqrt 2} (\gamma_0 \pm \gamma_1) \ ,
\end{equation}
convenient due to the useful property
\begin{equation}
  \gamma^\pm \chi_{(\mp)} = 0 \ ,
\end{equation}
since
\begin{align} \nonumber
    \gamma^\pm = -\gamma_{\mp} =  \sqrt{2} \gamma^0 \Pi_{(\pm)} \ .
\end{align}
As $\gamma_{+-} = - \gamma_{01}$ we also have
\begin{equation}
  \gamma_{+-}\chi_{(\pm)} = \mp \chi_{(\pm)} \ , \quad \gamma^{+-}\chi_{(\pm)} = \pm \chi_{(\pm)} \ .
\end{equation}

\section{The Courant Bracket Structure Coefficients} \label{sect: courant bracket}

\subsection{The NRST Limit} \label{sect: courant bracket nrst}

In this appendix we shall find the structure coefficients of the Courant bracket for the non-relativistic string limit that play a role in the generalised geometry formulation of supergravity. The most straightforward way to compute these is to use the $\G$ adapted null-orthonormal basis \eqref{eq: C+ basis} and \eqref{eq: C- basis}. Since these have constant inner product between them, it suffices to compute a small subset of structure coefficients and find the rest by anti-symmetry of the coefficients. We furthermore exploit the $b$-field transformation of the bracket, i.e.\ that
\begin{equation}
  [e^{b} V, e^{b} W] = e^{b}[V, W] + i_{a(W)}i_{a(V)}  db \ ,
\end{equation}
to simplify the computation of each term. Since the inner product is invariant under the $b$-field transformation, by writing the basis $\cE_I$ in terms of the basis with $b=$ as
\begin{equation}
    \cE_I = e^{b} \cE_{0,I} \ ,
\end{equation}
we find
\begin{align} \nonumber
    C_{IJK} &= \langle [\cE_I , \cE_J] , \cE_K \rangle \\ \nonumber
    &= \langle e^{b} [\cE_{0,I} , \cE_{0,J}] + i_{a(\cE_J)} i_{a(\cE_I)} db , e^{b} \cE_{0,K} \rangle \\
    &= C_{0,IJK} + i_{a(\cE_K)} i_{a(\cE_J)} i_{a(\cE_I)} h_3 \ ,
\end{align}
where we again use $h_3 = db$. This simplifies things greatly as the second term is trivial to compute, and so we may focus our attention on the first.

As the structure coefficients are totally antisymmetric, the computation of the first term for all components only requires us to calculate the Courant bracket of the basis vectors in $C_+$ and in $C_-$ separately. We shall start with the Courant bracket of vectors in $C_+$ with $b_2 = 0$, which are
\begin{subequations}
\begin{align}
    [\cal{T}^+_+ , \cal{T}^+_-]_0 &= - i_{\hat{\tau}_+} T^+ \ , \\
    \sqrt{2} [\cal{T}^+_+ , \cE^+_a]_0 &=  \cal{L}_{\hat{\tau}_+} \hat{e}_a + i_{\hat{\tau}_+} E^a  \ , \\
    \sqrt{2}[\cal{T}^+_- , \cE^+_a]_0 &=  i_{\hat{e}_a} T^+ \ , \\
    2[\cE^+_a , \cE^+_b]_0 &= \cal{L}_{\hat{e}_a} \hat{e}_b + i_{\hat{e}_a} E^b - i_{\hat{e}_b} E^a \ ,
\end{align}
\end{subequations}
where as above we use the notation $\T^+ = d\tau^+$ and $E^a = de^a$. Similarly, the Courant bracket of vectors in $C_-$ is
\begin{subequations}
\begin{align}
    [\cal{T}^-_{\dot{+}} , \cal{T}^-_{\dot{-}}]_0 &= - i_{\hat{\tau}_-} T^- \ , \\
    \sqrt{2}[\cal{T}^-_{\dot{+}} , \cE^-_{\da}]_0 &=  -i_{\hat{e}_a} T^- \ , \\
    \sqrt{2} [\cal{T}^-_{\dot{-}} , \cE^-_{\da}]_0 &=  \cal{L}_{\hat{\tau}_-} \hat{e}_a - i_{\hat{\tau}_-} E^a  \ , \\
    2[\cE^-_{\da} , \cE^-_{\db}]_0 &= \cal{L}_{\hat{e}_a} \hat{e}_b - i_{\hat{e}_a} E^b + i_{\hat{e}_b} E^a \ ,
\end{align}
\end{subequations}
where we take the $C_-$ basis to be defined with respect to the same vielbein and tangent vector basis as $C_+$. We must then take the inner product of these with each basis vector in turn to find $C_{0,IJK}$. This process is simplified by noting that for an orthonormal basis
\begin{equation}
    e^M\brac{ \cal{L}_{\hat{e}_N} \hat{e}_P } = - i_{\hat{e}_P} i_{\hat{e}_N} E^M \equiv - E^M_{NP} \ ,
\end{equation}
and so $C_{0,IJK}$ is composed entirely of contractions of the basis $\{\hat{e}_M \}$ with $T^{\pm}$ and $E^a$.

Let us now present the coefficients in gory detail. Starting with the purely $C_+$ sector, we obtain
\begin{subequations} \label{eq: C+ structure NRST}
\begin{align}
    C_{+- a} &= - \inv{\sqrt{2}} T^+_{+a} \ , \\
    C_{+ab} &= \inv{2} \Big( E^a_{+b} - E^b_{+a} + h_{+ab} \Big) \ , \\
    C_{-ab} &= \inv{2} T^+_{ab}  \ , \\
    C_{abc} &= \inv{2\sqrt{2}} \Big( h_{abc} - E^c_{ab} - E^b_{ca} - E^a_{bc} \Big) \ ,
\end{align}
\end{subequations}
for the components. The mixed components with two $C_+$ indices and one $C_-$ index are
\begin{subequations} \label{eq: 2 C+ 1 C- structure}
\begin{align}
    C_{+-\dot{+}} &= 0 \ , \\
    C_{+-\dot{-}} &= - T^+_{+-} \ , \\
    C_{+-\dot{a}} &= - \inv{\sqrt{2}} T^+_{+a} \ , \\
    C_{+a\dot{+}} &= - \inv{\sqrt{2}} T^-_{+a} \ , \\
    C_{+a\dot{-}} &= \inv{\sqrt{2}} \brac{E^a_{+-} - h_{+- a} } \ , \\
    C_{+a\dot{b}} &= \inv{2} \brac{E^b_{+a} + E^a_{+b}  + h_{+ab} } \ , \\
    C_{-a\dot{+}} &=  0 \ , \\
    C_{-a\dot{-}} &= -\inv{\sqrt{2}}  T^+_{-a} \ , \\
    C_{-a\dot{b}} &= \inv{2} T^+_{ab} \ , \\
    C_{ab\dot{+}} &=  - \inv{2}T^-_{ab} \ , \\
    C_{ab\dot{-}} &= \inv{2} \brac{E^a_{-b} - E^b_{-a} + h_{-ab} } \ , \\
    C_{ab\dot{c}} &= \inv{2\sqrt{2}} \brac{E^c_{ab} - E^a_{bc} - E^b_{ca} + h_{abc} }\ ,
\end{align}
\end{subequations}
and those with two $C_-$ indices and one $C_+$ index are
\begin{subequations}
\begin{align}
    C_{\dot{+} \dot{-} +} &= T^-_{+-} \ , \\
    C_{\dot{+} \dot{-} -} &= 0 \ , \\
    C_{\dot{+} \dot{-} a} &= -\inv{\sqrt{2}} T^-_{-a} \ , \\
    C_{\dot{+} \dot{a} +} &= \inv{\sqrt{2} }  T^-_{+a} \ , \\
    C_{\dot{+} \dot{a} -} &= 0 \ , \\
    C_{\dot{+} \dot{a} b} &= - \inv{2} T^-_{ab}  \ , \\
    C_{\dot{-} \dot{a} +} &= \inv{\sqrt{2}} \brac{ E^a_{+-} + h_{+-a} } \ , \\
    C_{\dot{-} \dot{a} -} &= \inv{\sqrt{2}}  T^+_{-a} \ , \\
    C_{\dot{-} \dot{a} b} &= \inv{2} \brac{ E^a_{b-} + E^b_{a-}  + h_{-ab} } \ , \\
    C_{\dot{a} \dot{b} +} &= \inv{2} \brac{ E^a_{b+} - E^b_{a+} + h_{+ab} } \ , \\
    C_{\dot{a} \dot{b} -} &= \inv{2}  T^+_{ab} \ , \\
    C_{\dot{a} \dot{b} c} &= \inv{2\sqrt{2}} \brac{ E^a_{bc} + E^b_{ca} - E^c_{ab} + h_{abc} } \ .
\end{align}
\end{subequations}
The components with purely $C_-$ indices will not be needed at any point so we shall omit them, though they are fairly trivial to compute.

\subsection{The HNRST Limit} \label{sect: courant bracket hnrst}

Let us now do the same for the HNRST limit discussed in section \ref{sect: HNRST}. To compute the structure coefficients, we note that the twist of the bracket \eqref{eq:std-trans-ca} takes the form
\begin{align} \nonumber
    e^{-(b+a)} [e^{b+a} V_1 , e^{b+a} V_2] =\,& \cal{L}_{v_1} v_2 + \Big( \cal{L}_{v_1} \lambda_2 - i_{v_2} d\lambda_1 + i_{v_2} i_{v_1} \Tilde{h} \\ \nonumber
    &+ \tr \big( s_2 \nabla s_1 - s_1 i_{v_2} f + s_2 i_{v_1} f \big) \Big) \\ \label{eq: twisted bracket hnrst}
    &+ \Big( i_{v_1} \nabla s_2 - i_{v_2} \nabla s_1 + [s_1 , s_2]_{\frak{g}} - i_{v_2} i_{v_1} f \Big) \ ,
\end{align}
where we expand our generalised vectors as 
\begin{equation}
    V_i = v_i + \lambda_i + s_i \ ,
\end{equation}
and we recall the definitions \eqref{eq: gauge terms 1} of the terms involving the gauge field and \eqref{eq: gauge terms 2} of the modified three-form $\tilde{h}_3$. As the basis of $\cal{G}$ is related to that of $\Tilde{\cal{G}}_0$ by
\begin{equation}
    \cE_I = e^{b+a} \Tilde{\cE}_I \ ,
\end{equation}
we immediately have that
\begin{align}
    C_{IJK} = \langle e^{-(b+a)} [e^{b+a} \Tilde{\cE}_I , e^{b+a} \Tilde{\cE}_J] , \Tilde{\cE}_K \rangle \ ,
\end{align}
allowing us to use \eqref{eq: twisted bracket hnrst} to simplify the computation.

Let us start with the brackets of the $C_+$-basis. These evaluate to
\begin{subequations}
\begin{align}
    e^{-(b+a)} [\cal{T}^+_+ , \cal{T}^+_-] &= \inv{8}i_{\hat{\tau}_+} d(v_-^2) \hat{\tau}_+ - \left(i_{\hat{\tau}_+} T^+ + \inv{2} \tr\brac{ v_- i_{\hat{\tau}_+} f}\right) - \inv{2}  \nabla_+ v_-  \ , \\
    \sqrt{2} e^{-(b+a)} [\cal{T}^+_+ , \cE_a^+] &= \ld_{\hat{\tau}_+} \hat{e}_a + ( i_{\hat{\tau}_+} E^a + i_{\hat{e}_a} i_{\hat{\tau}_+} \Tilde{h}) - f_{+a} \ , \\ \nonumber
    \sqrt{2} e^{-(b+a)} [\cal{T}^+_- , \cal{E}^+_a] &= - \inv{8}i_{\hat{e}_a} d(v_-^2) \hat{\tau}_+ + \left(i_{\hat{e}_a} T^+ + \inv{2} \tr\brac{ v_- i_{\hat{e}_a} f}\right) + \inv{2} \nabla_a v_- \\
    &\qquad+ \frac{v_-^2}{8} \Big( \ld_{\hat{\tau}_+} \hat{e}_a + i_{\hat{\tau}_+} E^a + i_{\hat{e}_a} i_{\hat{\tau}_+} \Tilde{h} - f_{+a} \Big)   \ , \\
    2 e^{-(b+a)} [\cE^+_a , \cE^+_b] &= \ld_{\hat{e}_a} \hat{e}_b + (i_{\hat{e}_a} E^b - i_{\hat{e}_b} E^a + i_{\hat{e}_b} i_{\hat{e}_a} \Tilde{h}) - f_{ab} \ ,
\end{align}
\end{subequations}
where we use the notation $\nabla_M = i_{\hat{e}_M}\nabla$. We may then take inner products with the basis to find the structure coefficients with three $C_+$ indices; these take the form
\begin{subequations}
\begin{align}
    C_{+-a} &= - \inv{\sqrt{2}} \tT^+_{+a} \ , \\
    C_{+ab} &= \inv{2} \brac{ E^a_{+b} - E^b_{+a} + \Tilde{h}_{+ab} } \ , \\
    C_{-ab} &= \inv{2} \tT^+_{ab}  + \frac{v_-^2}{8} C_{+ab} \ , \\
    C_{abc} &= \inv{2\sqrt{2}} \brac{ \Tilde{h}_{abc} - E^a_{bc} - E^b_{ca} - E^c_{ab} }\ ,
\end{align}
\end{subequations}
which we see reduce to \eqref{eq: C+ structure NRST} when $v_- = a = 0$. Note that we use \eqref{eq: tilde T} to define $\Tilde{T}^+$ here. Similarly, the structure coefficients with two $C_+$ indices and one $C_-$ index evaluate to
\begin{subequations}
\begin{align}
    C_{+-\dot{+}} &= 0 \ , \\
    C_{+-\dot{-}} &= - \tT^+_{+-}   \ , \\
    C_{+-\da} &= - \inv{\sqrt{2}} \tT^+_{+a}  \ , \\
    C_{+-\alpha} &= - \inv{2} (\nabla_+ v_-)_{\alpha} \ , \\
    C_{+a\dot{+}} &= - \inv{\sqrt{2}} T^-_{+a} \ , \\
    C_{+a \dot{-}} &= \inv{\sqrt{2}} \brac{ E^a_{+-} - \Tilde{h}_{+-a} } \ , \\
    C_{+a \db} &= \inv{2} \brac{ E^a_{+b} + E^b_{+a} + \Tilde{h}_{+ab}} \ , \\
    C_{+a \alpha} &= - \inv{\sqrt{2}} (f_{+a})_{\alpha} \ , \\
    C_{- a\dot{+}} &= \frac{v_-^2}{8} C_{+a\dot{+}} \ , \\
    C_{- a \dot{-}} &= - \inv{\sqrt{2}}\tT^+_{-a}  + \frac{v_-^2}{8} C_{+a\dot{-}} \ , \\
    C_{- a \db} &= \inv{2} \tT^+_{ab}  + \frac{v_-^2}{8} C_{+a\db} \ , \\
    C_{-a \alpha} &= \inv{2\sqrt{2}} v_{-\alpha} \tT^+_{+a}  + \inv{2\sqrt{2}} (\nabla_a v_-)_{\alpha} + \frac{v_-^2}{8} C_{+a\alpha}  \ , \\
    C_{ab \dot{+}} &= - \inv{2} T^-_{ab} \ , \\
    C_{ab \dot{-}} &= \inv{2} \brac{ \Tilde{h}_{-ab} + E^a_{-b} - E^b_{-a} } \ , \\
    C_{ab \dot{c}} &= \inv{2\sqrt{2}} \brac{ E^c_{ab} - E^a_{bc} - E^b_{ca} + \Tilde{h}_{abc} } \ , \\
    C_{ab \alpha} &= -\inv{4} v_{-\alpha} \brac{E^a_{+b} - E^b_{+a} + \Tilde{h}_{+ab} } - \inv{2} (f_{ab})_{\alpha} \ .
\end{align}
\end{subequations}
Again, these reduce to \eqref{eq: 2 C+ 1 C- structure} when inserting $v_- = a = 0$ (and neglecting the terms with a $\frak{g}$ index, which all vanish when these fields are set to zero).

\section{Expanding the Relativistic Theory} \label{sect: normal NRST expansion}

\subsection{Bosonic Terms} \label{sect: normal NRST expansion boson}

In this appendix we shall check that the direct non-Lorentzian decomposition of ten-dimensional $\cal{N}=1$ supergravity matches that given by generalised geometry, starting with the bosonic NS-NS sector whose limit was first found in \cite{Bergshoeff:2021bmc}. The conventions we shall use for the bosonic action is
\begin{equation}
    S_{NS} = \bigintssss d^{10} x \, \sqrt{-g} e^{-2\phi} \brac{ R(g) + 4 g^{\mn} \partial_{\mu} \phi \partial_{\nu} \phi - \inv{12} H_{\mn\rho} H^{\mn\rho} } \ .
\end{equation}
Our task is to insert the decompositions \eqref{eq: g and B expansion} and \eqref{eq: dilaton scaling} into this and show it reproduces \eqref{eq: gg bosonic action components}.

Let us start with the the $B$-field's kinetic term; using \eqref{eq: b field nl decomp} this becomes
\begin{align} \nonumber
    H_{\mn\rho}H^{\mn\rho} &= - 3 c^2 \eta_{AB} T^A_{ab} T^B_{ab} + h_{abc} h_{abc} + 6 \epsilon_{AB}\eta^{AC} T^B_{ab} h_{Cab} \\
    &\quad + 6 \brac{\epsilon_{AC} \epsilon_{BD} \eta^{CD} \eta^{EF} - \epsilon_{AC} \eta^{CF} \epsilon_{BD} \eta^{DE}} T^A_{aE} T^B_{aF} + O(c^{-2}) \ ,
\end{align}
where we have used
\begin{subequations} \label{eq: h3 components}
\begin{align}
    h_{abc} &= 3 e^{\mu}_{[a|} \partial_{\mu} b_{|bc]} - 3 T^A_{[ab} b_{c]A} - 3 E^d_{[ab} b_{c]d} \ , \\ \nonumber
    h_{Aab} &= \tau^{\mu}_A \partial_{\mu} b_{ab} + 2 e^{\mu}_{[a|} \partial_{\mu} b_{|b]A} - 2 T^B_{A[a} b_{b]B} \\
    &\qquad- \epsilon_{AB} b_{TL} T^B_{ab} - 2 E^c_{A[a} b_{b]c} + E^c_{ab} b_{cA} \ , \\ \nonumber
    h_{ABa} &= - b_{ab} E^b_{AB} + 2 b_{b[A} E^b_{B]a} - b_{aC} T^C_{AB} - 2 b_{TL} T^C_{a[A} \epsilon_{B]C} \\
    &\qquad + \epsilon_{AB} e^{\mu}_a \partial_{\mu} b_{TL} + 2 \tau^{\mu}_{[A|} \partial_{\mu} b_{B]a} \ ,
\end{align}
\end{subequations}
for the components of $h_3$ in local indices. In a lightcone basis the second finite term is
\begin{equation}
    \epsilon_{AB} \eta^{AC} T^B_{ab} h_{Cab} = T^-_{ab} h_{-ab} - T^+_{ab} h_{+ab} \ ,
\end{equation}
and the bracket on the second line simplifies to
\begin{equation}
    \brac{\epsilon_{AC} \epsilon_{BD} \eta^{CD} \eta^{EF} - \epsilon_{AC} \eta^{CF} \epsilon_{BD} \eta^{DE}} T^A_{aE} T^B_{aF} = - T^A_{A a} T^B_{Ba} \ .
\end{equation}
The dilaton terms are straightforward to deal with, giving
\begin{subequations}
\begin{align}
    \sqrt{-g} e^{-2\phi} &= \Omega \,e^{-2\varphi} \ , \\
    g^{\mn} \partial_{\mu} \phi \partial_{\nu} \phi &= h^{\mn} \partial_{\mu} \varphi \partial_{\nu} \varphi \ ,
\end{align}
\end{subequations}
upon using \eqref{eq: dilaton scaling}.

The expansion of the Ricci scalar is more complicated.  The relativistic Levi-Civita connection decomposes as
\begin{subequations}
\begin{align}
    \Gamma^{\mu}_{\nu\rho} &= c^2 A^{\mu}_{\nu\rho} + B^{\mu}_{\nu\rho} + c^{-2} C^{\mu}_{\nu\rho} \ , \\
    A^{\mu}_{\nu\rho} &= \eta_{AB} e^{\mu}_a \tau^{A}_{(\nu} T_{\rho) a}^B \ , \\
    B^{\mu}_{\nu\rho} &= \tau^{\mu}_A \partial_{(\nu} \tau^A_{\rho)} + \eta^{AB} \eta_{CD} \tau^{\mu}_A \tau^C_{(\nu} T^D_{\rho) B} + e^{\mu}_a \partial_{(\nu} e^a_{\rho)} + e^{\mu}_a e^b_{(\nu} E^b_{\rho) a} \ , \\
    C^{\mu}_{\nu\rho} &= \eta^{AB} \tau^{\mu}_A e^a_{(\nu} E^a_{\rho) B} \ ,
\end{align}
\end{subequations}
using \eqref{eq: g nl decomp 1} and \eqref{eq: g nl decomp 2}. We can immediately note that
\begin{equation}
    A^{\rho}_{\rho \mu} = C^{\rho}_{\rho\mu} = 0 \ ,
\end{equation}
and
\begin{equation}
    B_{\rho\mu}^{\rho} = \partial_{\mu} \ln \Omega \ .
\end{equation}
Using the usual definition of the Ricci tensor
\begin{equation}
    R_{\mn} = \partial_{\rho} \Gamma^{\rho}_{\mn} - \partial_{\nu} \Gamma^{\rho}_{\rho\mu} + \Gamma^{\rho}_{\rho\sigma} \Gamma^{\sigma}_{\mn} - \Gamma^{\rho}_{\mu\sigma} \Gamma^{\sigma}_{\nu\rho} \ ,
\end{equation}
we see that the scalar becomes
\begin{subequations}
\begin{align}
    R &= c^4 h^{\mn} R_{\mn}^{(4)} + c^2 \brac{\tau^{\mn} R_{\mn}^{(4)} + h^{\mn} R_{\mn}^{(2)} } + \tau^{\mn} R_{\mn}^{(2)} + h^{\mn} R_{\mn}^{(0)} + O(c^{-2}) \ , \\
    R^{(4)}_{\mn} &= - A^{\rho}_{\mu\sigma} A^{\sigma}_{\nu\rho} \ , \\
    R^{(2)}_{\mn} &= \partial_{\rho} A^{\rho}_{\mn} + B^{\rho}_{\rho\sigma} A^{\sigma}_{\mn} - 2 A^{\sigma}_{(\mu|\rho|} B^{\rho}_{\nu)\sigma} \ , \\
    R^{(0)}_{\mn} &= \partial_{\rho} B^{\rho}_{\mn} - \partial_{\nu} B^{\rho}_{\rho\mu} + B^{\rho}_{\rho\sigma} B^{\sigma}_{\mn} - B^{\rho}_{\mu\sigma} B^{\sigma}_{\nu\rho} - 2 A^{\rho}_{(\mu|\sigma|} C^{\sigma}_{\nu)\rho} \ .
\end{align}
\end{subequations}
It's straightforward to see that
\begin{equation}
    h^{\mn} R_{\mn}^{(4)} = 0 \ ,
\end{equation}
and so the $O(c^4)$ term is absent. We similarly have
\begin{subequations}
\begin{align}
    \tau^{\mn} R_{\mn}^{(4)} &= \inv{4} \eta_{AB} T^A_{ab} T^B_{ab} \ , \\
    h^{\mn} R_{\mn}^{(2)} &= - \inv{2} \eta_{AB} T^A_{ab} T^B_{ab} \ ,
\end{align}
\end{subequations}
combining to form
\begin{equation}
    R^{(2)} = - \inv{4} \eta_{AB} T^A_{ab} T^B_{ab} \ .
\end{equation}
This is cancelled by the divergence in the $B$-field kinetic term. The $c\to\infty$ limit is then, as hoped, finite, giving
\begin{align} \nonumber
    S_{NRST} = \bigintssss d^{10} x \, \Omega \, e^{-2\varphi} \bigg(& \tau^{\mn} R_{\mn}^{(2)} + h^{\mn} R_{\mn}^{(0)} + 4 h^{\mn} \partial_{\mu} \varphi \partial_{\nu} \varphi + \inv{2} T^A_{Aa} T^B_{Ba} \\ \label{eq: nrst action}
    &- \inv{12} h_{abc} h_{abc} + \inv{2} T^+_{ab} h_{+ab} - \inv{2} T^-_{ab} h_{-ab} \bigg) \ .
\end{align}
Our task is then to compute the two finite Ricci scalar terms. 

The first is
\begin{align}
    \tau^{\mn} R_{\mn}^{(2)} &= T^A_{Aa} \brac{ \partial_{\mu} e^{\mu}_a + e^{\mu}_a \partial_{\mu} \ln\Omega} + e^{\mu}_a \partial_{\mu} T^A_{Aa} \ .
\end{align}
The second requires a bit more work. As
\begin{align}
    h^{\mn} A^{\sigma}_{\mu\rho} C^{\rho}_{\nu\sigma} = 0 \ ,
\end{align}
only the terms involving $B^{\rho}_{\mn}$ contribute. We shall group these into the three sets of terms
\begin{subequations}
\begin{align} \label{eq: B terms 1}
    h^{\mn} \partial_{\nu} B^{\rho}_{\rho\mu} = h^{\mn} \partial_{\mu} \partial_{\nu} \ln\Omega \ ,
\end{align}
\begin{align} \nonumber
    h^{\mn} B^{\rho}_{\mu\sigma} B^{\sigma}_{\nu\rho} &= \brac{ e^{\mu}_a \tau^{\nu}_{B} \partial_{(\mu} \tau_{\nu)}^A + \inv{2} \eta^{A A'} \eta_{BB'} T^{B'}_{a A'}  } \brac{ e^{\rho}_a \tau^{\sigma}_{A} \partial_{(\rho} \tau_{\sigma)}^B + \inv{2} \eta^{B B''} \eta_{AA''} T^{A''}_{a B''}  } \\ \nonumber
    &\qquad + 2 e^{\mu}_a e^{\nu}_b \partial_{(\mu} \tau^A_{\nu)} \brac{ e^{\rho}_{b} \tau^{\sigma}_A \partial_{(\rho} e^a_{\sigma)} + \inv{2} E^b_{Aa} } \\ \label{eq: B terms 2}
    &\qquad + \brac{ e^{\mu}_b e^{\nu}_c \partial_{(\mu} e_{\nu)}^a + \inv{2} E^b_{ca} + \inv{2} E^c_{ba} } \brac{ e^{\rho}_b e^{\sigma}_a \partial_{(\rho} e_{\sigma)}^c + \inv{2} E^b_{ac} + \inv{2} E^a_{bc} } \ ,
\end{align}
\begin{align} \nonumber
    h^{\mn} \big(\partial_{\rho} B^{\rho}_{\mn} + B^{\rho}_{\rho\sigma} &B^{\sigma}_{\mn}\big) = h^{\mn} \tau^{\rho}_A \partial_{\rho} \partial_{\mu} \tau_{\nu}^A + h^{\mn} e^{\rho}_a \partial_{\rho} \partial_{\mu} e_{\nu}^a + h^{\mn} e^{\rho}_a \partial_{\rho} \brac{ e^b_{\mu} E^b_{\nu a}} \\ \nonumber
    & + h^{\mn} \partial_{\mu} \tau^A_{\nu} \brac{\partial_{\rho} \tau^{\rho}_A + \tau^{\rho}_A \partial_{\rho} \ln\Omega } + h^{\mn}  \partial_{\mu} e_{\nu}^a \brac{\partial_{\rho} e^{\rho}_a + e^{\rho}_a \partial_{\rho}\ln\Omega } \\ \label{eq: B terms 3}
    &+ E^b_{ba} \brac{\partial_{\rho} e^{\rho}_a + e^{\rho}_a \partial_{\rho}\ln\Omega } + h^{\mn} \tau^{\rho}_A \eta^{AB} \eta_{CD} \partial_{\rho} \tau^C_{\mu} T^D_{\nu B}  \ ,
\end{align}
\end{subequations}
after a little simplification. Using the identities 
\begin{align} \nonumber
    h^{\mn} \tau^{\rho}_A \partial_{\rho} \partial_{\mu} \tau_{\nu}^A + h^{\mn} e^{\rho}_a \partial_{\rho} \partial_{\mu} e_{\nu}^a &= h^{\mn} \partial_{\mu} \partial_{\nu} \ln\Omega + e^{\mu}_a \partial_{\mu} \brac{T^A_{Aa} + E^b_{ba}} \\ \nonumber
    &\quad- e^{\mu}_a \brac{ T^A_{A\nu} + E^b_{b \nu} } \partial_{\mu} e^{\nu}_a - e^{\mu}_a E^b_{\nu a} \partial_{\mu} e^{\nu}_b \\
    &\quad- h^{\mn} \partial_{\mu} e^a_{\rho} \partial_{\nu} e^{\rho}_a  -h^{\mn} \partial_{\rho} \tau^A_{\nu} \partial_{\mu} \tau^{\rho}_A \ ,
\end{align}
and
\begin{align}
    h^{\mn} e^{\rho}_a \partial_{\rho} \brac{ e^b_{\mu} E^b_{\nu a}} = e^{\mu}_a \partial_{\mu} E^b_{ba} - e^{\mu}_a E^b_{\nu a} \partial_{\mu} e^{\nu}_b - \inv{2} E^c_{ab}  E^c_{ab} \ ,
\end{align}
to rewrite \eqref{eq: B terms 3}, as well as
\begin{subequations}
\begin{align} \label{eq: divergence identity}
    \partial_{\mu} e^{\mu}_a + e^{\mu}_a \partial_{\mu} \ln\Omega &= - \brac{ E^b_{ba} + T^A_{Aa}} \ , \\ \label{eq: divergence identity 2}
    \partial_{\mu} \tau^{\mu}_A + \tau^{\mu}_A \partial_{\mu} \ln \Omega &= - \brac{ E^a_{aA} + T^B_{BA}} \ ,
\end{align}
\end{subequations}
to cancel terms, we can combine \eqref{eq: B terms 3} with \eqref{eq: B terms 1} to reach
\begin{align} \nonumber
    h^{\mn} \big( \partial_{\rho} B^{\rho}_{\mn} - \partial_{\nu} B^{\rho}_{\rho\mu} +& B^{\rho}_{\rho\sigma} B^{\sigma}_{\mn} \big) =  e^{\mu}_a\partial_{\mu} \brac{ 2 E^b_{ba} + T^A_{Aa} } + E^b_{ba} \brac{\partial_{\rho} e^{\rho}_a + e^{\rho}_a \partial_{\rho}\ln\Omega } \\ \nonumber
    & - e^{\mu}_a E^b_{\nu a} \partial_{\mu} e^{\nu}_b -  h^{\mn} \partial_{\mu} e^{\rho}_a \partial_{\rho} e_{\nu}^a  - h^{\mn} \partial_{\rho} \tau^A_{\nu} \partial_{\mu} \tau^{\rho}_A \\ 
    &+ e^{\mu}_a \tau^{\nu}_A \partial_{\nu} \tau^B_{\mu} \eta^{AC} \eta_{BD}  T^D_{a C} - \inv{2} E^c_{ab}  E^c_{ab} \ .
\end{align}
Furthermore, noting that
\begin{align} \nonumber
     e^{\mu}_a E^b_{\nu a} \partial_{\mu} e^{\nu}_b + h^{\mn} \partial_{\nu} e^{\rho}_a \partial_{\rho} e_{\mu}^a &+ h^{\mn} \partial_{\nu} \tau^{\rho}_A \partial_{\rho} \tau^A_{\mu} =  E^a_{bc} E^b_{ac} + T^A_{ab} E^a_{Ab} - e^{\mu}_a \tau^{\nu}_B T^B_{aA} \partial_{\nu} \tau^A_{\mu} \\ \nonumber
    &- h^{\mu\rho} \tau^{\nu}_B \tau^{\sigma}_A \partial_{\nu} \tau^A_{\mu} \partial_{\sigma} \tau^B_{\rho} - 2 h^{\mu\sigma} e^{\rho}_a \tau^{\nu}_A \partial_{\nu} e^a_{\mu} \partial_{(\rho} \tau_{\sigma)}^A \\ \label{eq: B terms 4}
    &- h^{\mu\rho} e^{\nu}_b e^{\sigma}_a \partial_{\sigma} e^b_{\rho} \partial_{\nu} e^a_{\mu} \ ,
\end{align}
we can put \eqref{eq: B terms 2} in the form
\begin{align} \nonumber
    h^{\mn} B^{\rho}_{\mu\sigma} B^{\sigma}_{\nu\rho} &= h^{\mu\rho} \tau^{\sigma}_A \tau^{\nu}_B \partial_{\nu} \tau_{\mu}^A \partial_{\sigma} \tau_{\rho}^B + 2 h^{\nu\rho} e^{\mu}_a \tau^{\sigma}_A \partial_{(\mu} \tau^A_{\nu)} \partial_{\sigma} e^a_{\rho} \\ \nonumber
    &+ h^{\mu\rho} e^{\nu}_b e^{\sigma}_a \partial_{\nu} e^a_{\mu} \partial_{\sigma} e^c_{\rho} + e^{\mu}_a \tau^{\nu}_B \partial_{\nu} \tau^A_{\mu} \brac{ \eta^{BD}\eta_{AC} T^C_{aD} + T^B_{aA}} \\ \label{eq: B terms 5}
    &+ \inv{2} \Big( T^A_{aB} T^B_{aA} + \eta^{AC} \eta_{BD} T^B_{aA} T^D_{aC} \Big) - \inv{2} E^a_{bc} E^b_{ac} - \inv{4} E^a_{bc} E^a_{bc} \ .
\end{align}
Summing \eqref{eq: B terms 4} and \eqref{eq: B terms 5} gives
\begin{align} \nonumber
    h^{\mn} R_{\mn}^{(0)} &= e^{\mu}_a \partial_{\mu} \brac{2 E^b_{ba} + T^A_{Aa}} + E^b_{ba} \brac{\partial_{\rho} e^{\rho}_a + e^{\rho}_a \partial_{\rho} \ln\Omega} - \inv{2} E^a_{bc} E^b_{ac} \\
    &\quad - \inv{4} E^a_{bc} E^a_{bc} - T^A_{ab} E^a_{Ab} - \inv{2} \brac{ T^A_{aB} T^B_{aA} + \eta^{AC} \eta_{BD} T^B_{aA} T^D_{aC} } \ ,
\end{align}
so by using \eqref{eq: divergence identity} and \eqref{eq: divergence identity 2} we have
\begin{align} \nonumber
    h^{\mn} R_{\mn}^{(0)} + \tau^{\mn} R_{\mn}^{(2)} &= - \brac{ \partial_{\mu} e^{\mu}_a + e^{\mu}_a \partial_{\mu} \ln\Omega}^2 - 2 e^{\mu}_a \partial_{\mu} \brac{ \partial_{\nu} e^{\nu}_a + e^{\nu}_a \partial_{\nu} \ln\Omega} - \inv{2} E^a_{bc} E^b_{ac} \\ \label{eq: finite ricci terms}
    &\quad- \inv{4} E^a_{bc} E^a_{bc} - T^A_{ab} E^a_{Ab} - \inv{2} \brac{T^A_{aB} T^B_{aA} + \eta^{AC} \eta_{BD} T^B_{aA} T^D_{aC}} \ .
\end{align}
Since
\begin{equation}
    T^A_{aB} T^B_{aA} + \eta^{AC} \eta_{BD} T^B_{aA} T^D_{aC} - T^A_{Aa} T^B_{Ba} = 4 T^+_{-a} T^-_{+a} \ ,
\end{equation}
we see that inserting \eqref{eq: finite ricci terms} into \eqref{eq: nrst action} gives
\begin{align} \nonumber
    S_{NS} = \bigintssss d^{10}x \,\Omega e^{-2\varphi}&\bigg( 
    - \brac{ \partial_{\mu} e^{\mu}_a + e^{\mu}_a \partial_{\mu} \ln\Omega}^2 - 2 e^{\mu}_a \partial_{\mu} \brac{ \partial_{\nu} e^{\nu}_a + e^{\nu}_a \partial_{\nu} \ln\Omega} \\ \nonumber
    &- \inv{4} E^c_{ab} E^c_{ab} - \inv{2} E^a_{bc} E^b_{ac} - T^A_{ab} E^a_{Ab} - 2 T^+_{-a} T^-_{+a} \\
    &+ 4 h^{\mn} \partial_{\mu} \varphi \partial_{\nu} \varphi + \inv{2} T^+_{ab} h_{+ab} - \inv{2} T^-_{ab} h_{-ab} - \inv{12} h_{abc} h_{abc} \bigg) \ ,
\end{align}
exactly matching \eqref{eq: gg bosonic action components}.

\subsection{Quadratic Fermionic Terms} \label{sect: normal NRST expansion fermion}

Now let us find the limit of the quadratic fermion terms in the $\cal{N}=1$ supergravity action, as was done in \cite{Bergshoeff:2021tfn}, and show that result is identical to that computed in section \ref{sect: fermions & susy}. The action we find shall differ slightly than the one considered there due to a field redefinition we take that makes it simpler to match to the generalised geometry result.

We may start with the relativistic dilatino action
\begin{align}
    S_{\lambda} = \int d^{10}x\, \sqrt{-g} e^{-2\phi} \brac{\Bar{\lambda} \gamma^M e^{\mu}_M D_{\mu} \lambda - \inv{24} H_{\mn\rho} e^{\mu}_M e^{\nu}_N e^{\rho}_P \Bar{\lambda} \gamma_{MNP} \lambda } \ .
\end{align}
Here we have
\begin{equation}
    D_{\mu} \lambda = \partial_{\mu} \lambda + \inv{4} \omega^{MN}_{\mu} \gamma_{MN} \lambda \ ,
\end{equation}
with the spin connection
\begin{equation}
    \omega^{MN}_{\mu} = - e^{\nu N} \partial_{\mu} e^M_{\nu} + \Gamma^{\nu}_{\rho\mu} e_{\nu}^M e^{\rho N} \ .
\end{equation}
Its non-Lorentzian decomposition is
\begin{subequations}
\begin{align}
    \omega^{01}_{\mu} &= \inv{2} \brac{T^0_{1\mu} + T^1_{0\mu} + \eta_{AB} \tau^A_{\mu} T^B_{01} } + \frac{c^{-2}}{2}  e^a_{\mu} E^a_{01} \ , \\
    \omega^{Aa}_{\mu} &= \frac{c}{2}\brac{T^A_{a\mu} + \eta^{AB} \eta_{CD} \tau^C_{\mu} T^D_{aB}} + \frac{c^{-1}}{2} \eta^{AB} \brac{ E^a_{\mu B} + e^b_{\mu} E^b_{aB}} \ , \\
    \omega^{ab}_{\mu} &= - \frac{c^2}{2} \eta_{AB} \tau_{\mu}^A T^B_{ab} + \inv{2} \brac{E^a_{b\mu} - E^b_{a\mu} - e^c_{\mu} E^c_{ab} } \ ,
\end{align}
\end{subequations}
while that of $H_3$ (with the vielbein scaling taken into account) is
\begin{subequations}
\begin{align}
    H_{ABa} &= 2 T^C_{a[A} \epsilon_{B]C} + c^{-2} h_{ABa} \ , \\
    H_{Aab} &= c \epsilon_{AB} T^B_{ab} + c^{-1} h_{Aab} \ , \\
    H_{abc} &= h_{abc} \ .
\end{align}
\end{subequations}
In addition to the rescaling of the bosonic fields we take
\begin{equation}
    \lambda = c^{1/2} \lambda_{(+)} + c^{-1/2} \lambda_{(-)} \ ,
\end{equation}
with the chiral components defined in \eqref{eq: lambda chiral}. With this, the kinetic term becomes (using various identical cancellations between terms to simplify things)
\begin{align} \nonumber
    \Bar{\lambda} \gamma^M e^{\mu}_M D_{\mu} \lambda &= \frac{c^2}{4\sqrt{2}} T^-_{ab} \Bar{\lambda}_{(+)} \gamma_0 \gamma_{ab} \lambda_{(+)} - \sqrt{2} \Bar{\lambda}_{(+)} \gamma_0 \tau^{\mu}_+ \partial_{\mu} \lambda_{(+)} + \Bar{\lambda}_{(-)} \gamma_a e^{\mu}_a \partial_{\mu} \lambda_{(+)}  \\ \nonumber
    &\quad + \Bar{\lambda}_{(+)} \gamma_a e^{\mu}_a \partial_{\mu} \lambda_{(-)} + \inv{2} \brac{ T^0_{1a} + T^1_{0a}} \Bar{\lambda}_{(-)} \gamma_a \lambda_{(+)} - \inv{2\sqrt{2}} E^a_{b+} \Bar{\lambda}_{(+)} \gamma_0 \gamma_{ab} \lambda_{(+)} \\
    &\quad+ \inv{4\sqrt{2}} T^+_{ab} \Bar{\lambda}_{(-)} \gamma_0 \gamma_{ab} \lambda_{(-)} + \inv{4} E^c_{ab} \Bar{\lambda}_{(-)} \gamma_{abc} \lambda_{(+)} + O(c^{-2}) \ ,
\end{align}
and doing the same for the coupling to the $B$-field gives
\begin{align} \nonumber
    - \inv{24} H_{MNP} \Bar{\lambda} \gamma^{MNP} \lambda =\,& - \frac{c^2}{4\sqrt{2}} T^-_{ab} \Bar{\lambda}_{(+)} \gamma_{ab} \gamma_0 \lambda_{(+)} + \inv{2}T^A_{aA} \Bar{\lambda}_{(+)} \gamma_a \lambda_{(-)} \\ \nonumber
    &+ \inv{4\sqrt{2}} h_{+ab} \Bar{\lambda}_{(+)} \gamma_{ab} \gamma_0 \lambda_{(+)} + \inv{4\sqrt{2}} T^+_{ab} \Bar{\lambda}_{(-)} \gamma_{ab} \gamma_0 \lambda_{(-)} \\
    &- \inv{12} h_{abc} \Bar{\lambda}_{(+)} \gamma_{abc} \lambda_{(-)} + O(c^{-2}) \ .
\end{align}
The divergent terms cancel, and we may use 
\begin{equation}
    T^A_{Aa} + T^0_{1a} + T^1_{0a} = 2 T^+_{+a}
\end{equation}
to see that the $c\to\infty$ limit gives
\begin{align} \nonumber
    S_{\lambda} \to \int d^{10}x \, \Omega \, e^{-2\varphi} \bigg(&
    - \sqrt{2} \Bar{\lambda}_{(+)} \gamma_0 \tau^{\mu}_+ \lambda_{(+)} + \Bar{\lambda}_{(-)} \gamma_a e^{\mu}_a \partial_{\mu} \lambda_{(+)} + \Bar{\lambda}_{(+)} \gamma_a e^{\mu}_a \partial_{\mu} \lambda_{(-)} \\ \nonumber
    &+ T^+_{+a} \Bar{\lambda}_{(-)} \gamma_a \lambda_{(+)} + \inv{2\sqrt{2}} T^+_{ab} \Bar{\lambda}_{(-)} \gamma_0 \gamma_{ab} \lambda_{(-)} \\ \nonumber
    &+ \inv{4\sqrt{2}} \brac{2E^a_{+b} + h_{+ab} } \Bar{\lambda}_{(+)} \gamma_0 \gamma_{ab} \lambda_{(+)} \\
    &- \inv{12} \brac{ h_{abc} - 3 E^c_{ab} } \Bar{\lambda}_{(-)} \gamma_{abc} \lambda_{(+)} 
    \bigg) \ .
\end{align}
Scaling the components as
\begin{subequations}
\begin{align}
    \lambda_{(+)} &\to 2^{1/4} \lambda_{(+)} \ , \\
    \lambda_{(-)} &\to 2^{-1/4} \lambda_{(-)} \ ,
\end{align}
\end{subequations}
this is equivalent to
\begin{align} \nonumber
    S_{\lambda} = \int d^{10}x \, \Omega \, e^{-2\varphi} \bigg(&
    - 2 \Bar{\lambda}_{(+)} \gamma_0 \tau^{\mu}_+ + \Bar{\lambda}_{(-)} \gamma_a e^{\mu}_a \partial_{\mu} \lambda_{(+)} + \Bar{\lambda}_{(+)} \gamma_a e^{\mu}_a \partial_{\mu} \lambda_{(-)} \\ \nonumber
    &+ T^+_{+a} \Bar{\lambda}_{(-)} \gamma_a \lambda_{(+)} + \inv{4} T^+_{ab} \Bar{\lambda}_{(-)} \gamma_0 \gamma_{ab} \lambda_{(-)} \\ \nonumber
    &+ \inv{4} \brac{2E^a_{+b} + h_{+ab} } \Bar{\lambda}_{(+)} \gamma_0 \gamma_{ab} \lambda_{(+)} \\
    &- \inv{12} \brac{ h_{abc} - 3 E^c_{ab} } \Bar{\lambda}_{(-)} \gamma_{abc} \lambda_{(+)} 
    \bigg) \ ,
\end{align}
which exactly matches \eqref{eq: gg NRST rho action}.

Next, let us consider the mixed dilatino-gravitino terms. The relativistic starting point is
\begin{align}
    S_{\lambda \psi} = \int d^{10} x \,\sqrt{-g} e^{-2\phi} \brac{ - 2 \bar{\psi}^{\mu} D_{\mu} \lambda + \inv{4} H_{\mn\rho} \bar{\psi}^{\mu} \Gamma^{\nu\rho} \lambda} \ .
\end{align}
We have already seen how to decompose the dilatino, and we take
\begin{equation}
    \psi_{\mu} = c^{1/2} \psi_{\mu (+)} + c^{-1/2} \psi_{\mu (-)} \ ,
\end{equation}
for the gravitino, with chiralities defined as in \eqref{eq: psi chiral}. Then, using our previous results we find
\begin{align} \nonumber
    - 2 \bar{\psi}^{\mu} D_{\mu} \lambda &= \frac{c^2}{\sqrt{2}} T^-_{ab} \bar{\psi}^a_{(+)} \gamma_{0b} \lambda_{(+)} - 2 \bar{\psi}^a_{(+)} e^{\mu}_a \partial_{\mu} \lambda_{(-)} - 2 \bar{\psi}^a_{(-)} e^{\mu}_a \partial_{\mu} \lambda_{(+)} \\ \nonumber
    &\quad + \inv{4} \eta_{AB} T^B_{ab} \brac{\bar{\psi}_{(+)}^A \gamma_{ab} \lambda_{(-)} + \bar{\psi}^A_{(-)} \gamma_{ab} \lambda_{(+)} } + \inv{\sqrt{2}} T^+_{ab} \bar{\psi}^a_{(-)} \gamma_{0b} \lambda_{(-)} \\ \nonumber
    &\quad- \inv{4} \brac{2 E^a_{bc} - E^c_{ab}} \brac{\bar{\psi}^c_{(+)} \gamma_{ab} \lambda_{(-)} + \bar{\psi}^c_{(-)} \gamma_{ab} \lambda_{(+)} } \\ \nonumber
    &\quad- \inv{\sqrt{2}} \Big( T^A_{aA} \bar{\psi}^-_{(+)} + 2 T^-_{a+} \bar{\psi}^+_{(+)} - \brac{E^a_{b+} + E^b_{a+} \Big) \bar{\psi}^b_{(+)}} \gamma_{0a} \lambda_{(+)} \\
    &\quad - \inv{2} \brac{T^0_{1a} + T^1_{0a}} \brac{\bar{\psi}^a_{(-)} \lambda_{(+)} - \bar{\psi}^a_{(+)} \lambda_{(-)}} + O(c^{-2}) \ ,
\end{align}
for the kinetic term, and 
\begin{align} \nonumber
    \inv{4} H_{\mn\rho} \bar{\psi}^{\mu} \Gamma^{\nu\rho} \rho &= - \frac{c^2}{\sqrt{2}} T^-_{ab} \bar{\psi}^a_{(+)} \gamma_{0b} \lambda_{(+)} + \inv{\sqrt{2}} T^A_{aA} \bar{\psi}^-_{(+)} \gamma_{0a} \lambda_{(+)} \\ \nonumber
    &\quad+ \inv{\sqrt{2}} T^+_{ab} \bar{\psi}^a_{(-)} \gamma_{0b} \lambda_{(-)} + \inv{4} \epsilon_{AB} T^B_{ab} \brac{\bar{\psi}^A_{(+)} \gamma_{ab} \lambda_{(-)} + \bar{\psi}^A_{(-)} \gamma_{ab} \lambda_{(+)} } \\ \nonumber
    &\quad+ \inv{2} T^A_{aA} \brac{ \bar{\psi}^a_{(-)} \lambda_{(+)} - \bar{\psi}^a_{(+)} \lambda_{(-)}} + \inv{4} h_{abc} \brac{\bar{\psi}^c_{(+)} \gamma_{ab} \lambda_{(-)} + \bar{\psi}^c_{(-)} \gamma_{ab} \lambda_{(+)} } \\
    &\quad+ \inv{\sqrt{2}} h_{+ab} \bar{\psi}^a_{(+)} \gamma_{0b} \lambda_{(+)} + O(c^{-2}) \ ,
\end{align}
for the coupling to the $B$-field. Combining the two, we see that the divergences cancel, giving the result
\begin{align} \nonumber
    S_{\lambda \psi} = \int d^{10} x \, \Omega e^{-2\phi} \bigg(& 
    - 2 \bar{\psi}^a_{(+)} e^{\mu}_a \partial_{\mu} \lambda_{(-)} - 2 \bar{\psi}^a_{(-)} e^{\mu}_a \partial_{\mu} \lambda_{(+)} - \inv{2} T^-_{ab} \Big(\bar{\psi}^+_{(+)} \gamma_{ab} \lambda_{(-)} \\ \nonumber
    &+ \bar{\psi}^+_{(-)} \gamma_{ab} \lambda_{(+)} \Big) + \sqrt{2} T^+_{ab} \bar{\psi}^a_{(-)} \gamma_{0b} \lambda_{(-)}  \\ \nonumber
    &+ T^+_{a+} \brac{\bar{\psi}^a_{(-)} \lambda_{(+)} - \bar{\psi}^a_{(+)} \lambda_{(-)}} + \sqrt{2} T^-_{+a} \bar{\psi}^+_{(+)} \gamma_{0a} \lambda_{(+)} \\ \nonumber
    & + \inv{\sqrt{2}} \brac{ h_{+ab} - E^a_{+b} -E^b_{+a} } \bar{\psi}^a_{(+)} \gamma_{0b} \lambda_{(+)}
    \\
    & + \inv{4} \brac{ h_{abc} - 2 E^a_{bc} + E^c_{ab}} \brac{\bar{\psi}^c_{(+)} \gamma_{ab} \lambda_{(-)} + \bar{\psi}^c_{(-)} \gamma_{ab} \lambda_{(+)} } 
    \bigg) \ ,
\end{align}
in the $c\to\infty$ limit. Taking the scaling
\begin{subequations} \label{eq: psi scaling}
\begin{align}
    \psi^{+}_{(+)} &\to 2^{-1/4} \psi^+_{(+)} \ , \\
    \psi^{+}_{(-)} &\to 2^{-3/4} \psi^+_{(-)} \ , \\
    \psi^a_{(+)} &\to 2^{1/4} \psi^a_{(+)} \ , \\
    \psi^a_{(-)} &\to 2^{-1/4} \psi^a_{(-)} \ , 
\end{align}
\end{subequations}
and combining with the scaling of $\lambda$ given above we find
\begin{align} \nonumber
    S_{\lambda \psi} = \int d^{10} x \, \Omega e^{-2\phi} \bigg(& 
    - 2 \bar{\psi}^a_{(+)} e^{\mu}_a \partial_{\mu} \lambda_{(-)} - 2 \bar{\psi}^a_{(-)} e^{\mu}_a \partial_{\mu} \lambda_{(+)} - \inv{2\sqrt{2}} T^-_{ab} \Big(\bar{\psi}^+_{(+)} \gamma_{ab} \lambda_{(-)} \\ \nonumber
    &+ \bar{\psi}^+_{(-)} \gamma_{ab} \lambda_{(+)} \Big) +  T^+_{ab} \bar{\psi}^a_{(-)} \gamma_{0b} \lambda_{(-)}  \\ \nonumber
    &+ T^+_{a+} \brac{\bar{\psi}^a_{(-)} \lambda_{(+)} - \bar{\psi}^a_{(+)} \lambda_{(-)}} +  \sqrt{2} T^-_{+a} \bar{\psi}^+_{(+)} \gamma_{0a} \lambda_{(+)} \\ \nonumber
    & +  \brac{ h_{+ab} - E^a_{+b} -E^b_{+a} } \bar{\psi}^a_{(+)} \gamma_{0b} \lambda_{(+)}
    \\
    & + \inv{4} \brac{ h_{abc} - 2 E^a_{bc} + E^c_{ab}} \brac{\bar{\psi}^c_{(+)} \gamma_{ab} \lambda_{(-)} + \bar{\psi}^c_{(-)} \gamma_{ab} \lambda_{(+)} } 
    \bigg) \ ,
\end{align}
which we see agrees with the generalised geometry result \eqref{eq: gg mixed terms}.

Finally, we come to the quadratic gravitino term
\begin{equation}
    S_{\psi} = \int d^{10} x \, \sqrt{-g} e^{-2\phi} \bigg( - \bar{\psi}_{\mu} \slashed{D} \psi^{\mu} + \inv{2} H_{\mn\rho} \bar{\psi}^{\mu} \gamma^{\nu} \psi^{\rho} + \inv{24} H_{\nu\rho\sigma} \bar{\psi}_{\mu} \gamma^{\nu\rho\sigma} \psi^{\mu}  \bigg) \ ,
\end{equation}
with the vector-spinor covariant derivative given by
\begin{align} \nonumber
    \slashed{D} \psi^M &= \gamma^N e^{\mu}_N \partial_{\mu} \psi^M + e^{\mu}_P \omega^{MN}_{\mu} \gamma^P \psi_N + \inv{4} e^{\mu}_Q \omega^{NP}_{\mu} \gamma^Q \gamma_{NP} \psi^M \\ \nonumber
    &= \gamma^N e^{\mu}_N \partial_{\mu} \psi^M + e^{\mu}_P \omega^{MN}_{\mu} \gamma^P \psi_N + \inv{2} e^{\mu}_N \omega_{\mu}^{NP}  \gamma_P \psi^M \\
    &\qquad + \inv{4} e^{\mu}_R \omega^{NP}_{\mu} \eta^{QR} \ \gamma_{NPQ} \psi^M\ ,
\end{align}
in a local Lorentz basis. As we have the identity
\begin{equation}
    \bar{\psi}_M \gamma_P \psi^M = 0 \ ,
\end{equation}
the third term is absent in $\bar{\psi}_M \slashed{D} \psi^M$. Computing the derivative term gives
\begin{align} \nonumber
    - \bar{\psi}_{\mu} \slashed{D} \psi^{\mu} = \,& \frac{c^2}{\sqrt{2}} T^-_{ab} \bar{\psi}^a_{(+)} \gamma_0 \psi^b_{(+)} - \frac{c^2}{4\sqrt{2}} T^-_{ab} \bar{\psi}^c_{(+)} \gamma_{0ab} \psi^c_{(+)} + \sqrt{2} \tau_+^{\mu} \bar{\psi}^a_{(+)} \gamma_0 \partial_{\mu} \psi^a_{(+)} \\ \nonumber
    &- e^{\mu}_b \bar{\psi}^a_{(-)} \gamma_b \partial_{\mu} \psi^a_{(+)} - e^{\mu}_b \bar{\psi}^a_{(+)} \gamma_b \partial_{\mu} \psi^a_{(-)} + \sqrt{2} T^A_{Aa} \bar{\psi}^-_{(+)} \gamma_0 \psi^a_{(+)} \\ \nonumber
    &+  T^+_{ab} \brac{ \bar{\psi}^-_{(+)} \gamma_b \psi^a_{(-)} + \bar{\psi}^-_{(-)} \gamma_b \psi^a_{(+)} } + \inv{\sqrt{2}} T^+_{ab} \bar{\psi}^a_{(-)} \gamma_0 \psi^b_{(-)} \\ \nonumber
    &+  T^-_{ab} \brac{ \bar{\psi}^+_{(+)} \gamma_b \psi^a_{(-)} + \bar{\psi}^+_{(-)} \gamma_b \psi^a_{(+)} }  - \sqrt{2} E^a_{+b} \bar{\psi}^a_{(+)} \gamma_0 \psi^b_{(+)} \\ \nonumber
    &- \inv{2} \brac{ 2E^a_{bc} - E^c_{ab}} \brac{ \bar{\psi}^a_{(+)} \gamma_c \psi^b_{(-)} + \bar{\psi}^a_{(-)} \gamma_c \psi^b_{(+)}  }  \\ \nonumber
    &+ 2 \sqrt{2} T^-_{+a} \bar{\psi}^+_{(+)} \gamma_0 \psi^a_{(+)}  + \inv{2\sqrt{2}} T^-_{ab} \bar{\psi}^+_{(+)} \gamma_{0ab} \psi^-_{(+)} \\ \nonumber
    &- \inv{2\sqrt{2}} E^a_{+b} \bar{\psi}^c_{(+)} \gamma_{0ab} \psi^c_{(+)} - \inv{4\sqrt{2}} T^+_{ab} \bar{\psi}^c_{(-)} \gamma_{0ab} \psi^c_{(-)} \\ 
    &- \inv{2} (T^+_{+a} - T^-_{-a}) \bar{\psi}^c_{(-)} \gamma_a \psi^b_{(+)} - \inv{4} E^c_{ab} \bar{\psi}^d_{(+)} \gamma_{abc} \psi^d_{(-)} + O(c^{-2})\ ,
\end{align}
while the couplings to the $B$-field are
\begin{align} \nonumber
    \inv{2} H_{\mn\rho} \bar{\psi}^{\mu} \gamma^{\nu} \psi^{\rho} = \,& - \frac{c^2}{\sqrt{2}} T^-_{ab} \bar{\psi}^a_{(+)} \gamma_0 \psi^b_{(+)} - \sqrt{2} T^A_{Aa} \bar{\psi}^-_{(+)} \gamma_0 \psi^a_{(+)} \\ \nonumber
    &+ T^-_{ab} \brac{\bar{\psi}^+_{(+)} \gamma_b \psi^a_{(-)} + \bar{\psi}^+_{(-)} \gamma_b \psi^a_{(+)} } \\ \nonumber
    &- T^+_{ab} \brac{\bar{\psi}^-_{(+)} \gamma_b \psi^a_{(-)} + \bar{\psi}^-_{(-)} \gamma_b \psi^a_{(+)}} \\ \nonumber
    &+ \inv{\sqrt{2}} T^+_{ab} \bar{\psi}^a_{(-)} \gamma_0 \psi^b_{(-)} + \inv{\sqrt{2}} h_{+ab} \bar{\psi}^a_{(+)} \gamma_0 \psi^b_{(+)} \\ 
    &- \inv{2} h_{abc} \brac{ \bar{\psi}^a_{(+)} \gamma_c \psi^b_{(-)} + \bar{\psi}^a_{(-)} \gamma_c \psi^b_{(+)} } + O(c^{-2})
    \ ,
\end{align}
and
\begin{align} \nonumber
    \inv{24} H_{\nu\rho\sigma} \bar{\psi}_{\mu} \gamma^{\nu\rho\sigma} \psi^{\mu} = \,& \frac{c^2}{4\sqrt{2}} T^-_{ab} \bar{\psi}^c_{(+)} \gamma_{0ab} \psi^c_{(+)} - \inv{2} T^A_{Aa} \bar{\psi}^b_{(-)} \gamma_a \psi^b_{(+)} \\ \nonumber
    &- \inv{2\sqrt{2}} T^-_{ab} \bar{\psi}^+_{(+)} \gamma_{0ab} \psi^-_{(+)} - \inv{4\sqrt{2}} h_{+ab} \bar{\psi}^c_{(+)} \gamma_{0ab} \psi^c_{(+)}  \\ 
    &- \inv{4\sqrt{2}} T^+_{ab} \bar{\psi}^c_{(-)} \gamma_{0ab} \psi^c_{(-)} + \inv{12} h_{abc} \bar{\psi}^d_{(+)} \gamma_{abc} \psi^d_{(-)} + O(c^{-2})
    \ .
\end{align}
We see that the divergent terms cancel: putting these together and taking the limit gives
\begin{align} \nonumber
    S_{\psi} = \bigintssss d^{10}x \, \Omega e^{-2\varphi} \bigg(& \sqrt{2} \tau^{\mu}_+ \bar{\psi}^a_{(+)} \gamma_0 \partial_{\mu} \psi^a_{(+)} - e^{\mu}_b \bar{\psi}^a_{(-)} \gamma_b \partial_{\mu} \psi^a_{(+)} - e^{\mu}_b \bar{\psi}^a_{(+)} \gamma_b \partial_{\mu} \psi^a_{(-)} \\ \nonumber
    &+ 2 T^-_{ab} \brac{\bar{\psi}^+_{(+)} \gamma_b \psi^a_{(-)} + \bar{\psi}^+_{(-)} \gamma_b \psi^a_{(+)} } + \sqrt{2} T^+_{ab} \bar{\psi}^a_{(-)} \gamma_0 \psi^b_{(-)} \\ \nonumber
    &+ 2 \sqrt{2} T^-_{+a} \bar{\psi}^+_{(+)} \gamma_0 \psi^a_{(+)}
    - \inv{2\sqrt{2}} T^+_{ab} \bar{\psi}^c_{(-)} \gamma_{0ab} \psi^c_{(-)} \\ \nonumber
    &- T^+_{+a} \bar{\psi}^b_{(-)} \gamma_a \psi^b_{(+)} + \inv{\sqrt{2}} \brac{h_{+ab} - 2 E^a_{+b}} \bar{\psi}^a_{(+)} \gamma_0 \psi^b_{(+)} \\ \nonumber
    &- \inv{2} \brac{h_{abc} + 2 E^a_{bc} - E^c_{ab}} \brac{ \bar{\psi}^a_{(+)} \gamma_c \psi^b_{(-)} + \bar{\psi}^a_{(-)} \gamma_c \psi^b_{(+)} } \\ \nonumber
    &- \inv{4\sqrt{2}} \brac{ h_{+ab} + 2 E^a_{+b}} \bar{\psi}^c_{(+)} \gamma_{0ab} \psi^c_{(+)} \\
    &+ \inv{12} \brac{h_{abc} - 3 E^c_{ab}} \bar{\psi}^d_{(+)} \gamma_{abc} \psi^d_{(-)} \bigg) \ .
\end{align}
Applying the scaling \eqref{eq: psi scaling} takes this to
\begin{align} \nonumber
    S_{\psi} = \bigintssss d^{10}x \, \Omega e^{-2\varphi} \bigg(& 2 \tau^{\mu}_+ \bar{\psi}^a_{(+)} \gamma_0 \partial_{\mu} \psi^a_{(+)} - e^{\mu}_b \bar{\psi}^a_{(-)} \gamma_b \partial_{\mu} \psi^a_{(+)} - e^{\mu}_b \bar{\psi}^a_{(+)} \gamma_b \partial_{\mu} \psi^a_{(-)} \\ \nonumber
    &+ \sqrt{2} T^-_{ab} \brac{\bar{\psi}^+_{(+)} \gamma_b \psi^a_{(-)} + \bar{\psi}^+_{(-)} \gamma_b \psi^a_{(+)} } +  T^+_{ab} \bar{\psi}^a_{(-)} \gamma_0 \psi^b_{(-)} \\ \nonumber
    &+ 2 \sqrt{2} T^-_{+a} \bar{\psi}^+_{(+)} \gamma_0 \psi^a_{(+)}
    - \inv{4} T^+_{ab} \bar{\psi}^c_{(-)} \gamma_{0ab} \psi^c_{(-)} \\ \nonumber
    &- T^+_{+a} \bar{\psi}^b_{(-)} \gamma_a \psi^b_{(+)} +  \brac{h_{+ab} - 2 E^a_{+b}} \bar{\psi}^a_{(+)} \gamma_0 \psi^b_{(+)} \\ \nonumber
    &- \inv{2} \brac{h_{abc} + 2 E^a_{bc} - E^c_{ab}} \brac{ \bar{\psi}^a_{(+)} \gamma_c \psi^b_{(-)} + \bar{\psi}^a_{(-)} \gamma_c \psi^b_{(+)} } \\ \nonumber
    &- \inv{4} \brac{ h_{+ab} + 2 E^a_{+b}} \bar{\psi}^c_{(+)} \gamma_{0ab} \psi^c_{(+)} \\
    &+ \inv{12} \brac{h_{abc} - 3 E^c_{ab}} \bar{\psi}^d_{(+)} \gamma_{abc} \psi^d_{(-)} \bigg) \ ,
\end{align}
which precisely matches \eqref{eq: gravitino quadratic terms action}.

\section{Variation of the NRST Generalised Metric and Supersymmetry} \label{sect: variation}

To compute the relation between the supersymmetry transformations of the NRST generalised metric and those of the familiar supergravity variables we must find the components of $\delta \cal{G}$ in the $C_{\pm}$ bases. Starting from the form \eqref{eq: NRST GMet 1} and \eqref{eq: NRST GMet 2} and writing $\delta \cal{G}$ in a coordinate basis as
\begin{align}
    \delta\cal{G} = \begin{pmatrix}
        \delta \tensor{\cal{G}}{^{\mu}_{\nu}} & \delta \cal{G}^{\mn} \\
        \delta \cal{G}_{\mn} & \delta \tensor{\cal{G}}{^{\nu}_{\mu}}
    \end{pmatrix} \ ,
\end{align}
where we have used the symmetry of $\cal{G}$, we find
\begin{subequations}
\begin{align} \nonumber
    \delta \cal{G}_{\mn} &= 2 e^a_{(\mu} \delta e^a_{\nu)} + 2 b_{\rho(\mu} \big( \tau^+_{\nu)} \delta \tau^{\rho}_+ + \delta \tau^+_{\nu)} \tau_+^{\rho} - \tau^-_{\nu)} \delta \tau^{\rho}_- - \delta \tau^-_{\nu)} \tau_-^{\rho}  \big) \\
    &\quad+ 2 \delta b_{\rho (\mu} \big( \tau^+_{\nu)} \tau^{\rho}_+ - \tau^-_{\nu)} \tau^{\rho}_- \big) + 2 e^{(\rho}_a \delta e^{\sigma)}_a b_{\mu\rho} b_{\nu \sigma} - 2 b_{\sigma (\nu} \delta b_{\mu) \rho} e^{\rho}_a e^{\sigma}_a \ , \\
    \delta \tensor{\cal{G}}{^{\mu}_{\nu}} &= \delta \tau^{\mu}_+ \tau^+_{\nu} + \tau^{\mu}_+ \delta \tau_{\nu}^+ - \delta \tau^{\mu}_- \tau^-_{\nu} - \tau^{\mu}_- \delta \tau_{\nu}^- + \delta b_{\rho\nu} e^{\mu}_a e^{\rho}_a + 2 e^{(\mu}_a \delta e^{\rho)}_a b_{\rho\nu} \ , \\
    \delta \cal{G}^{\mn} &= 2 e^{(\mu}_a \delta e^{\nu)}_a \ .
\end{align}
\end{subequations}
It is then straightforward to compute the orthonormal basis components using
\begin{equation}
    \delta \cal{G}_{M \dN} = \cal{E}^{+\,\mu}_M \cal{E}^{-\,\nu}_{\dN} \delta \cal{G}_{\mn} + \big( \cal{E}^{+\,\mu}_{M} \cal{E}^-_{\dN\nu} + \cal{E}^+_{M\nu} \cal{E}^{-\,\mu}_{\dN} \big) \delta \tensor{\cal{G}}{^{\nu}_{\mu}} + \cal{E}^+_{M\mu} \cal{E}^-_{\dN\nu} \delta\cal{G}^{\mn} \ ,
\end{equation}
where we obtain
\begin{subequations} \label{eq: variation}
\begin{align}
    \delta \cal{G}_{- \dot{+}} &= 0 \ , \\
    \delta \cal{G}_{- \dot{-}} &= - 2 \tau^{\mu}_- \delta \tau^+_{\mu} \ , \\
    \delta \cal{G}_{- \dot{a}} &=  -\sqrt{2} e^{\mu}_a \delta \tau^+_{\mu} \ , \\
    \delta \cal{G}_{+\dot{+}} &= - 2 \tau^{\mu}_+ \delta \tau^-_{\mu} \ , \\
    \delta \cal{G}_{+\dot{-}} &= 2 \tau^{\mu}_+ \tau^{\nu}_- \delta b_{\mn} \ , \\
    \delta \cal{G}_{+ \dot{a}} &= \sqrt{2} \brac{ \tau^{\mu}_+ \delta e^a_{\mu} + \tau^{\mu}_+ e^{\nu}_a \delta b_{\mn}} \ , \\
    \delta \cal{G}_{a \dot{+}} &= - \sqrt{2} e^{\mu}_a \delta \tau^-_{\mu} \ , \\
    \delta \cal{G}_{a \dot{-}} &= \sqrt{2} \brac{ \tau^{\mu}_- \delta e^a_{\mu} - \tau^{\mu}_- e^{\nu}_a \delta b_{\mn} } \ , \\
    \delta \cal{G}_{a \dot{b}} &= e^{\mu}_a \delta e^b_{\mu} + e^{\mu}_b \delta e^a_{\mu} + e^{\mu}_a e^{\nu}_b \delta b_{\mn} \ ,
\end{align}
\end{subequations}
using variations of the vielbein that preserve the relations \eqref{eq: vielbein relations}. 

The bosonic supersymmetry transformations of \cite{Bergshoeff:2021tfn} are, including a factor of $1/2$ to align our fermion conventions with theirs,
\begin{subequations}
\begin{align}
    \delta e^a_{\mu} &= \inv{2} \brac{ \bar{\bm{\epsilon}}_{(+)} \gamma_a \psi_{\mu(-)} + \bar{\bm{\epsilon}}_{(-)} \gamma_a \psi_{\mu(+)}} \ , \\
    \delta \tau^+_{\mu} &= - \inv{\sqrt{2}} \bar{\bm{\epsilon}}_{(+)} \gamma_0 \psi_{\mu(+)} \ , \\
    \delta \tau^-_{\mu} &= 0 \ , \\
    \delta b_{\mn} &= 2\sqrt{2}  \bar{\bm{\epsilon}}_{(-)} \tau^+_{[\mu} \psi_{\nu](-)} + \bar{\bm{\epsilon}}_{(+)} \gamma_a e^a_{[\mu} \psi_{\nu] (-)} + \bar{\bm{\epsilon}}_{(-)} \gamma_a e^a_{[\mu} \psi_{\nu] (+)} \ .
\end{align}
\end{subequations}
Using the fermion components scalings above, along with 
\begin{subequations}
\begin{align}
    \bm{\epsilon}_{(+)} &\to 2^{1/4} \bm{\epsilon}_{(+)} \ , \\
    \bm{\epsilon}_{(-)} &\to 2^{-1/4} \bm{\epsilon}_{(-)} \ , 
\end{align}
\end{subequations}
we see that substituting these transformations into \eqref{eq: variation} gives
\begin{subequations}
\begin{align}
    \delta \cal{G}_{-\dot{+}} &= 0 \ , \\
    \delta \cal{G}_{-\dot{-}} &= - \sqrt{2} \bar{\bm{\epsilon}}_{(+)} \gamma_0 \psi^+_{(+)} \ , \\
    \delta \cal{G}_{-\dot{a}} &= \sqrt{2} \bar{\bm{\epsilon}}_{(+)} \gamma_0 \psi^a_{(+)} \ , \\
    \delta \cal{G}_{+\dot{+}} &= 0 \ , \\
    \delta \cal{G}_{+\dot{-}} &= - \sqrt{2} \bar{\bm{\epsilon}}_{(-)} \gamma_0 \psi^+_{(-)} \ , \\
    \delta\cal{G}_{+\dot{a}} &= \sqrt{2} \bar{\bm{\epsilon}}_{(-)} \gamma_0 \psi^a_{(-)} \ , \\
    \delta \cal{G}_{a\dot{+}} &= 0 \ , \\
    \delta \cal{G}_{a\dot{-}} &= - \bar{\bm{\epsilon}}_{(+)} \gamma_a \psi^+_{(-)} - \bar{\bm{\epsilon}}_{(-)} \gamma_a \psi^+_{(+)} \ , \\
    \delta \cal{G}_{a\dot{b}} &= \bar{\bm{\epsilon}}_{(+)} \gamma_a \psi^b_{(-)} + \bar{\bm{\epsilon}}_{(-)} \gamma_a \psi^b_{(+)} \ ,
\end{align}
\end{subequations}
which precisely match the components of
\begin{equation}
    \delta \cal{G}_{M\dN} = \inv{2} \sigma^{-2} \bar{\epsilon} \gamma_M \Psi_{\dN} \ ,
\end{equation}
with
\begin{subequations}
\begin{align}
    \epsilon &= 2^{3/4} \sigma \bm{\epsilon} \ , \\
    \Psi^{\dM} &= 2^{1/4} \sigma \psi^{\dM} \ .
\end{align}
\end{subequations}

We may also compute the transformation of $\sigma$ for these vielbein transformations, along with the dilaton transformation
\begin{equation}
    \delta \phi = \inv{4} \bar{\bm{\epsilon}} \brac{ \gamma_a \psi^a + \gamma_- \psi^- - \lambda} \ ,
\end{equation}
where we have again used the result of \cite{Bergshoeff:2021tfn} and accounted for the field redefinition of $\lambda$ between here. Since
\begin{equation}
    \delta \ln \Omega = \tau^{\mu}_A \delta \tau^A_{\mu} + e^{\mu}_a \delta e^a_{\mu} \ ,
\end{equation}
and
\begin{equation}
    \delta \ln\sigma = - \delta \phi + \inv{2} \delta\ln\Omega \ ,
\end{equation}
we immediately have
\begin{equation}
    \delta \sigma = \inv{4} \sigma \brac{\bar{\bm{\epsilon}}_{(+)} \lambda_{(-)} + \bar{\bm{\epsilon}}_{(-)} \lambda_{(+)}  } \ .
\end{equation}

\bibliography{citations.bib}

\end{document}